\documentclass{article}

\PassOptionsToPackage{numbers, compress}{natbib}
\usepackage[eandd, final]{neurips_2026}

\usepackage[utf8]{inputenc} % allow utf-8 input
\usepackage[T1]{fontenc}    % use 8-bit T1 fonts

\usepackage{multirow}
\usepackage{siunitx}
\usepackage[skip=8pt]{caption}  % in your preamble
\usepackage{graphicx}
\usepackage{rotating}
\usepackage{twemojis}

\usepackage{hyperref}       % hyperlinks
\usepackage{url}            % simple URL typesetting
\usepackage{booktabs}       % professional-quality tables
\usepackage{amsfonts}       % blackboard math symbols
\usepackage{amsmath}
\usepackage{nicefrac}       % compact symbols for 1/2, etc.
\usepackage{microtype}      % microtypography
\usepackage{xcolor}         % colors

\usepackage{caption}
\usepackage{wrapfig}
\usepackage{placeins}   % in the preamble

\title{Scaling Genomic Language Modeling with Unified Corpus and Evaluation in Bacteria}

\author{%
  Maciej Wiatrak$^{1}$ \And
  Samuel Horsfield$^{2}$ \And
  Aaron Weimann$^{1}$ \And
  Ramon Viñas Torné$^{3}$ \And
  Maria Ntemourtsidou$^{1}$ \And
  David Abelson$^{1}$ \And
  Roman Mikhaylenko$^{1}$ \And
  Adam Dinan$^{1}$ \And
  John Lees$^{2}$ \And
  Maria Brbić$^{3}$ \And
  R.~Andres Floto$^{1}$ % ← last author
  \And                             % start a separate (non-bold) block
  \normalfont\normalsize             % remove boldface and restore size
  $^{1}$Department of Medicine, University of Cambridge \\
  $^{2}$European Bioinformatics Institute (EBI) , European Molecular Biology Laboratory (EMBL)\\
  $^{3}$Swiss Federal Institute of Technology (EPFL) \\
  \texttt{mw896@cam.ac.uk}\hspace{2em}\texttt{arf27@cam.ac.uk}%
}

\begin{document}

\maketitle

\begin{abstract}
Progress in genomic language modeling depends on pretraining resources that are both diverse and comprehensive, as well as benchmarks that evaluate models across biological scales from genes to whole genomes. This need is especially acute in bacteria, which are extremely abundant, diverse, and central to human health, ecology, and biotechnology. Yet resources for large-scale pretraining and evaluation in bacterial genomics remain limited, with existing frameworks focusing largely on eukaryotic settings. Here, we introduce \textbf{BacCorpus}, a genome-level resource for training genomic LMs comprising 20B proteins, including 4.6B unique sequences, from 6.2M genomes spanning more than $150,000$ species, and \textbf{BacBench}, a comprehensive benchmark spanning 10 datasets and 5 tasks across gene-, system-, and genome-level tasks. We evaluate a diverse suite of genomic LMs on BacBench and additionally develop BacLM, a 350M-parameter model trained jointly on protein sequences and intergenic DNA to further investigate how bacterial genomes are best represented. Across tasks, we find that performance depends strongly on biological scale: methods leveraging protein sequence are competitive on gene-level prediction, whereas models that incorporate wider genomic context excel at problems which involve complex multi-gene interactions. Together, BacCorpus and BacBench provide a practical foundation for training and evaluating robust, genome-aware genomic language models in bacteria at an unprecedented scale.
\end{abstract}

\section{Introduction}

Genomic language models (gLMs) learn representations directly from genomic sequence, enabling prediction, retrieval, generation, and generalization to unseen lineages across many downstream tasks \citep{lin2022language, zhou2023dnabert, dalla2024nucleotide, cornman2024omg, brixi2025genome}. As in natural language modeling, the quality, diversity, and curation of the pretraining corpus are central determinants of model capability \citep{ding2024protein, yang2025dayhoff}. Existing resources such as UniRef \citep{suzek2007uniref}, GTDB \citep{parks2022gtdb}, and OMG \citep{cornman2024omg} represent important advances, but they capture only part of the genomic landscape and often organize sequence data independently of the wider genomic context. For genomic language models to continue improving, pretraining resources must therefore grow not only in scale, but also in phylogenetic breadth, environmental diversity, data quality, and support for genome-level modeling.

Bacteria are among the most abundant and diverse forms of life on Earth, and the rapid increase in availability of bacterial genomes from metagenomic and clinical sequencing creates an opportunity to develop gLMs for bacteria-specific problems, including antimicrobial resistance prediction and metabolic engineering \cite{kim2022machine, stephanopoulos1998metabolic}. Many of these applications depend on genome-level context rather than isolated genes or proteins, yet most current gLMs still operate primarily on proteins or DNA segments in isolation. Progress is further limited because bacterial genomic data are fragmented across heterogeneous sources, vary in quality and annotation consistency, and often require extensive preprocessing before they can be used for large-scale representation learning \citep{cornman2024omg,richardson2023mgnify, wiatrak2025contextualised, hunt2024allthebacteria}. Existing gLM evaluations are also largely eukaryote-centric, focusing on tasks such as human variant-effect prediction \citep{Ji2021DNABERT, brixi2025genome}, regulatory DNA in mammalian genomes \cite{avsec2021effective, patel2024dart}, and protein-function benchmarks dominated by eukaryotic sequences \cite{zhou2019cafa}. These settings only partially transfer to bacteria, whose genome architecture differs fundamentally from eukaryotes \cite{wolf2001genome}, making it difficult to assess which models are best suited for modeling bacterial genomes.

Here, we focus on data and evaluation foundations for bacterial genomic language modeling. First, we compile \textbf{BacCorpus}, a uniformly processed, metadata-harmonized resource of existing public genomes, containing 20B proteins, including 4.6B unique sequences and 6.2M unique genomes spanning over 150k species. Applying consistent quality control, annotation, and sequence- and genome-level deduplication to these genomes makes BacCorpus the largest openly available genomic pretraining corpus. Because BacCorpus is organized at the level of whole genomes rather than isolated sequences, it supports learning from genome context alongside individual proteins and coding regions. Second, we introduce \textbf{BacBench}, a standardized bacterial benchmark suite spanning 10 datasets and 5 tasks across gene-, system-, and genome-level prediction settings, and use it to compare diverse genomic language model families under a unified protocol. To study how bacterial genomes are best represented, we develop BacLM, a 350M-parameter model built on BacCorpus that jointly models protein sequences and intergenic DNA, enabling us to assess the contribution of coding and intergenic regions on downstream performance. BacBench shows that performance depends on biological scale and model family: protein-level representations are often sufficient for local gene-level properties, whereas bacterial LMs that capture genomic organisation perform best when outputs depend on relationships across multiple genes or proteins. Together, BacCorpus and BacBench provide a coherent foundation for large-scale pretraining and rigorous evaluation of genomic LMs in bacteria.

\begin{figure}[t]               % use [t] or [h] as you prefer
  \centering
  \captionsetup{skip=2pt, belowskip=0pt, font=small}
  \includegraphics[width=\textwidth]{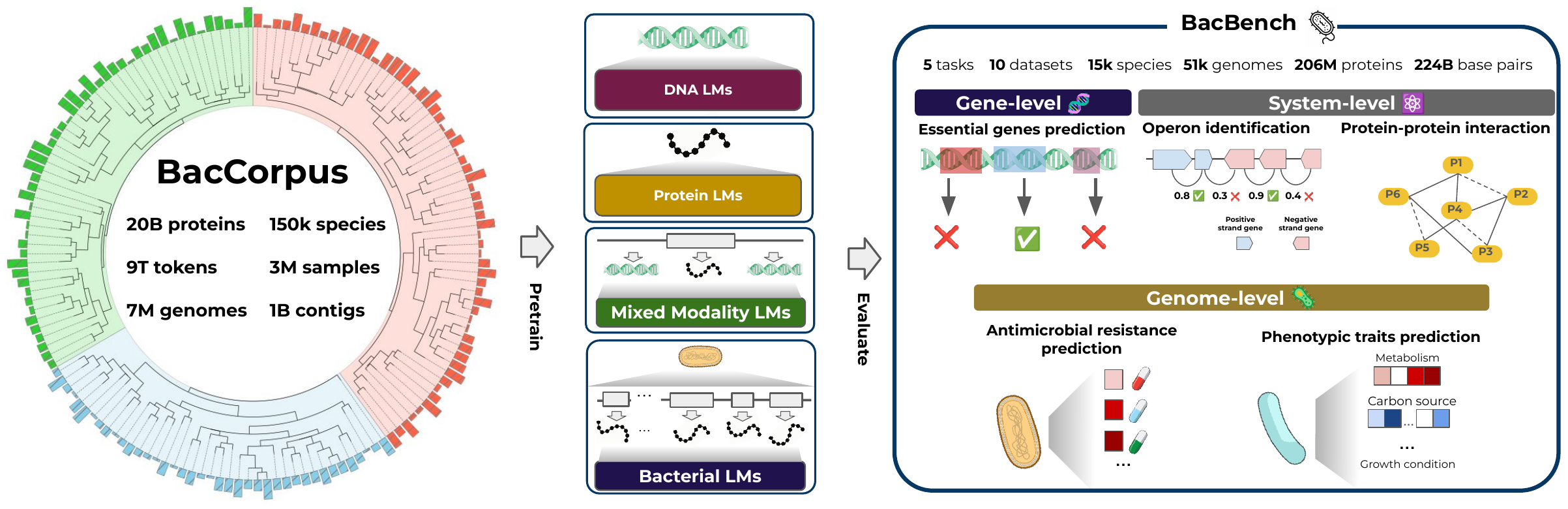}%
  \caption{\textbf{Overview of BacCorpus and BacBench.} BacCorpus is a uniformly processed resource compiled from existing public genomes, containing 20B proteins, including 4.6B unique sequences, and 9T tokens spanning >150k species. It provides genome-level context for pretraining diverse genomic LMs, including DNA, protein, mixed-modality, and bacterial LMs. We established BacBench to evaluate genomic LMs on diverse bacterial genomic tasks.}
  \label{fig:overview_fig1}
\end{figure}

\section{Related Work}

\paragraph{Genomic datasets.} Protein resources such as UniRef have long served as the foundation for protein language modeling by providing massive, deduplicated collections of protein sequences \citep{suzek2007uniref, Steinegger2021BFD, uniprot2019uniprot}. For genomic modeling, the OpenGenome and OpenGenome2 datasets introduced for Evo and Evo-2 provide long contiguous DNA sequences at unprecedented scale \citep{nguyen2024sequence, brixi2025genome}. Within bacteria, repositories such as GTDB \citep{parks2022gtdb}, MGnify \cite{richardson2023mgnify}, AllTheBacteria \cite{hunt2024allthebacteria}, SPIRE \cite{schmidt2024mode}, HRGM \citep{almeida2021unified} and mOTUs DB \citep{dmitrijeva2025motus} substantially expand access to bacterial and metagenomic diversity. OMG and Dayhoff Atlas present ML-ready corpora by explicitly constructing a mixed-modality and highly diverse protein dataset respectively \citep{cornman2024omg, yang2025dayhoff}. Finally, BaseData offers a dataset of unprecedented scale and diversity but is not openly available \citep{vince2025breaking}. BacCorpus is substantially larger in terms of number of genomes, proteins, and taxonomic diversity than existing open-source resources, while also offering genome- and sequence-level deduplication, and joint coverage of proteins and intergenic DNA.

\paragraph{Genomic language models.}
Existing genomic language models can be broadly grouped by modality. \textbf{Protein language models}, including ProtBERT and ESM-2, learn rich representations from amino-acid sequence and have shown strong transfer across structure- and function-related tasks \citep{elnaggar2021prottrans, lin2022language}. \textbf{DNA language models}, such as Nucleotide Transformer, ProkBERT, HyenaDNA, Evo, and Evo-2, instead model nucleotide sequence directly and can capture increasingly long-range genomic dependencies \citep{dalla2024nucleotide, prokbert2024, nguyen2306hyenadna,nguyen2024sequence, brixi2025genome}. gLM2 \citep{cornman2024omg} is a \textbf{mixed-modality} approach that takes as input the genomic context spanning non-coding DNA and protein sequences to model contiguous genomic context. In contrast to the other genomic LMs, Bacformer does not use nucleotides or amino acid as tokens, but whole proteins, computed using backbone ESM models (ESM-2 (35M) for Bacformer and ESM-C (332M) for Bacformer Large). Bacformer then explicitly incorporates the genomic architecture of bacteria into the model, modeling the proteins present in the genome as a sequence of interacting proteins \citep{wiatrak2025contextualised}, making it a \textbf{bacterial language model}. Finally, presented here \textbf{BacLM} is a mixed-modality approach that uses a single shared encoder for proteins and intergenic DNA and is pretrained on BacCorpus to learn transferable representations tailored to bacterial genomics, thus accounting for the differences between bacterial genomic sequences and the broader cross-kingdom distributions captured by general-purpose genomic models. 

\paragraph{Bacterial genomic benchmarks.}
Despite the availability of large bacterial sequence resources, most tasks and predictive modeling in bacterial genomics have remained single-species and task-specific \citep{lees2016, power2017, lees2018pyseer, lees2020improved, san2020current, Wiatrak2024}. Recent benchmarks such as ProteinGym, CARE, DGEB, and DART-Eval have improved rigor for protein and regulatory DNA modeling \citep{notin2023proteingym, yang2024care, west2024diverse, patel2024dart}, but they focus on eukaryotic or cross-kingdom settings and therefore do not account for the distinct genomic architecture of bacteria, nor do they provide a unified benchmark for bacterial genomics across gene-, system-, and genome-level tasks. BacBench complements these resources by evaluating bacterial-specific signals—such as operon organization and genome-wide gene-content variation—across gene-, system-, and genome-level tasks not.

\section{BacCorpus Dataset}

\begin{figure}[t]               % use [t] or [h] as you prefer
  \centering
  \captionsetup{skip=2pt, belowskip=0pt, font=small}
  \includegraphics[width=\textwidth]{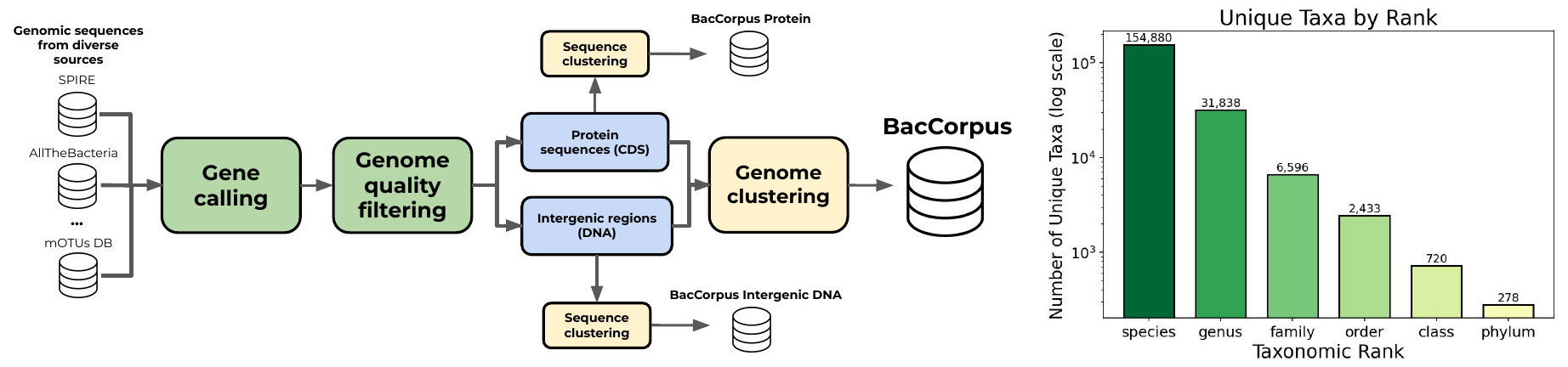}%
  \caption{\textbf{BacCorpus pipeline and unique taxa counts across ranks.} BacCorpus (left) was built by combining genomes from multiple resources and uniformly preprocessing them. We performed gene calling, sequence-level clustering of proteins and intergenic DNA, and genome-level quality filtering and clustering at genome- and sequence-level. The right panel shows the number of unique taxa across taxonomic ranks in \textit{BacCorpus}.}
  \label{fig:baccorpus_fig2}
\end{figure}

Bacterial genomes offer exceptional phylogenetic and environmental diversity for pretraining, but the underlying data are fragmented across repositories, processed inconsistently, and often biased toward a few species. To address this, we build \emph{BacCorpus}, a unified bacterial resource containing 20B proteins, including 4.6B unique sequences, from 6.2M quality-controlled genomes spanning more than $150,000$ species, $6,500$ families and more than $10,000$ environments. Compared to existing open-source resources, BacCorpus substantially expands the scale and diversity of proteins available for pretraining while preserving intergenic regions and genome structure for whole-genome modeling, which is crucial for applications such as antimicrobial resistance prediction and metabolic engineering \citep{kim2022machine, stephanopoulos1998metabolic} (Fig. \ref{fig:protein-benchmark-comparison}). Additional construction, metadata, and release details are provided in Appendix A. The datasets are available at \url{huggingface.co/collections/AllTheBacteria/baccorpus}.

\paragraph{Collection \& preprocessing}

We compiled BacCorpus from existing public bacterial genome resources comprising cultured isolates and metagenome-assembled genomes; it is a uniformly processed and harmonized aggregation, not a newly sequenced collection \cite{hunt2024allthebacteria, richardson2023mgnify, schmidt2024mode, dmitrijeva2025motus, parks2022gtdb, almeida2021unified}. We harmonized metadata, annotated coding sequences and intergenic regions, and applied consistent quality-control (QC) filters across completeness, genome size, contamination, and other assembly properties, retaining 6.2M of the initial 9M genomes. The final dataset consists of 20B proteins and 16B intergenic regions comprising 9T tokens (amino acids plus nucleotides from the intergenic regions) across metagenome-assembled (MAGs) and isolate genomes originating from 3M distinct samples and over 10,000 diverse environments. Full preprocessing details are provided in Appendix A.
 
% We harmonized metadata fields across sources, including genome size, completeness, contamination, N50, gene density, and number of contigs. This yielded nearly 9M candidate genomes before quality filtering. To retain genomes suitable for robust pretraining and evaluation, we removed low-quality assemblies using consistent thresholds: completeness $<50\%$, contamination $>10\%$, more than 1,000 contigs, abnormal genome size ($<0.25$ Mb or $>30$ Mb), or abnormal gene density ($<500$ or $>1500$ genes per Mb). After filtering we retained approximately 7M genomes.

\subsection{Clustering \& deduplication}

Bacterial sequence resources can be highly repetitive: the same or nearly identical strains are often assembled many times, and common proteins recur across closely related genomes at massive scale. If left untreated, this redundancy can bias training toward heavily sampled taxa, and blur evaluation by allowing near-duplicate content to reappear across tasks. In practice, this is analogous to training a language model on many copies of the same paragraph with only minor spelling changes: the nominal dataset grows, but the effective diversity does not. We therefore perform and release clustering at two complementary levels: \textit{(i)} genome-level deduplication to create diverse whole-genome collections for genome-scale modeling, and \textit{(ii)} sequence-level deduplication for both proteins and intergenic DNA to support modality-specific pretraining.

\paragraph{Genome-level deduplication}

\begin{wrapfigure}{r}{0.4\textwidth}
\vspace{-8pt}
\centering
\includegraphics[width=\linewidth]{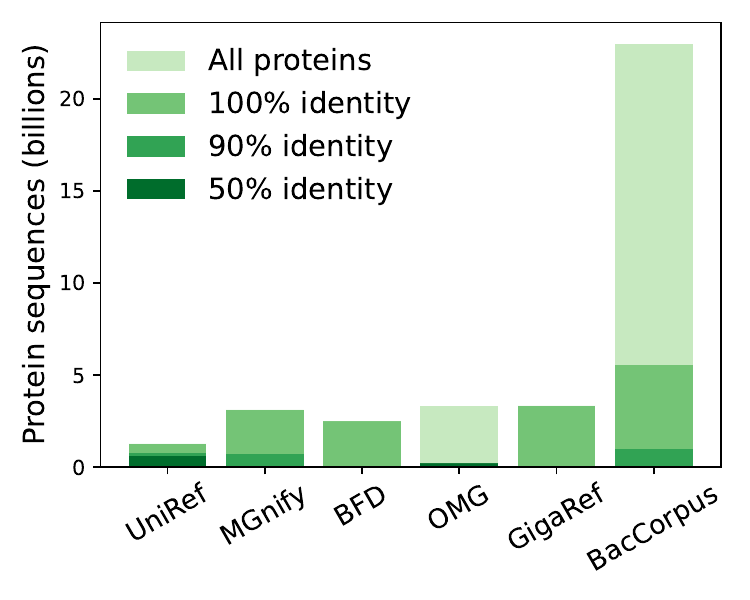}
\captionsetup{font=footnotesize,skip=2pt}
\caption{Number of proteins across existing open-source datasets and clustering resolutions.}
\label{fig:protein-benchmark-comparison}
\vspace{-10pt}
\end{wrapfigure}

Large genomic collections remain highly redundant because sequencing efforts are uneven across taxa, with some clinically or environmentally important groups represented by many near-identical assemblies. Such imbalance can propagate into pretrained models and reduce out-of-distribution performance by over-emphasizing a small part of bacterial diversity. We therefore performed genome-level clustering using sketch-based similarity estimates \citep{mchugh2025integrated} and release representative subsets at approximate ANI thresholds of 80\%, 85\%, 90\%, 95\%, 98\%, 99\%, and 100\%. Here, ANI is a sketch-derived estimate of genome-level nucleotide similarity, not an exact pairwise alignment identity. To support applications with different trade-offs between corpus size and diversity, we generated representative counts at multiple ANI thresholds; the counts range from 6.2M genomes at 100\% to 92,257 at 80\%, revealing substantial redundancy (Appendix Table~\ref{tab:genome_threshold_counts}). All genomes at different deduplication thresholds are available at \url{huggingface.co/collections/AllTheBacteria/baccorpus}.

\paragraph{Sequence-level deduplication}

To support protein- and DNA-level pretraining, we clustered proteins and intergenic DNA separately with MMSeqs2 \cite{steinegger2017mmseqs2} and release representative sets for both modalities. Sequence identity here means amino-acid identity for proteins and nucleotide identity for intergenic DNA; we require at least 90\% identity and 90\% coverage of both sequences. Because BacCorpus contains 20B proteins, including 4.6B unique sequences, this scale exceeds practical single-run clustering limits; we therefore use an iterative batched strategy in which batches are clustered in parallel, representatives are extracted, and those representatives are merged across subsequent rounds. This yields nearly 1B representative protein sequences and 1.4B representative intergenic sequences, enabling efficient large-scale pretraining while preserving broad sequence diversity across both coding and non-coding regions. Full deduplication \& clustering details can be found in the Appendix A.

% Because BacCorpus contains 20B proteins, including 4.6B unique sequences---well beyond MMSeqs2 single-run limits---we used an iterative batched strategy: cluster each batch in parallel, extract representatives, and iteratively merge representatives across rounds.

% at 90\% sequence identity and coverage, aligning to the longer sequence to reduce fragmentation effects. 

\section{BacLM Model}

To study how coding and intergenic regions shape bacterial genome representation for downstream tasks, we train \textbf{BacLM}, a bacterial genomic LM built on BacCorpus that jointly models proteins and intergenic DNA with a shared encoder. Model weights are available at \url{huggingface.co/collections/macwiatrak/baclm} and additional details are provided in Appendix B.

\paragraph{Model architecture and training}

BacLM is a 350M-parameter transformer \cite{vaswani2017attention} trained with separate autoregressive and masked objectives, thus offering generative capabilities as well as bidirectional representation quality. Inputs are either protein sequences or DNA sequences derived from intergenic regions; the model sees one modality at a time, but shares encoder weights across modalities. We process one modality at a time rather than fusing tokens jointly, because many downstream tasks require only one modality at inference. This keeps the model flexible and efficient, avoids potentially difficult fusion of protein and intergenic DNA with very different statistics, and makes modality ablations easier to interpret. The shared-encoder design has three benefits: it regularizes across related sequence distributions \cite{ruder2017overview}, enables a single reusable model for both proteins and intergenic DNA, and reduces GPU memory requirements during downstream fine-tuning relative to separate modality-specific models. Pretraining uses an autoregressive stage followed by masked-objective training initialized from the autoregressive checkpoint, which improves optimization efficiency \cite{cheng2024training}. Full training curriculum and context-length details are provided in Appendix B.

\paragraph{Weight sharing and modality ablations.} In a matched small-scale pretraining ablation, joint protein--intergenic DNA training slightly reduced median protein perplexity while leaving DNA perplexity essentially unchanged. At downstream inference, intergenic context improved BacLM's operon predictions when promoter sequence was included, whereas coding-only BacLM representations were marginally stronger for antibiotic-resistance prediction. Detailed matched results are reported in Appendix B, Table~\ref{tab:baclm_weight_sharing}, and Appendix C, Table~\ref{tab:baclm_modality_ablation}. These within-BacLM comparisons complement the broad BacBench comparisons across model families, which are descriptive rather than controlled tests of modality because models also differ in corpus, scale, filtering, architecture, and training objective.

\section{BacBench Benchmark}

\begin{table}[b]
\captionsetup{skip=2pt, belowskip=0pt, font=small}   % ← caption size
\centering
\scriptsize                                  % ← whole table size
\setlength{\tabcolsep}{5pt}
\renewcommand{\arraystretch}{1.15}
\caption{Summary of benchmarked models. “Max ctx.” = maximum context length supported at inference; “dim” = dimensionality of the output of the last hidden layer.}
\resizebox{1.0\textwidth}{!}{%
\begin{tabular}{l l l l l c c l c}
\toprule
\textbf{Model} & \textbf{Model type} & \textbf{Input} & \textbf{Objective} & \textbf{Tokenisation} &
\textbf{Params} & \textbf{dim} & \textbf{Training corpus} & \textbf{Max ctx.} \\
\midrule
Mistral-DNA \citep{Mourad2025MistralDNA} & DNA LM & DNA & Autoregressive & Byte-pair & 138M & 768 & Bacteria & 512 \\
DNABERT-2 \citep{zhou2023dnabert}  & DNA LM & DNA & Masked         & Byte-pair & 117M & 768 & Multi-kingdom & 512 \\
Nucleotide Transformer \citep{dalla2024nucleotide} & DNA LM & DNA & Masked & \emph{k}-mer & 235M & 768 & Multi-kingdom & 2,048 \\
ProkBERT \citep{prokbert2024}        & DNA LM & DNA & Masked & \emph{k}-mer & 26M & 384 & Bacteria & 4,096 \\
Evo \citep{nguyen2024sequence}        & DNA LM & DNA & Autoregressive & Single nucleotide & 6.5B & 4,096 & Multi-kingdom & 8,192 \\
Evo2 \citep{brixi2025genome}        & DNA LM & DNA & Autoregressive & Single nucleotide & 1B & 1920 & Multi-kingdom & 8,192 \\

\midrule[0.3pt]
ESM-2 \citep{lin2022language}     & protein LM & Single protein seq. & Masked & Single amino acid & 35M  & 480  & Multi-kingdom & 1,024 \\
ESM-C  \citep{ESMTeam2024Cambrian}   & protein LM & Single protein seq. & Masked & Single amino acid & 332M & 960  & Multi-kingdom & 1,024 \\
ProtBERT \citep{elnaggar2021prottrans}  & protein LM & Single protein seq. & Masked & Single amino acid & 412M & 1,024 & Multi-kingdom & 1,024 \\
\midrule[0.3pt]
gLM2 \citep{cornman2024omg}        & mixed-modality LM & Mixed modality (DNA \& protein seq.) & Masked & Single nucleotide/amino acid & 650M & 1,280 & Bacteria & 4,096 \\
BacLM        & mixed-modality LM & Single protein or DNA (intergenic) & Masked & Single nucleotide/amino acid & 350M & 960 & Bacteria & 2,048 \\
\midrule[0.3pt]
\midrule[0.3pt]
Bacformer \citep{wiatrak2025contextualised} & bacterial LM & Multiple protein seq.& Masked & Single protein    & 27M  & 480  & Bacteria & 6,000 \\
Bacformer Large \citep{wiatrak2025contextualised} & bacterial LM & Multiple protein seq.& Masked & Single protein    & 332M  & 960  & Bacteria & 6,000 \\
\bottomrule
\end{tabular}}
% \caption{Summary of benchmarked models. “Max ctx.” = maximum context length supported at inference; “dim” = dimensionality of the output of the last hidden layer. DNA LMs, pLMs and bLMs are separated by a horizontal line.}
\label{tab:model_summary_1}
\end{table}

% formattng: ref
To enable rigorous assessment of genomic language models on bacterial genomics tasks, we built \textbf{BacBench}. BacBench covers 10 datasets and 5 tasks spanning biological scales: gene essentiality at the gene-level \twemoji[scale=0.35]{dna}; operon identification and protein-protein interaction prediction at the system-level \twemoji[scale=0.35]{atom symbol}; and antibiotic resistance and phenotypic trait prediction at the genome-level \twemoji[scale=0.35]{microbe}. BacBench allows for the evaluation of representations from gLMs on bacteria-specific challenges, such as whole-genome prediction, thereby accounting for the fact that bacterial genomes differ substantially from typical eukaryotic regimes in coding density, operon organization, and intergenic structure \citep{bobay2017evolution}. We evaluate diverse gLMs under a consistent preprocessing, taxonomy-aware split, and reporting protocol, enabling direct comparison of modeling choices and explicitly testing generalization to unseen genera, which is essential when closely related labelled examples are unavailable. BacBench datasets and benchmarks are available at \url{huggingface.co/collections/macwiatrak/bacbench} and \url{github.com/macwiatrak/BacBench}.

Where a task uses a train/validation/test split, we assign whole genomes rather than individual genes to partitions, preserving the coherent genomic context needed to evaluate genome-level predictions driven by combinations of genes, variants, and their organization. We do not enforce gene-homology-disjoint splits, so homologous sequences may occur across partitions; this limits claims of sequence-novelty generalization, but gene-wise partitioning would disrupt the genomic context central to task of utilising the wider genomic context.

%  Existing genomic LM benchmarks often emphasize either eukaryote-centric tasks or broad cross-kingdom evaluations, which makes it difficult to isolate performance on bacteria-specific challenges and whole-genome prediction settings. Because bacterial genomes differ substantially from typical eukaryotic regimes in coding density, operon organization, and intergenic structure, benchmark design and data splits must explicitly test transfer in bacterial contexts.

% BacBench covers \textbf{9 datasets and 5 tasks} spanning gene-, system-, and genome-level prediction: gene essentiality; operon identification; protein--protein interaction prediction; strain clustering; antibiotic resistance prediction; and phenotypic trait prediction. We evaluate diverse DNA LMs, protein LMs, and bacteria-focused LMs under a consistent preprocessing and reporting protocol, enabling direct comparison of modeling choices and their downstream impact.

\paragraph{Benchmarked models \& bacterial genome representations.}

We selected a diverse suite of DNA LMs, protein LMs, mixed-modality LMs, and bacterial LMs to represent bacterial genomes and evaluate their performance across tasks spanning gene-, system-, and genome-level prediction (Table \ref{tab:model_summary_1}). We evaluate these models under a consistent preprocessing and reporting protocol, enabling a direct comparison of how input modality, context length, architecture, and pretraining corpus shape downstream bacterial genome representations.

Concretely, \textbf{DNA LMs} operate on nucleotide windows; \textbf{protein LMs (pLMs)} encode individual proteins; \textbf{mixed-modality LMs} include gLM2, which represents contiguous loci using amino-acid tokens for coding regions and nucleotide tokens for intergenic DNA, and BacLM, which uses a shared encoder for proteins and intergenic DNA; finally, \textbf{bacterial LMs}, Bacformer and Bacformer Large represent each genome as an ordered sequence of proteins and contextualize them at the whole-genome level. We apply a standardized representation protocol and use the resulting embeddings in zero-shot settings and with linear probes. Full implementation details are provided in Appendix C.

% sounds great but could be shorter if over characer limit
\paragraph{Computational complexity analysis.} A typical bacterial genome -- for example, that of \textit{E. coli} -- contains approximately $4.6$ Mb, which far exceeds the context window of even the longest-context genomic language models \citep{brixi2025genome}. As a result, applying these models directly to tasks that require whole-genome inputs across many samples, such as antimicrobial resistance prediction, is often computationally prohibitive. Computational complexity is therefore an important practical consideration when benchmarking genomic LMs alongside predictive performance. To account for this, we include a computational complexity analysis of the benchmarked models in Appendix C.

\subsection{Prediction tasks and evaluation results}

In BacBench, we consider five tasks across three scales: \textit{(i)} gene \twemoji[scale=0.3]{dna}, \textit{(ii)} system \twemoji[scale=0.3]{atom symbol}, and \textit{(iii)} genome \twemoji[scale=0.3]{microbe}. At gene-level, we consider gene essentiality. At system-level, we assess operon identification and protein-protein interaction prediction. At genome-level, we evaluate antibiotic resistance and phenotypic trait prediction. We briefly describe each task below and include further experimental details in Appendix C.

\subsubsection{Gene essentiality prediction \twemoji[scale=0.35]{dna}}

\begin{wrapfigure}{r}{0.47\textwidth}   % r = right, wrapped figure width
  \centering
  % scale graphic: width=<desired fraction of \linewidth inside the wrap box>
  \includegraphics[width=\linewidth]{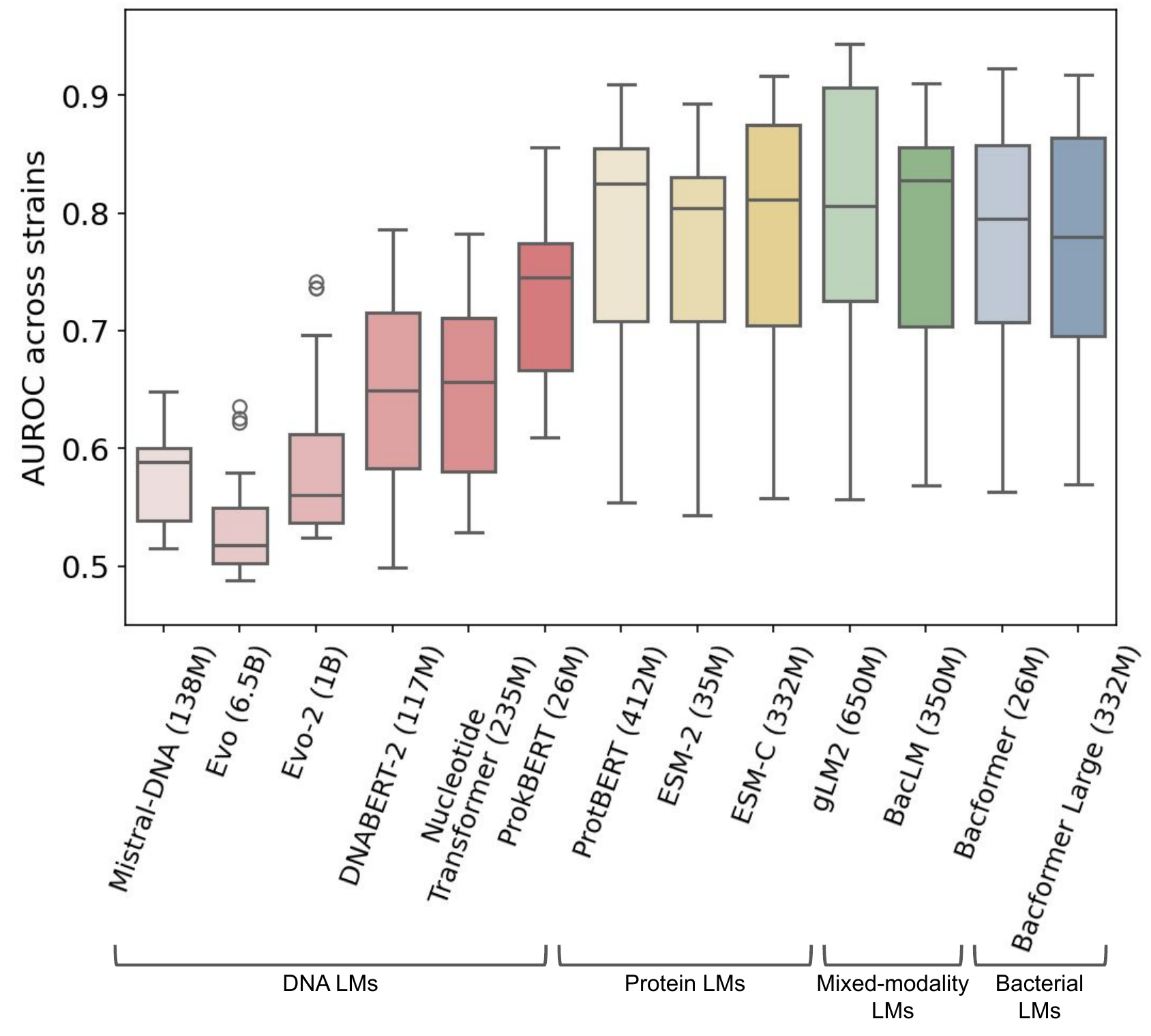}
  \captionsetup{font=small,skip=1pt,belowskip=0pt}
  \caption{AUROC across genomes on essential gene prediction task using a linear model. The box spans the interquartile range with a line marking the median value.}
  \label{fig:essential-auroc}
\end{wrapfigure}

Identifying essential genes is crucial for \textit{(i)} defining the minimal set of cellular functions, and \textit{(ii)} prioritizing drug targets. To distinguish essential from non-essential genes, the methods need to generalize to phylogenetically diverse bacteria beyond the species in the training set. For each model we report the performance by fitting a linear classifier on top of the gene embeddings.

\textbf{Data \& Metrics.} 
We compile the dataset from the Database of Essential Genes (DEG v15) \citep{zhang2004deg}, a curated resource that aggregates studies published for a broad range of bacteria.  After QC filtering, the corpus comprises $21,626$ essential and $171,587$ non‑essential genes across 55 distinct genomes and 41 species (Appendix C). We split whole genomes by genus, placing all genomes from a genus in one partition to assess transfer to held-out genera. This reduces leakage between closely related taxa but is not gene-homology-disjoint; homologous genes may still occur across partitions. We pose the problem as a binary classification task and evaluate performance using AUROC and AUPRC across test genomes.

\textbf{Results.} 
Across models, mixed-modality, pLMs and bLMs substantially outperform DNA LMs on AUROC and AUPRC (Fig. \ref{fig:essential-auroc}; Appendix C), with mixed-modality LMs marginally outperforming other methods. This demonstrates that models leveraging protein sequences better capture the conserved motifs present across essential genes. Interestingly, Bacformer models perform similarly to their backbone pLMs (ESM-2 and ESM-C), showcasing that incorporating whole-genome context is not necessarily beneficial for gene-level tasks.

% pLMs and bLMs substantially outperform DNA‑based models in terms of both AUROC (Fig. \ref{fig:t}) and AUPRC using both linear probing and finetuning (Appendix C), suggesting that essential genes share conserved protein motifs that the protein-based embeddings capture. bLMs perform the best, with gLM2 achieving the best results overall, and Bacformer significantly outperforming its backbone ESM-2 model, showing the benefits of incorporating genome context. When considering DNA LMs only, Evo achieves the best performance, demonstrating the benefits of scaling model and context size.

\subsubsection{Operon identification \twemoji[scale=0.35]{atom symbol}}

Operons are multi-gene transcriptional units that underpin coordinated gene expression. Accurate operon maps are pivotal for \textit{(i)} constructing gene regulatory networks \citep{fortino2014transcriptome} and \textit{(ii)} refining genome‑scale metabolic models \citep{orth2010flux}. In this task, the methods must predict whether the two neighbouring genes belong to the same operon, effectively predicting operon boundaries. Because available annotations are scarce, we evaluate the task in a zero-shot setting.

\textbf{Data \& Metrics.} Due to the lack of experimentally validated operon annotations, we generated the operon labels by performing long-read RNA sequencing on a set of 5 diverse strains, yielding $3,310$ unique operons. We treat the problem as a zero-shot binary classification task. We use the cosine similarity value between the two genes combined with the information on the genes' strand as a score indicating whether the genes belong to the same operon (Appendix C). We leverage AUROC and AUPRC for measuring performance across strains.

\begin{wraptable}{r}{0.6\textwidth}
\vspace{-6pt}
\scriptsize
\setlength{\tabcolsep}{4pt}
\centering
\captionsetup{font=small,skip=2pt,belowskip=0pt}
\caption{Overall performance across methods. Values are \emph{mean $\pm$ standard deviation}; the best score overall is highlighted in bold. BacLM-Prot* represents BacLM embeddings computed from coding sequences only.}
\resizebox{0.6\textwidth}{!}{%
\begin{tabular}{lcc}
\toprule
\textbf{Method} & \textbf{AUROC} & \textbf{AUPRC} \\
\midrule
Mistral-DNA (138M)            & 74.16 $\pm$ 9.70  & 47.48 $\pm$ 29.47 \\
Evo (6.5B)                    & 74.77 $\pm$ 8.33  & 48.21 $\pm$ 28.27 \\
Evo-2 (1B)                    & 71.63 $\pm$ 10.31 & 45.01 $\pm$ 29.14 \\
DNABERT-2 (117M)              & 74.13 $\pm$ 10.14 & 47.53 $\pm$ 30.07 \\
Nucleotide Transformer (235M) & 74.50 $\pm$ 8.57  & 48.19 $\pm$ 27.47 \\
ProkBERT (26M)                & 75.77 $\pm$ 9.69  & 49.03 $\pm$ 30.07 \\
\midrule
ProtBERT (412M)               & 75.11 $\pm$ 8.65  & 47.58 $\pm$ 27.98 \\
ESM-2 (35M)                   & 73.02 $\pm$ 10.30 & 46.27 $\pm$ 29.55 \\
ESM-C (332M)                  & 75.25 $\pm$ 9.26  & 47.79 $\pm$ 29.39 \\
\midrule
gLM2 (650M)                   & 72.85 $\pm$ 10.77 & 45.86 $\pm$ 30.18 \\
BacLM (350M)                  & 76.52 $\pm$ 8.86  & 49.40 $\pm$ 29.29 \\
\midrule
\midrule
Bacformer (26M)      & \textbf{77.59 $\pm$ 6.64} & \textbf{50.31 $\pm$ 26.61} \\
Bacformer Large (332M)              & 77.00 $\pm$ 7.46  & 49.98 $\pm$ 26.92 \\
\bottomrule
\end{tabular}%
}
\label{tab:operon_results}
\vspace{2pt}
\end{wraptable}

\textbf{Results.}
Across models, performance is comparable, with Bacformer achieving the best results overall (Table \ref{tab:operon_results}). In a matched BacLM ablation, including promoter-containing intergenic context improved mean AUROC and AUPRC over coding-only representations (Appendix C, Table~\ref{tab:baclm_modality_ablation}). DNA and protein LMs perform similarly, suggesting that local sequence alone is often insufficient and that broader operon context, which can span tens of thousands of base pairs, is important \citep{pertea2009operondb}. Finally, no model exceeds an AUROC of $78$, underscoring the need for task-specific methods and datasets that enable finetuning.

\subsubsection{Protein-protein interaction prediction \twemoji[scale=0.35]{atom symbol}}
Mapping protein–protein interactions (PPI) is central to \textit{(i)} reconstructing gene networks \citep{snider2015fundamentals} and \textit{(ii)} prioritizing drug-target combinations \citep{wilson2022network}. Unlike operon identification, PPI prediction concerns pairs that may be separated by millions of base pairs. Each protein pair is labeled using STRING's combined score, which reflects confidence in a functional association and does not necessarily indicate a direct physical interaction. We evaluate two regimes: \textit{(i)} zero-shot, where cosine similarity between frozen protein embeddings serves as the prediction score, and \textit{(ii)} finetuned, where averaged embeddings are passed through a linear classifier to predict the threshold-derived label.

\textbf{Data \& Metrics.} 
We sampled 261 strains spanning 215 genera from STRING DB \citep{szklarczyk2023string}; the median number of protein pairs per strain is approximately $640{,}000$. STRING combined scores aggregate heterogeneous evidence and indicate confidence in protein association, not uniformly verified physical interactions. We label pairs with scores $\geq 0.6$ as positive; scores below the cutoff are operational, threshold-derived negatives, not curated or experimentally verified non-interactions. A validation sweep informed our choice of $0.6$ as a moderately stringent operating point: it is more selective than $0.4$ while retaining broader coverage than $0.8$ or $0.9$. We apply this fixed cutoff across models for comparability. In the Bacformer Large zero-shot sensitivity analysis, increasing the cutoff raised AUROC and reduced AUPRC (Appendix C, Table~\ref{tab:ppi_threshold_sensitivity}).

\begin{wraptable}{rt}{0.6\linewidth}
\vspace{-6pt}
\scriptsize
\setlength{\tabcolsep}{2.8pt}
\centering
\captionsetup{width=\linewidth,font=footnotesize}
\caption{PPI results on held-out genomes.
Values are \emph{mean $\pm$ standard deviation} across test genomes; the best score for each metric is highlighted in bold.}
\resizebox{\linewidth}{!}{%
\begin{tabular}{lcccc}
\toprule
\textbf{Method} &
\multicolumn{2}{c}{\textbf{Zero-shot}} &
\multicolumn{2}{c}{\textbf{Finetuned}} \\
 & \textbf{AUROC} & \textbf{AUPRC} & \textbf{AUROC} & \textbf{AUPRC} \\
\midrule
Mistral-DNA (138M)            & 50.81 $\pm$ 2.91 & 16.81 $\pm$ 7.61 & 56.04 $\pm$ 2.32 & 21.13 $\pm$ 8.59 \\
DNABERT-2 (117M)              & 53.25 $\pm$ 4.93 & 18.76 $\pm$ 8.84 & 61.64 $\pm$ 3.58 & 28.30 $\pm$ 9.55 \\
Nucleotide Transformer (235M) & 56.15 $\pm$ 3.46 & 21.1 $\pm$ 10.59 & 63.92 $\pm$ 2.98 & 31.66 $\pm$ 9.86 \\
ProkBERT (26M)                & 56.01 $\pm$ 5.07 & 20.85 $\pm$ 10.05 & 66.35 $\pm$ 3.36 & 34.38 $\pm$ 9.31 \\
Evo (6.5B)                    & 51.87 $\pm$ 1.85 & 17.04 $\pm$ 7.98 & 56.45 $\pm$ 3.14 & 20.93 $\pm$ 8.80 \\
Evo-2 (1B)                    & 51.52 $\pm$ 3.16 & 17.80 $\pm$ 9.10 & 50.00 $\pm$ 0.00 & 15.98 $\pm$ 7.37 \\
\midrule
ESM-2 (35M)                   & 56.94 $\pm$ 2.44 & 22.08 $\pm$ 9.15 & 72.83 $\pm$ 4.53 & 44.24 $\pm$ 8.64 \\
ESM-C (332M)                  & 57.44 $\pm$ 3.13 & 20.81 $\pm$ 9.24 & 73.20 $\pm$ 4.29 & 44.75 $\pm$ 9.08 \\
ProtBERT (412M)               & 50.69 $\pm$ 4.11 & 18.38 $\pm$ 8.86 & 73.06 $\pm$ 4.38 & 45.06 $\pm$ 8.89 \\
\midrule
gLM2 (650M)                   & 54.02 $\pm$ 3.72 & 19.76 $\pm$ 9.34 & 74.09 $\pm$ 3.68 & 45.65 $\pm$ 9.54 \\
BacLM (350M)                  & 58.47 $\pm$ 4.67 & 25.76 $\pm$ 13.33 & 73.33 $\pm$ 3.73 & 43.29 $\pm$ 9.26 \\
\midrule
\midrule
Bacformer (26M)               & 64.93 $\pm$ 4.96 & 31.43 $\pm$ 12.61 & 73.79 $\pm$ 4.69 & 45.73 $\pm$ 9.29 \\
Bacformer Large (332M)        & \textbf{72.09 $\pm$ 6.44} & \textbf{37.51 $\pm$ 15.20} & \textbf{78.35 $\pm$ 2.40} & \textbf{50.84 $\pm$ 10.34} \\
\bottomrule
\end{tabular}%
}
\label{tab:ppi_summary_median_modes}
\vspace{-8pt}
\end{wraptable}

\textbf{Results.} In both zero-shot and finetuned settings, bacterial LMs outperform the other model families (Table \ref{tab:ppi_summary_median_modes}). We attribute this advantage to their incorporation of genomic order, which provides a useful inductive bias because functionally associated proteins are often encoded near one another \citep{dandekar1998conservation}, further highlighting the value of building genomic organization into the model. Beyond the bacterial LMs, the mixed-modality and protein LMs perform on average better than the DNA LMs, likely because protein representations capture interaction-relevant features, such as domain composition, more directly than nucleotide sequence alone. Finally, ProkBERT, which was pretrained on prokaryotic data, performs best among DNA LMs, demonstrating the benefits of in-domain pretraining.

\textbf{Impact of genome organisation ablation.} Genomic proximity provides an informative inductive bias for STRING-derived PPI prediction, as genes encoding functionally associated proteins are often genomically proximate \citep{dandekar1998conservation}. To assess the contribution of positional information in Bacformer Large, which uses positional embeddings, we randomly permuted protein order within each genome while preserving its protein content (Appendix~\ref{app:protein_order_perturbation}); AUROC fell from $72.09 \pm 6.44\%$ to $61.80 \pm 3.64\%$, and AUPRC from $37.51 \pm 15.20\%$ to $24.12 \pm 10.18\%$, demonstrating the importance of the genomic order to the model.

% Bacformer achieves substantially higher scores than other methods. We attribute this to the rotary positional embeddings \citep{su2024roformer}, which increase the cosine similarity score between neighbouring genes. This is in line with experimental data, which shows that the neighbouring genes in the bacterial genomes tend to interact with each other \citep{dandekar1998conservation}. We also notice how the difference in performance between the methods decreases following finetuning, demonstrating how the models can adapt to the task during training. Finally, the performance of ESM-2 compared to ESM-C and ProtBERT shows that scaling up the training data and model size does not benefit PPI prediction in bacteria.

\subsubsection{Antibiotic resistance prediction \twemoji[scale=0.35]{microbe}}

Predicting antibiotic resistance is a task which \textit{(i)} provides immediate clinical value for guiding antimicrobial drug therapy and \textit{(ii)} enables monitoring the spread of resistant lineages. In this task, we define two subtasks: given a bacterial genome, \textit{(i)} predict whether the strain is resistant or susceptible to a specific drug, and \textit{(ii)} estimate its minimum inhibitory concentration (MIC). The first subtask is a binary classification problem, while the second subtask is a regression problem. We evaluate how well the genome representations capture the genomic determinants of antibiotic resistance and quantitative drug susceptibility by training a linear layer separately for each drug and model.

\begin{wraptable}{rb}{0.5\textwidth}
\vspace{-6pt}
\captionsetup{skip=1pt, belowskip=0pt, font=small}
\centering
\tiny
\setlength{\tabcolsep}{1.5pt}
\caption{Performance (\%) on the antibiotic-resistance prediction tasks across drugs. Values are mean $\pm$ standard deviation across antibiotics; best for each metric is bolded. BacLM-Prot* represents BacLM embeddings computed from coding sequences only.}
\renewcommand{\arraystretch}{0.75}
\resizebox{0.50\textwidth}{!}{%
  \begin{tabular}{@{}lccc@{}}
    \toprule
    \textbf{Method} &
    \textbf{Binary} &
    \textbf{Binary} &
    \textbf{Regression} \\
    \cmidrule(lr){2-2}\cmidrule(lr){3-3}\cmidrule(lr){4-4}
    & \textbf{AUROC} & \textbf{AUPRC} & \textbf{R\textsuperscript{2}} \\
    \midrule
    Mistral-DNA (138M)            & 76.05 $\pm$ 9.14  & 49.86 $\pm$ 22.73 & 19.71 $\pm$ 17.37 \\
    DNABERT-2 (117M)              & 79.88 $\pm$ 7.26  & 52.35 $\pm$ 23.55 & 23.61 $\pm$ 18.33 \\
    Nucleotide Transformer (235M) & 84.22 $\pm$ 6.47  & 59.70 $\pm$ 22.90 & 27.74 $\pm$ 17.80 \\
    ProkBERT (26M)                & 83.94 $\pm$ 6.39  & 58.90 $\pm$ 23.67 & 28.00 $\pm$ 17.57 \\
    Evo (6.5B)                    & 68.22 $\pm$ 9.32  & 44.06 $\pm$ 23.28 & 10.01 $\pm$ 10.06 \\
    Evo-2 (1B)                    & 66.27 $\pm$ 10.19 & 38.35 $\pm$ 23.08 & 03.95 $\pm$ 21.04 \\
    \midrule
    ESM-2 (35M)                   & 85.05 $\pm$ 6.63  & 62.04 $\pm$ 23.64 & 31.18 $\pm$ 17.39 \\
    ESM-C (332M)                  & 85.68 $\pm$ 6.81  & 63.41 $\pm$ 23.43 & 33.15 $\pm$ 17.62 \\
    ProtBERT (412M)               & 84.51 $\pm$ 6.31  & 61.79 $\pm$ 23.19 & 28.23 $\pm$ 18.46 \\
    \midrule
    gLM2 (650M)                   & 82.16 $\pm$ 6.75  & 55.80 $\pm$ 24.46 & 26.15 $\pm$ 18.13 \\
    BacLM (350M)                  & 84.17 $\pm$ 6.77  & 60.75 $\pm$ 22.47 & 28.25 $\pm$ 16.67 \\
    BacLM-Prot* (350M)            & 84.43 $\pm$ 6.52  & 61.50 $\pm$ 22.03 & 29.02 $\pm$ 16.12 \\
    \midrule
    \midrule
    Bacformer (26M)               & 87.61 $\pm$ 5.68  & 67.97 $\pm$ 20.73 & 33.84 $\pm$ 18.60 \\
    Bacformer Large (332M)        & \textbf{92.15 $\pm$ 4.20} & \textbf{76.14 $\pm$ 19.59} & \textbf{42.59 $\pm$ 19.54} \\
    \bottomrule
  \end{tabular}%
}
\label{tab:amr_summary_main}
\end{wraptable}

\textbf{Data \& Metrics.} We assemble a cross-species panel from the NIH Antimicrobial Susceptibility Test browser \citep{NCBI_AST_Browser_2025}, covering $26,052$ strains drawn from $38$ bacterial species. After quality control and removal of sparsely sampled drugs, the dataset retains $37$ antibiotics for binary label and $56$ for regression prediction that span diverse classes of antibiotics. For the binary task we use the resistant/susceptible calls and discard any ambiguous entries (Appendix C). For the regression task we extract the raw MIC values, apply a $log1p$ transformation to dampen heavy tails and train a separate linear model for each drug–model pair. For classification, we report AUROC and AUPRC, while for MIC regression, we report $R^2$ and \textit{Pearson} (Appendix C), averaging across antibiotics. Because resistance mechanisms and their genetic determinants are often species-specific and labels are sparse for some drug--species combinations, our primary analysis uses random genome-level splits that permit species to occur across partitions. We also evaluated binary prediction with genera held out: AUROC ranged from $47.03\%$ to $63.75\%$ and AUPRC from $42.53\%$ to $54.70\%$ across methods (Appendix C, Table~\ref{tab:amr_genus_heldout}). This marked reduction supports the primary split, which assesses generalization to new genomes from taxa represented during training rather than transfer to entirely unseen genera.

\textbf{Results.} The bacterial LMs outperform other methods across settings and metrics, thus demonstrating the benefits of leveraging whole-genome context. The performance improvement of bacterial LMs over their ESM backbones indicates the contribution of the epistatic effects \citep{trindade2009positive}, which genome-aware bacterial LMs can capture by modeling interactions between proteins across the genome. pLMs perform better than DNA LMs and mixed-modality LMs, consistent with resistance often arising from coding mutations, with 90\% of characterized resistance-conferring variants residing in coding regions \citep{sandgren2009tuberculosis, farhat2019gwas}. To examine this, we compared BacLM representations derived from \textit{(i)} coding and intergenic sequences jointly, and \textit{(ii)} coding sequences only. The results show that including intergenic sequences slightly reduces performance, suggesting that it mostly dilutes the signal for this task.

\textbf{Impact of genome organisation ablation.} To test how much performance stems from incorporating the genomic order into the model, we applied the same protein-order perturbation to Bacformer Large as described in the above section. This reduced AUROC from $92.05 \pm 4.76\%$ to $88.09 \pm 4.57\%$ and AUPRC from $72.29 \pm 20.27\%$ to $59.59 \pm 20.37\%$ (Appendix~\ref{app:protein_order_perturbation}), again showing that the model relies on the order of the proteins in the genome.

% In both binary and regression setups, bLMs and pLMs tend to outperform DNA LMs. This may be explained by the fact that resistance is usually acquired through the mutation in the coding sequence, with studies showing that 90\% of characterized resistance-conferring variants reside in coding regions \citep{sandgren2009tuberculosis, farhat2019gwas}. Finally, Bacformer Large achieves the best results, implying the importance of epistatic effects on antibiotic resistance \citep{trindade2009positive}, which genome-aware bacterial LMs can capture by modeling interactions between proteins across the genome. Notably, the methods record highly variable performance across antibiotics, underscoring the difficulty of building a single model that generalizes across the resistance mechanisms.

\subsubsection{Phenotypic traits prediction \twemoji[scale=0.35]{microbe}}

Accurately predicting phenotype from a genomic sequence enables \textit{(i)} inference of the biological or ecological function of bacteria and their respective genetic determinants \citep{feldbauer2015prediction}, \textit{(ii)} engineering organisms with the exact metabolic traits needed for diverse applications, such as efficient waste remediation \citep{rafeeq2023genetically}, thus accelerating sustainable industrial bioproduction \citep{lawson2021machine}. Here, the task is to predict a categorical trait. Similarly to the antibiotic resistance prediction task above, to evaluate how well do the gLM representations capture diverse traits, we perform linear probing evaluation, training a separate linear classifier per trait.

\begin{figure}[t]               % use [t] or [h] as you prefer
  \centering
  \includegraphics[width=\textwidth]{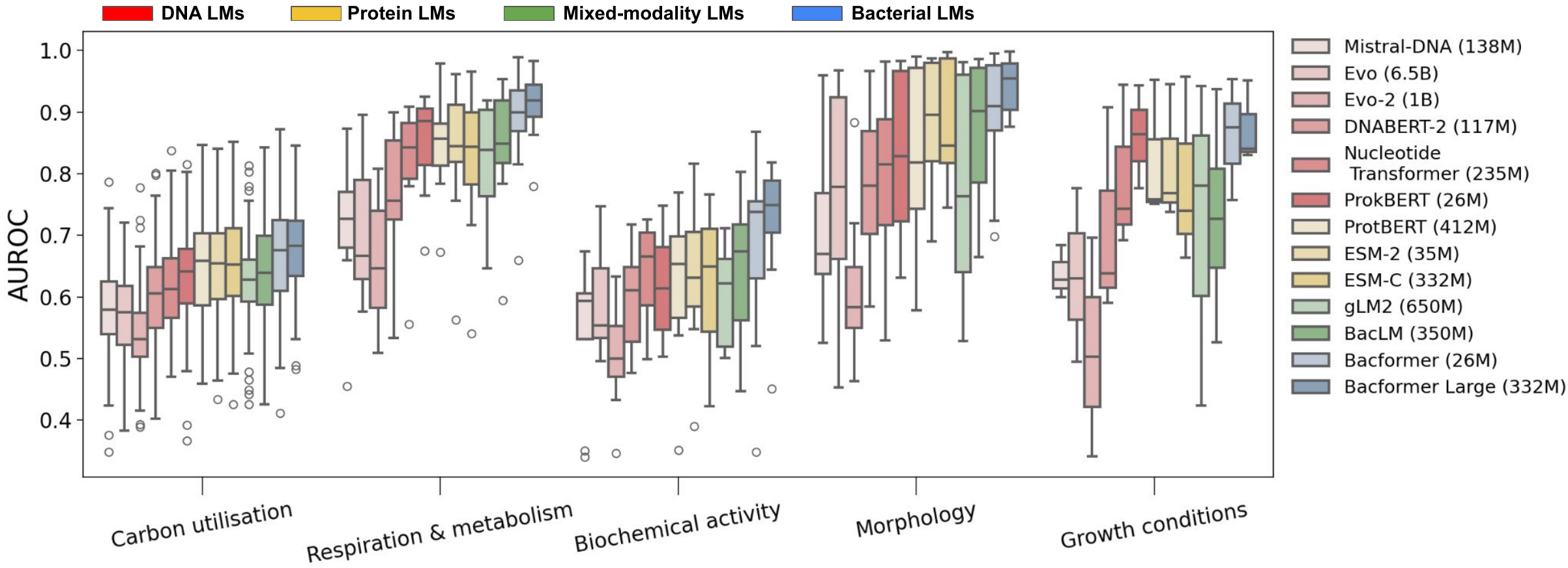}%
  \captionsetup{font=small,skip=1pt,belowskip=0pt}
  \caption{AUROC across diverse phenotypic traits groups and methods. The box spans the inter-quartile range with a line marking the median value.}
  \label{fig:pheno-traits-auroc-groups}
\end{figure}

\textbf{Data \& Metrics.} To create the benchmark we collated large trait inventories \citep{madin2020synthesis, brbic2016landscape, weimann2016genomes}, applied stringent quality filters, including discarding traits with low \textit{Cohen's} $\kappa$ score \citep{cohen1960coefficient} across sources and represented by only a handful of isolates (Appendix C). The final corpus covers 138 discrete phenotypes spanning $15,477$ bacterial species, making it the broadest dataset of its kind and challenging the models to generalize well beyond their training clades. We group traits into functional groups (\ref{fig:pheno-traits-auroc-groups}; Appendix C), which we use later for stratified analysis. As similar genomes often share the same phenotype, we split the data for each phenotype by genus—placing all genomes from a genus in one split and evaluating on held-out genera. We evaluate performance using macro AUROC and AUPRC over phenotype categories.

% restrict the phenotypic traits to categorical traits due to their sufficient number of available samples, and

\textbf{Results.} Similarly to the other whole-genome prediction task, bacterial LMs outperform other methods across metrics and phenotype groups, demonstrating the benefits of modeling contextual interactions among all proteins encoded in the genome (Fig. \ref{fig:pheno-traits-auroc-groups}; Appendix C). The relative difference is especially large for biochemical activity, likely because these phenotypes depend on coordinated pathway-level protein composition and interactions, which Bacformer captures better overall than other models. We also see pLMs performing better on average than DNA LMs and mixed-modality LMs, again highlighting that the whole-genome phenotypes are better captured by considering the protein composition of the genome and that the intergenic sequences contribute less direct signal for these broad functional traits. Finally, overall performance remains moderate—especially for carbon utilization--highlighting considerable room for improvement. Progress will likely require richer contextualized models, environmental metadata, and larger, more balanced phenotype datasets.

\section{Discussion}

Most current genomic datasets and language models treat DNA or proteins as isolated sequences, even though many bacterial functions depend on how genes and proteins are organized across the genome \cite{mcinerney2026genomic}. This limitation is reflected in both pretraining resources, which often provide fragmented sequence collections rather than genome-level data, and evaluation: until now, there has been no comprehensive benchmark for bacterial genomics. BacCorpus addresses this gap by organizing bacterial sequence data at whole-genome scale, enabling models to learn from individual proteins, coding regions, and broader genomic context. Complementing this, BacBench provides the first dedicated evaluation benchmark for bacterial genomics spanning diverse tasks and biological scales.

Across BacBench, results divide clearly by task scale and model family. For gene-level prediction, DNA LMs lag behind, while mixed-modality models, pLMs, and bacterial LMs perform well, indicating that protein-level representations better capture conserved functional motifs. For operons, most model families perform similarly, suggesting that local sequence alone is insufficient. For STRING-derived PPIs, antibiotic resistance, and phenotypic traits, bacterial LMs that explicitly incorporate genomic organisation perform best, with pLMs next. Among DNA LMs, ProkBERT \citep{prokbert2024}, trained on prokaryotic data, achieves the best average performance, highlighting the value of in-domain pretraining. Moreover, we find that including intergenic sequence is not uniformly beneficial and should be used selectively. Overall, these findings argue for scale-aware bacterial genome modeling rather than a single universal representation: isolated protein sequence is often sufficient for local gene-level properties, whereas genome-aware representations become increasingly important when outputs depend on regulatory, physical, or evolutionary relationships across multiple genes or proteins.

\paragraph{Limitations \& Future Work}
Although BacBench spans multiple biological scales, its coverage reflects uneven taxonomic and environmental sampling and sparse, heterogeneous labels. MAG incompleteness, fragmented assemblies, gene-calling errors, and uneven recovery of plasmids and other mobile elements can obscure relevant genomic content. We applied task-specific quality controls to strengthen label provenance: DEG mappings were checked by sequence and identifiers; phenotypes required cross-source Cohen's $\kappa \geq 0.5$ and minimum class sizes; operon labels came from long-read RNA sequencing of five strains in triplicate; and ambiguous or undersampled susceptibility records were excluded. These safeguards reduce, but cannot eliminate, condition dependence, database or annotation errors, and incomplete supervision. MIC measurements also retain assay and censoring uncertainty because values reported as bounds are converted to point estimates; STRING-derived PPI labels are heterogeneous, threshold-dependent proxies for protein association. Cross-model comparisons are descriptive rather than controlled causal tests; a full factorial study across corpus, scale, filtering, modality, architecture, and objective was infeasible given the costs of training and benchmark-wide embedding (BacLM pretraining alone required more than 30{,}000 GPU hours). Our matched BacLM ablations address weight sharing and modality only (Appendix B, Table~\ref{tab:baclm_weight_sharing}; Appendix C, Table~\ref{tab:baclm_modality_ablation}). These resources provide a foundation for future controlled comparisons, broader representation of mobile elements, external validation, and more experimentally grounded labels.

\begin{ack}

We thank Vitor Mendes, Chris Ruis, Maxwell Berk Monconis, Kristina Kordova, Charlie Harris, Timon Schneider, and Paulina Kulyte, for helpful discussions on the study design and manuscript. We thank Anja Hagting for assistance with computational infrastructure. We thank the \textit{SPIRE} authors for help in accessing the genomic sequences.

\textbf{Funding:} This work was supported by: The Wellcome Trust (Discovery Award 226602/Z/22/Z (R.A.F., A.W., A.D., D.A., D.C.A., M.N.)); LifeArc (CF Innovation Hub grant IH001) (R.A.F., A.D., D.A.), INEOS Oxbridge AMR Doctoral training programme (M.N.), NIHR Cambridge Biomedical Research Centre (R.A.F.); Cambridge Centre for AI in Medicine (CCAIM) doctoral training programme (M.W.); Swiss National Science Foundation (SNSF) starting grant TMSGI2\_226252/1 and SNSF grant IC00I0\_23192 (M.B.). We gratefully acknowledge the support of the Peter und Traudl Engelhorn Foundation to R.V.T. This work was performed using resources provided by the Cambridge Service for Data-Driven Discovery (CSD3) operated by the University of Cambridge Research Computing Service, provided by Dell EMC and Intel using Tier-2 funding from the Engineering and Physical Sciences Research Council (capital grant EP/T022159/1), and DiRAC funding from the Science and Technology Facilities Council. The authors acknowledge the use of resources provided by the Isambard-AI National AI Research Resource (AIRR). Isambard-AI is operated by the University of Bristol and is funded by the UK Government’s Department for Science, Innovation and Technology (DSIT) via UK Research and Innovation; and the Science and Technology Facilities Council [ST/AIRR/I-A-I/1023].

\textbf{Competing interests:} The authors disclose no competing interests.
\end{ack}

\bibliographystyle{plainnat}
\bibliography{bib}

\appendix
\renewcommand{\tablename}{Supplementary Table}
\renewcommand{\figurename}{Supplementary Figure}

% restart counters in the appendix
\setcounter{table}{0}
\setcounter{figure}{0}

\section{Additional BacCorpus details}

To compile BacCorpus, we compiled and deduplicated genomes from a number of diverse sources, which included metagenomic and isolate samples. Specifically, we first identified a number of resources which contained a substantial number of taxonomically diverse genomes, listed below:

\begin{itemize}
  \item MGnify v2.0.2 \cite{richardson2023mgnify}
  \item SPIRE v1.0 \cite{schmidt2024mode}
  \item Human Reference Gut Microbiome (HRGM) v2.0 \cite{almeida2021unified}
  \item Genome Taxonomy Database (GTDB) release 226 \cite{parks2022gtdb}
  \item mOTUs DB v4.0 \cite{dmitrijeva2025motus}
  \item AllTheBacteria release 2025-05 \cite{hunt2024allthebacteria}.
\end{itemize}

We downloaded the raw genomic sequences with associated metadata for all the genomes, ensuring we do not duplicate genomes coming from the same sample. We harmonised the associated metadata, which included completeness, contamination, genome size, N50, isolation source, country and more, resulting in a unified metadata file. We implemented a multi-stage quality control pipeline to ensure data integrity across the bacterial genomes. First, we filtered genomes based on CheckM2-derived quality metrics \citep{chklovski2023checkm2}. Genomes were retained if they met three criteria:

\begin{itemize}
    \item \textbf{Completeness} $\geq 50\%$: Ensured sufficient representation of the genome
    \item \textbf{Contamination} $\leq 10\%$: Limited extraneous genetic material
    \item \textbf{Quality score} $\geq 50$: Calculated as $\text{completeness} - 5 \times \text{contamination}$, providing a weighted quality metric that penalizes contamination more heavily
\end{itemize}

We then applied a contig count threshold to exclude highly fragmented assemblies:
\begin{itemize}
    \item \textbf{Number of contigs} $\leq 1{,}000$: Genomes exceeding this threshold were excluded
\end{itemize}

We also applied bounds on genome length to remove obvious assembly artifacts and exclude unusually small or large genomes:
\begin{itemize}
    \item \textbf{Genome length}: 250 kb -- 20 Mb: This range captures typical bacterial genomes while excluding potential contamination events or strain-level variants
\end{itemize}

Finally, we calculated protein density as the number of predicted proteins per megabase of genomic sequence and applied density-based filtering:
\begin{itemize}
    \item \textbf{Protein density}: 500--1{,}500 proteins/Mb: This range filters out genomes with anomalously low (potential undercalling) or high (potential erroneous prediction) protein counts
\end{itemize}

\begin{figure}[h]               % use [t] or [h] as you prefer
  \centering
  \captionsetup{skip=2pt, belowskip=0pt, font=small}
  \includegraphics[width=\textwidth]{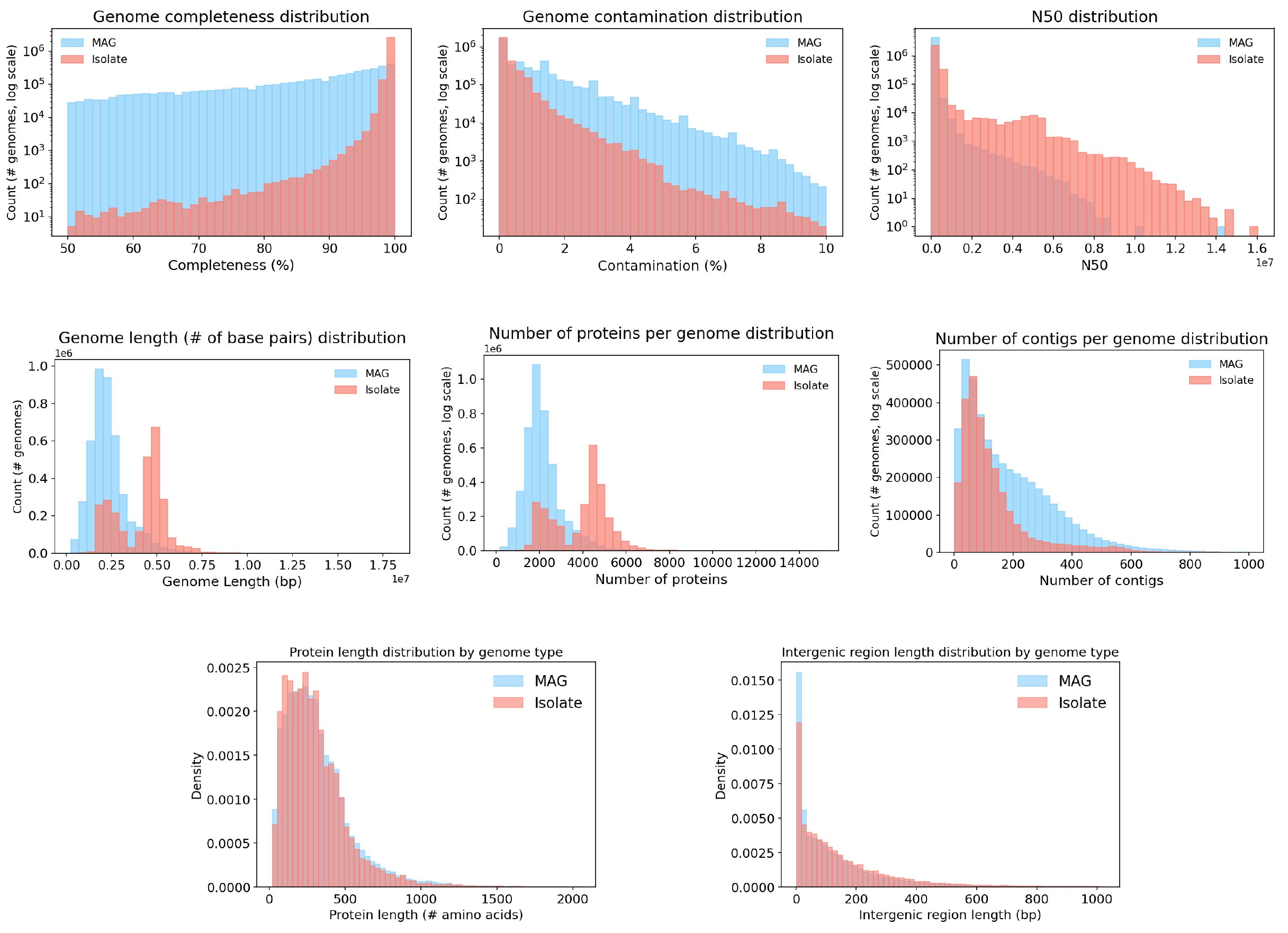}%
  \caption{\textbf{Statistics on BacCorpus100 dataset.} Plots showing distributions across various metrics on the BacCorpus100 dataset stratified by genome type: metagenome-assembled genomes (MAG) and isolate genomes.}
  \label{fig:baccorpus_suppfig1}
\end{figure}

\begin{figure}[h]               % use [t] or [h] as you prefer
  \centering
  \captionsetup{skip=2pt, belowskip=0pt, font=small}
  \includegraphics[width=0.8\textwidth]{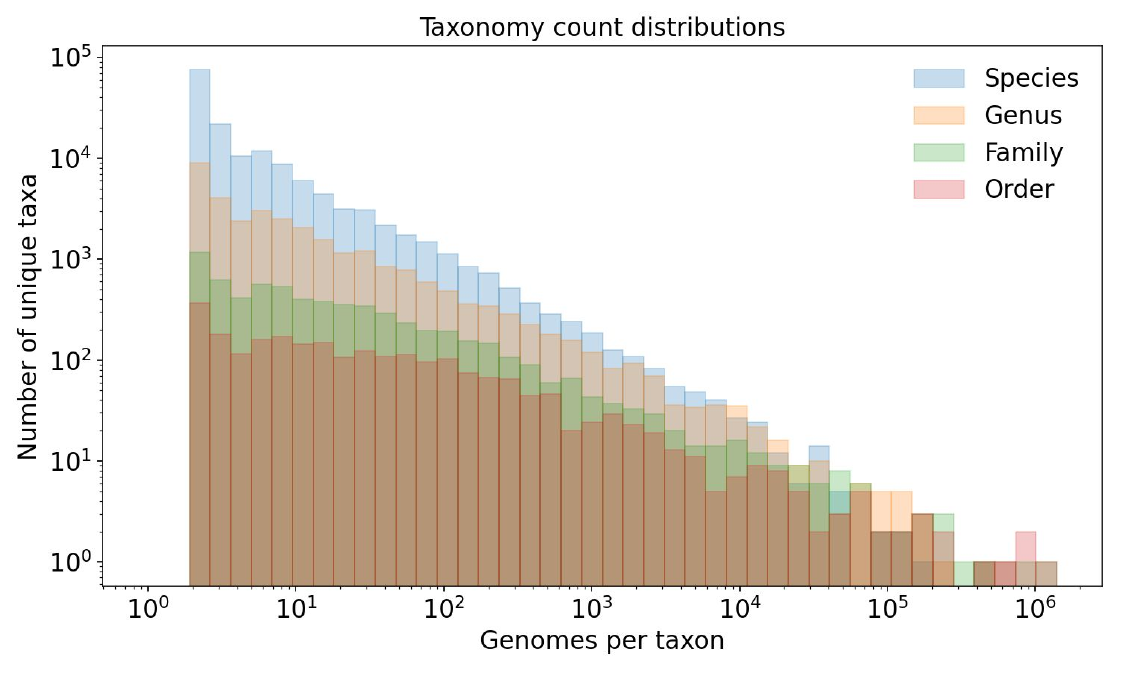}%
  \caption{\textbf{Taxonomy count distributions in BacCorpus100.} Distributions of taxon abundances, measured as the number of genomes assigned to each unique taxon across ranks. These distributions summarize how BacCorpus100 covers bacterial diversity.}
  \label{fig:baccorpus_suppfig2}
\end{figure}

\begin{figure}[h]               % use [t] or [h] as you prefer
  \centering
  \captionsetup{skip=2pt, belowskip=0pt, font=small}
  \includegraphics[width=\textwidth]{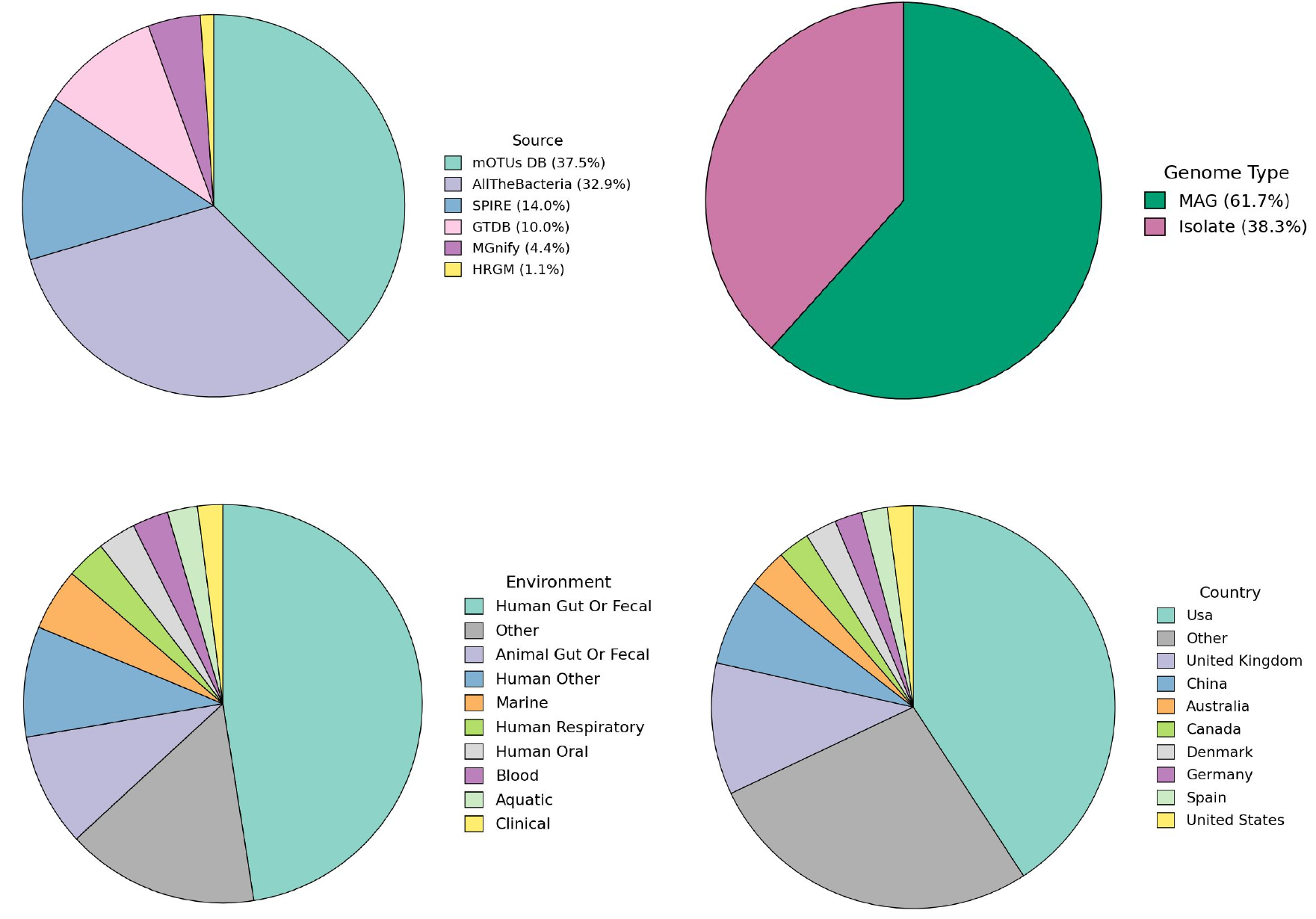}%
  \caption{\textbf{Additional BacCorpus100 statistics.} Pie charts showing BacCorpus100 distributions across sources, genome types, environment and countries.}
  \label{fig:baccorpus_suppfig3}
\end{figure}

After filtering, approximately 6.2M quality-controlled unique input genomes remained before genome-level sketching. Supplementary figures \ref{fig:baccorpus_suppfig1}, \ref{fig:baccorpus_suppfig2} and \ref{fig:baccorpus_suppfig3} show the dataset statistics, including distribution across taxonomic ranks, source, genome type, length distribution of proteins and intergenic regions, environment, country, and more.

\paragraph{Genome annotation}\label{sec:add_genome_annotation}

We annotated all downloaded genomic sequences with predicted coding sequences and intergenic regions using a snakemake pipeline (\url{https://github.com/samhorsfield96/BacCorpusWF}). This pipeline annotates coding sequences using \texttt{pyrodigal} v3.6.3 \cite{larralde2022pyrodigal}, as well as unannotated intergenic regions between genes, returning annotations for each genome in GenBank format. Annotations for all genomes were converted to parquet format and uploaded to HuggingFace(\url{https://github.com/samhorsfield96/BacCorpusWF/blob/main/scripts/generate_parquet.py}).

\paragraph{Genome-level clustering}\label{sec:add_genome_level_deduplication}

We clustered all genomes using sketchlib v0.2.4 (\url{https://docs.rs/sketchlib/latest/sketchlib}). Genomes were sketched in both inverted mode (`sketchlib inverted build'), with $k=21$ and a sketch size of 10, and normal mode (`sketchlib sketch') with $k=21$ and a sketch size of 1000. Genomes were then clustered using the inverted index pre-clustering mode (`sketchlib inverted precluster'), calculating distances between a maximum of 50 nearest neighbours. These sketch-derived distances approximate average nucleotide identity (ANI), a genome-level nucleotide similarity estimate rather than an exact pairwise alignment identity. We selected one representative genome per cluster at each released threshold: 80\%, 85\%, 90\%, 95\%, 98\%, 99\%, and 100\% ANI (\url{https://github.com/samhorsfield96/BacCorpusWF/blob/main/scripts/get_representatives.py}).

\begin{table}[htbp]
\centering
\caption{Numbers of representative genomes at each genome-sketching ANI threshold.}
\label{tab:genome_threshold_counts}
\begin{tabular}{lr}
\toprule
Approximate ANI threshold & Number of genomes \\
\midrule
80\% & 92,257 \\
85\% & 124,342 \\
90\% & 159,152 \\
95\% & 213,049 \\
98\% & 634,467 \\
99\% & 1,774,943 \\
100\% & 6,196,770 \\
\bottomrule
\end{tabular}
\end{table}

\paragraph{Sequence-level clustering}

Genomic LMs are typically trained on protein or DNA sequences. However, at the genome scale, BacCorpus contains substantial sequence redundancy because closely related genomes often encode identical or near-identical proteins and intergenic regions. To create an ML-ready corpus for pretraining, we clustered sequences from BacCorpus to reduce redundancy while retaining representative biological diversity. To do this, we used MMSeqs2 (version \texttt{18.8cc5c}) with sequence identity threshold 0.9 (\texttt{--min-seq-id 0.9}), coverage threshold 0.9 (\texttt{-c 0.9}), coverage mode 0 (\texttt{--cov-mode 0}) and cluster mode 0 (\texttt{--cluster-mode 0}). Identity is amino-acid identity for proteins and nucleotide identity for intergenic DNA; coverage mode 0 requires at least 90\% coverage of both sequences. As the total number of proteins in BacCorpus significantly exceeds the number of sequences we could process in a single MMSeqs2 run (4.3B vs 20B), we employed a hierarchical clustering strategy. Genomes were processed in batches. For each batch, we extracted protein sequences, streamed them into an MMSeqs2 sequence database, ran \texttt{linclust} to cluster sequences, and extracted representatives. This reduced sequence redundancy within each batch before merging. Representative sequences from all batches were then merged iteratively using the following procedure:
\begin{enumerate}
    \item Concatenate representative databases pairwise
    \item Re-cluster the combined set to identify cross-batch redundancy
    \item Extract new representatives
    \item Repeat until all batches are unified
\end{enumerate}

We performed clustering for protein and intergenic (DNA) sequences separately. We removed intergenic DNA sequences shorter than 3 nucleotides because they are too short to provide meaningful biological signal for training. The final clustered dataset contains 940M protein sequences and 1.45B intergenic DNA sequences.

To efficiently estimate the total number of unique proteins in BacCorpus, we used HyperLogLog ($p=16$), a compact probabilistic cardinality sketch, which estimated approximately 4.6B unique sequences.

All datasets are available via HuggingFace at \url{https://huggingface.co/collections/AllTheBacteria/baccorpus}. We thank HuggingFace for support in providing a grant to host the data.

\section{Additional BacLM details}

\paragraph{Model architecture}
BacLM is a mixed-modality genomic language model designed to represent both protein sequences and intergenic DNA within a single architecture. In bacterial genomes, proteins capture coding potential and much of the conserved functional signal, whereas intergenic regions encode regulatory and organizational information such as promoters, terminators, and spacing between neighbouring genes. Modeling both modalities is therefore useful for genome-aware representation learning, especially for tasks in which local genomic context matters. BacLM addresses this setting with a shared encoder: each training example is either a protein sequence or an intergenic DNA sequence, but both are processed by the same Transformer backbone. This design allows the model to share statistical strength across related sequence types, maintain a single reusable representation model, and reduce training and deployment overhead relative to separate modality-specific models.

\paragraph{Model overview.}
BacLM is a Transformer model which takes biological sequences with a shared vocabulary spanning amino-acid, nucleotide, and special tokens as inputs. The backbone uses $L=32$ Transformer layers, hidden size $d=960$, and $H=16$ attention heads. The model operates on sequences of length up to $T=2048$ and uses rotary positional embeddings rather than learned absolute position embeddings. The total number of trainable parameters is approximately $354$M.

\paragraph{Input embedding layer.}
Let $x_{1:T}$ denote the input token sequence and let $m_{1:T}$ denote per-token modality/type identifiers. The input representation is formed by summing a token embedding and a learned modality embedding, followed by input normalization:
\[
\mathbf{h}^{(0)}_i
=
\mathrm{RMSNorm}\!\left(
\mathbf{E}_{\mathrm{tok}}[x_i]
+
\mathbf{E}_{\mathrm{mod}}[m_i]
\right),
\qquad i=1,\dots,T,
\]
where $\mathbf{E}_{\mathrm{tok}} \in \mathbb{R}^{|\mathcal{V}| \times d}$ and $\mathbf{E}_{\mathrm{mod}} \in \mathbb{R}^{M \times d}$ are the token and modality embedding tables, respectively. In practice, the modality embedding indicates whether a position corresponds to a protein token, a nucleic-acid token, or a special/other token.

\paragraph{Transformer stack.}
The backbone is a pre-normalized Transformer stack with rotary multi-head self-attention and a SwiGLU feed-forward sublayer. Writing $\mathbf{H}^{(\ell)} \in \mathbb{R}^{T \times d}$ for the hidden states at layer $\ell$, each layer computes
\[
\widetilde{\mathbf{H}}^{(\ell)}
=
\mathbf{H}^{(\ell-1)}
+
\mathrm{MHA}^{(\ell)}\!\left(
\mathrm{Norm}\!\left(\mathbf{H}^{(\ell-1)}\right);
\mathcal{R}
\right),
\]
\[
\mathbf{H}^{(\ell)}
=
\widetilde{\mathbf{H}}^{(\ell)}
+
\mathrm{FFN}^{(\ell)}\!\left(
\mathrm{Norm}\!\left(\widetilde{\mathbf{H}}^{(\ell)}\right)
\right),
\qquad \ell=1,\dots,L,
\]
where $\mathcal{R}$ denotes rotary position encoding applied to the query and key projections. For each attention head,
\[
\mathbf{Q} = \mathbf{X}\mathbf{W}_Q,\qquad
\mathbf{K} = \mathbf{X}\mathbf{W}_K,\qquad
\mathbf{V} = \mathbf{X}\mathbf{W}_V,
\]
followed by standard scaled dot-product attention with rotary embeddings applied to $\mathbf{Q}$ and $\mathbf{K}$. The feed-forward block uses the SwiGLU nonlinearity:
\[
\mathrm{SwiGLU}(\mathbf{a}, \mathbf{b}) = \mathrm{SiLU}(\mathbf{a}) \odot \mathbf{b}.
\]

\paragraph{Output head.}
Given the final hidden states $\mathbf{H}^{(L)}$, the prediction head first applies a final normalization and then projects to vocabulary logits:
\[
\widehat{\mathbf{H}} = \mathrm{Norm}\!\left(\mathbf{H}^{(L)}\right),
\qquad
\mathbf{Z} = \widehat{\mathbf{H}}\mathbf{W}_{o},
\]
where $\mathbf{W}_{o} \in \mathbb{R}^{d \times |\mathcal{V}|}$. BacLM further applies modality-aware vocabulary masking so that each sequence predicts only from the appropriate alphabet (plus the shared end-of-sequence token). Let $u$ denote the sequence modality and let $\mathcal{V}(u) \subseteq \mathcal{V}$ denote the valid output subset for that modality. The masked logits are
\[
\widetilde{Z}_{i,v}
=
\begin{cases}
Z_{i,v}, & v \in \mathcal{V}(u),\\
-\infty, & v \notin \mathcal{V}(u).
\end{cases}
\]
This masking ensures that protein sequences are trained to predict amino-acid tokens and intergenic sequences are trained to predict nucleotide tokens, while still sharing the same encoder parameters.

\begin{table}[t]
\centering
\small
\begin{tabular}{ll}
\hline
\textbf{Hyperparameter} & \textbf{Value} \\
\hline
Vocabulary size & 36 \\
Tokenization & Character-level \\
Maximum sequence length & 2048 \\
Number of layers $L$ & 32 \\
Hidden size $d$ & 960 \\
Number of attention heads $H$ & 16 \\
Feed-forward activation & SwiGLU \\
Positional encoding & Rotary \\
Dropout & 0.0 \\
Input normalization & RMSNorm \\
\hline
Optimizer & AdamW \\
Learning rate & $5 \times 10^{-5}$ \\
Adam $\beta$ values & $(0.9, 0.95)$ \\
Adam $\epsilon$ & $10^{-8}$ \\
Weight decay & 0.01 \\
Warmup steps & 2000 \\
Learning-rate schedule & Cosine decay \\
Effective global batch size & 4,096 \\
Gradient clipping & 1.0 \\
Training phases & 512k AR (384), 150k AR (2048), 256k MLM (2048) \\
\hline
\end{tabular}
\caption{Model and training hyperparameters for BacLM. AR = autoregressive, MLM= masked language modeling.}
\label{tab:baclm_hparams}
\end{table}

\paragraph{Training.}
We trained BacLM on the BacCorpus sequence dataset clustered at 90\% set described in the previous section, shuffling protein and intergenic sequences together during training. We used 98\% of the corpus for training and held out 1\% each for validation and testing using a random split. We trained both autoregressive and masked variants of BacLM because the two objectives support complementary use cases: autoregressive training supports sequence modeling and generation, whereas masked training is typically more suitable for representation learning in downstream tasks.

BacLM is pretrained on BacCorpus with unsupervised sequence-prediction objectives; BacBench labels are not used during pretraining and are introduced only for downstream task-specific training and evaluation. Thus, there is no benchmark-label leakage into pretraining. We do not, however, enforce sequence-level disjointness between BacCorpus and BacBench, so these results should not be interpreted as demonstrating zero sequence overlap or strict sequence novelty relative to the pretraining corpus.

Following prior work, we first trained an autoregressive BacLM and then used its weights to initialize the masked model \citep{cheng2024training}. Specifically, we trained the autoregressive model in two phases: first for 512{,}000 optimization steps with a short context length of 384 tokens, and then for 150{,}000 additional steps with an extended context length of 2{,}048 tokens. We then initialized the masked model from the autoregressive checkpoint and trained it for 256{,}000 steps at sequence length 2{,}048 using an MLM masking probability of 0.15, monitoring validation loss throughout. We chose the maximum sequence length of 2{,}048 because it covers the vast majority of BacCorpus sequences, including more than 99\% of proteins and more than 99.9\% of intergenic regions.

\paragraph{Computational resources.} The training was performed on 16 NVIDIA GH200 Grace Hopper nodes, where each node consists of 4 H100 Tensor Core GPU (96 GB GPU memory), 288 Grace CPU cores and uses NVIDIA NVLink-C2C as internal interconnect. Hence the total number of GPUs was $16 \times 4 = 64$. The training took almost 20 days, equalling over $30,000$ GPU hours.

\paragraph{Weight sharing ablation}
To study the effect of weight sharing between proteins and intergenic DNA, we trained a smaller BacLM variant with 12 layers, 8 attention heads, and hidden size 480. We randomly sampled 1M sequences from the clustered BacCorpus set and trained autoregressive models for 50 epochs under three settings: protein-only, DNA-only, and joint protein+DNA training. We evaluated all models on the same held-out protein and DNA test sequences and computed per-sequence perplexity. To test whether weight sharing changed performance, we compared the joint model against the corresponding single-modality model using paired tests on log-perplexity values: protein-only versus protein+DNA on held-out protein sequences, and DNA-only versus protein+DNA on held-out DNA sequences. We used paired $t$-tests because each held-out sequence was evaluated by both models, and corrected the two resulting $p$-values using the Holm procedure. This setup isolates the effect of sharing encoder weights across modalities while keeping model scale, training data size, and optimization budget fixed.

The BacLM model weights are available via HuggingFace at \url{huggingface.co/collections/macwiatrak/baclm}.

\begin{table}[ht]
\centering
\small
\caption{Matched BacLM weight-sharing ablation. Values are median per-sequence perplexity on the same held-out sequences; lower is better. Holm-adjusted $p$-values are from paired $t$-tests on log-perplexity.}
\begin{tabular}{lccc}
\toprule
\textbf{Held-out modality} & \textbf{Single-modality model} & \textbf{Joint model} & \textbf{Adjusted $p$} \\
\midrule
Protein & 11.53 & 11.44 & $<10^{-10}$ \\
Intergenic DNA & 3.85 & 3.86 & $<10^{-10}$ \\
\bottomrule
\end{tabular}
\label{tab:baclm_weight_sharing}
\end{table}

\section{Additional BacBench details}

\subsection{Additional Datasets \& Tasks Details}

In this section we outline the dataset details, including the overall and per dataset statistics as well as the preprocessing details. For each dataset we performed additional quality checks which we detail below. All of the genomes across datasets contain genome ID, which can be used to identify the genome source. Finally, we provide metadata on genes, proteins and genomes together with the datasets when available, together with extensive documentation.

\begin{table}[ht]
\small
\centering
\caption{Dataset summary for the five benchmark tasks used in this study.}
\begin{tabular}{lcccc}
\toprule
\textbf{Task} & \textbf{\# Species} & \textbf{\# Genomes} & \textbf{\# Proteins} & \textbf{\# Base pairs} \\
\midrule
Gene essentiality prediction     & 41    & 55      & 193\,k  & 214 MB \\
Operon identification         & 5    & 5      & 22\,k   & 25 MB  \\
Protein–protein interaction prediction   & 215 & 261 & 0.93 M    & 1.08B    \\
Phenotypic traits prediction   & 15\,477 & 24\,462 & 100 M  & 111 GB \\
Antibiotic resistance prediction                & 38    & 26\,052 & 105 M   & 112 GB \\
\bottomrule
\end{tabular}
\label{tab:dataset_summary}
\end{table}

\subsubsection{Gene essentiality prediction}

We obtained bacterial gene essentiality annotations from the Database of Essential Genes (DEG v15, \url{http://origin.tubic.org/deg}) \citep{zhang2004deg}, including metadata, annotations, and the amino-acid and nucleotide sequences provided by DEG. Because DEG is organized at the gene level rather than the genome level, we used the RefSeq genome identifiers in DEG to retrieve the corresponding assemblies from NCBI GenBank (\url{https://www.ncbi.nlm.nih.gov/genbank/}) in both DNA and protein sequence modalities. We then mapped DEG essential genes back to genes in the downloaded genomes using a multi-step matching procedure based on exact protein-sequence matches, locus tags, UniProt IDs, protein IDs, gene names, and length-based matches with more than 90\% identity. This strategy maximized correct assignments and resolved ambiguous cases using locus tags or other identifiers when available. Of the 66 genomes present in DEG, we removed duplicate genomes, leaving 55 genomes in the final dataset. For each genome, we retain protein and DNA sequences together with gene-level metadata including strand, start, end, and related annotations. The final dataset contains 193,213 proteins, out of which 21,626 are labelled as essential and 171,587 are non-essential.

\begin{figure}[h]
  \centering
  \includegraphics[width=0.6\textwidth]{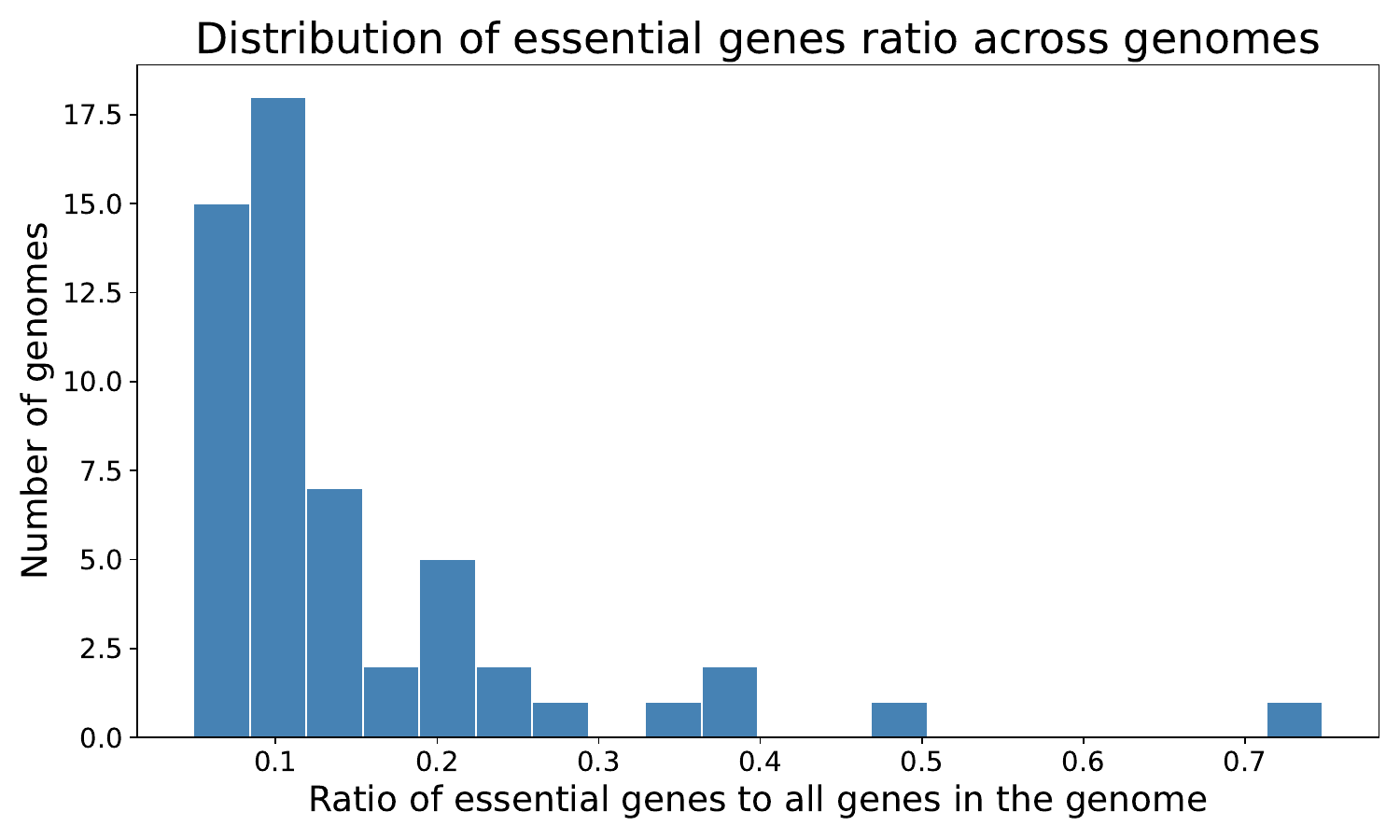}
\end{figure}

\textbf{Split.} We annotated each genome with its genus and used a phylogeny-aware split at the genus level, assigning entire genera to the training, validation, and test sets in a 60/20/20\% ratio. This prevents closely related genomes from the same genus from appearing in different splits. 

The datasets are available at \url{https://huggingface.co/datasets/macwiatrak/bacbench-essential-genes-protein-sequences} (protein sequences) and \url{https://huggingface.co/datasets/macwiatrak/bacbench-essential-genes-dna} (DNA).

\subsubsection{Operon identification}

Due to the lack of reliable whole-genome operon annotations, we performed long-read RNA sequencing to annotate operons across five distinct strains, processing three independent biological replicates for each strain.

\paragraph{Bacterial strains and culture conditions.}
Five bacterial strains were used in this experiment: \textit{Staphylococcus aureus RN450} (\textit{S.\ aureus} RN450), \textit{Mycobacterium abscessus} ATCC 19977 (\textit{M.\ ab}), $\Delta$leuD $\Delta$panCD \textit{Mycobacterium tuberculosis} H37Rv 102J23 ($\Delta$leuD $\Delta$panCD \textit{M.\ tb}), \textit{Pseudomonas aeruginosa} PAO1, and \textit{Escherichia coli DH5$\alpha$}.  
Each strain was cultured in triplicate under nutrient-rich conditions until mid-exponential phase ($OD_{600}=0.4$–$0.6$) was reached.

\paragraph{RNA isolation.}
Cells were harvested by centrifugation and processed for total RNA extraction using the MasterPure Complete DNA and RNA Purification Kit (Lucigen) with strain-specific modifications: 
For \textit{S.\ aureus} RN450, cell pellets were pre-treated with lysostaphin (Tris buffer, pH 8.0) at 37 °C for 30 min to aid lysis.  
For the mycobacterial strains (\textit{M.\ ab} and $\Delta$leuD $\Delta$panCD \textit{M.\ tb}), cells were mechanically disrupted by bead beating in lysis buffer, followed by extraction with the standard kit protocol.  
Isolated RNA was treated twice with TURBO DNase (Invitrogen) to remove residual genomic DNA and purified using RNA Clean \& Concentrator columns (Zymo Research).  
RNA integrity was assessed on an Agilent TapeStation RNA ScreenTape system, and concentrations were measured with a Qubit fluorometer (Invitrogen).

\paragraph{Library preparation and sequencing.}
For each replicate, 1,000 ng of total RNA underwent rRNA depletion with riboPOOLs (siTOOLs Biotech).  
The depleted RNA was polyadenylated with poly(A) polymerase (PAP) in the presence of a manganese catalyst, adding 50–90 adenosines per molecule.  
cDNA libraries were prepared with the Nanopore cDNA-PCR kit, pooled and sequenced on a PromethION device equipped with R10 flow cells (Oxford Nanopore Technologies).

\paragraph{Long-read RNA sequencing data preprocessing.}

For each sequenced strain, the following genome assemblies and gene annotations from NCBI RefSeq were used: \texttt{GCF\_000013425.1} (\textit{Staphylococcus aureus RN450}), \texttt{GCF\_000069185.1} (\textit{Mycobacterium abscessus ATCC 19977}), \texttt{GCF\_000195955.2} ($\Delta$leuD $\Delta$panCD \textit{Mycobacterium tuberculosis H37Rv 102J23}), \texttt{GCF\_000006765.1} (\textit{Pseudomonas aeruginosa PAO1}), and \texttt{GCF\_002899475.1} (\textit{Escherichia coli DH5$\alpha$}).

ONT reads from each replicate were polished with Pychopper (v2.7.10), polyA tails longer than 10 bases and sequencing adapters were trimmed using cutadapt and mapped against the genome assemblies using Minimap2 (v2.29)\citep{li2018minimap2} and Samtools (v1.22) \citep{samtools}. Candidate operons were identified from read alignments spanning at least two genes on the same strand and then extended by combining overlapping candidates at most 50 base pairs apart. Operons were then collated from the triplicates for each strain and used as our operon annotations.

\textbf{Split.} We evaluate the operon identification in a zero-shot manner, therefore, we do not split the data into train, validation and test splits and use the entire dataset as a test set.

% \begin{figure}[ht]
%   \centering
%   % adjust the width fraction as needed
%   \includegraphics[width=0.5\linewidth]{figures/n_operons_per_strain.pdf}
%   \captionsetup{font=small,skip=0pt,belowskip=0pt}
%   \caption{Number of operons available per strain after preprocessing and quality checks.}
%   \label{fig:operons_per_strain}
% \end{figure}

% \begin{figure}[ht]
%   \centering
%   % adjust the width fraction as needed
%   \includegraphics[width=0.9\linewidth]{figures/operon_size_stats.pdf}
%   \captionsetup{font=small,skip=0pt,belowskip=0pt}
%   \caption{Distribution of operons across sizes (number of genes) after preprocessing and quality checks. Operon sizes across all operons (left). Operons sizes across operon size bins used for evaluation (right).}
%   \label{fig:operon_size_stats}
% \end{figure}

The datasets are available at \url{https://huggingface.co/datasets/macwiatrak/operon-identification-long-read-rna-sequencing-protein-sequences} (protein sequences) and \url{https://huggingface.co/datasets/macwiatrak/operon-identification-long-read-rna-sequencing-dna} (DNA).

\subsubsection{Protein-protein interaction prediction (STRING-derived)}

We downloaded data from STRING DB (\url{https://string-db.org/cgi/download}), selected bacterial organisms, and sampled 261 genomes across 215 genera to balance phylogenetic breadth and computational tractability. STRING's combined score integrates genomic context, co-expression, databases, text mining, and experimental evidence; it is a confidence score for protein association, not a uniform set of physical interactions. We matched STRING protein sequences to GenBank genomes to obtain corresponding DNA sequences. We define a positive PPI label when the combined score is $\geq 0.6$; scores below this threshold are operational, threshold-derived negatives and are not curated or experimentally verified non-interactions. We swept cutoffs on validation data and selected $0.6$ as a common, moderately stringent operating point that filters weaker scores than $0.4$ without restricting the task to only the most stringent $0.8$ and $0.9$ labels. This fixed cutoff supports consistent cross-model comparisons; it is not intended as a universally optimal threshold.

\begin{table}[ht]
\centering
\small
\caption{Sensitivity of Bacformer Large zero-shot PPI prediction to the STRING cutoff on held-out test genomes. AUROC, AUPRC, and geometric mean are reported as fractions; geometric mean is $\sqrt{\mathrm{AUROC}\times\mathrm{AUPRC}}$.}
\label{tab:ppi_threshold_sensitivity}
\begin{tabular}{cccc}
\toprule
STRING cutoff & AUROC & AUPRC & Geometric mean \\
\midrule
0.4 & 0.6880 & 0.4963 & 0.5843 \\
0.6 & 0.7209 & 0.3751 & 0.5200 \\
0.8 & 0.7558 & 0.2813 & 0.4611 \\
0.9 & 0.7837 & 0.2391 & 0.4329 \\
\bottomrule
\end{tabular}
\end{table}

As the cutoff rises, increasingly selective positive labels reduce class prevalence; AUROC increases while prevalence-sensitive AUPRC decreases. The $0.4$ cutoff yields the highest AUPRC and geometric mean, whereas $0.9$ yields the highest AUROC. This trade-off underscores that the chosen $0.6$ cutoff is a practical common operating point rather than an optimum for every metric.

\paragraph{Split.} We used a phylogeny-aware split at the genus level, assigning entire genera to the training, validation, and test sets in a 60/20/20\% ratio. This prevents closely related genomes from the same genus from appearing in different splits.

The datasets are available at \url{https://huggingface.co/datasets/macwiatrak/bacbench-ppi-stringdb-protein-sequences-small} (protein sequences) and \url{https://huggingface.co/datasets/macwiatrak/bacbench-ppi-stringdb-dna-small} (DNA).

\subsubsection{Antibiotic resistance prediction}

We leveraged the antibiotic sensitivity readings from the NCBI AST browser (\url{https://www.ncbi.nlm.nih.gov/pathogens/ast}), which contains hundreds of thousands of antibiotic-susceptibility test (AST) records for a diverse set of antibiotics. Using the genome assembly identifiers provided by the NCBI AST browser, we downloaded the DNA and protein sequences for each genome from the NCBI GenBank (\url{https://www.ncbi.nlm.nih.gov/genbank/}) and matched them with the antibiotic resistance readings. This left us with $26,052$ unique genomes with matched antibiotic resistance labels. We then processed the antibiotic resistance readings into \textit{(i)} binary and \textit{(ii)} regression labels described below.

\textbf{Binary.} For binary prediction, antibiotic sensitivity labels from NCBI AST browser of either \emph{sensitive} (S) or \emph{resistant} (R) were used for training and testing.  If the antibiotic sensitivity test had no S/R label, they were not included. We remove antibiotics which 1) have less than $500$ available unique genomes in total, and 2) have less than $50$ unique genomes per class. This is motivated by the need to ensure that every classifier is trained on a sufficiently large and reasonably balanced data set; with fewer than 500 genomes overall, or fewer than 50 genomes in either class, the resulting model would suffer from poor statistical power and unreliable performance estimates. This resulted in 37 unique antibiotics. The Supp. Table \ref{tab:amr_binary_counts} shows the number of available genomes per drug, including the number of susceptible and resistant genomes. The number of available readings varies strongly between antibiotics, which partly explains the high variance between the per drug performance.

\begin{table}[ht]
\scriptsize
\centering
\caption{Number of resistant, susceptible, and total labelled genomes for every antibiotic in the binary prediction setting.}
\begin{tabular}{lrrr}
\toprule
\textbf{Drug} & \textbf{\#\,Resistant} & \textbf{\#\,Susceptible} & \textbf{\#\,Total} \\
\midrule
amikacin                       &  7353 &   588 &   7941 \\
ampicillin                     & 10052 &  6211 &  16263 \\
amoxicillin--clavulanic acid   & 12458 &  1683 &  14141 \\
azithromycin                   & 10497 &  2509 &  13006 \\
cefazolin                      &  1666 &  1897 &   3563 \\
cefepime                       &  3237 &  1188 &   4425 \\
cefotaxime                     &   566 &   446 &   1012 \\
cefoxitin                      & 12463 &  3902 &  16365 \\
ceftazidime                    &  2362 &   717 &   3079 \\
ceftriaxone                    & 13385 &  3469 &  16854 \\
ciprofloxacin                  & 17353 &  4280 &  21633 \\
clindamycin                    &  4327 &   337 &   4664 \\
ertapenem                      &  7708 &   373 &   8081 \\
erythromycin                   &  5605 &  1860 &   7465 \\
fosfomycin                     &  1186 &   396 &   1582 \\
gentamicin                     & 18242 &  2951 &  21193 \\
imipenem                       &  8485 &   409 &   8894 \\
kanamycin                      &  3768 &   410 &   4178 \\
levofloxacin                   &  3302 &  1106 &   4408 \\
meropenem                      & 11320 &   811 &  12131 \\
nalidixic acid                 &  1262 &   780 &   2042 \\
nitrofurantoin                 & 10535 &  5316 &  15851 \\
oxacillin                      &  6929 &   762 &   7691 \\
piperacillin--tazobactam       &  3294 &   968 &   4262 \\
rifampin                       &   611 &   354 &    965 \\
streptomycin                   & 11965 &  2442 &  14407 \\
sulfamethoxazole               &  3770 &   707 &   4477 \\
sulfisoxazole                  &  1569 &   323 &   1892 \\
tetracycline                   &  6936 &  3242 &  10178 \\
tigecycline                    &   662 &   357 &   1019 \\
trimethoprim                  &  2617 &   582 &   3199 \\
ampicillin--sulbactam          &  1632 &   451 &   2083 \\
aztreonam                      &  2530 &   728 &   3258 \\
ceftaroline                    &   611 &   152 &    763 \\
chloramphenicol                &  5345 &  1016 &   6361 \\
colistin                       &   572 &   290 &    862 \\
daptomycin                     &   492 &   131 &    623 \\
\bottomrule
\end{tabular}
\label{tab:amr_binary_counts}
\end{table}

\begin{figure}[ht]
  \centering
  % adjust the width fraction as needed
  \includegraphics[width=1.\linewidth]{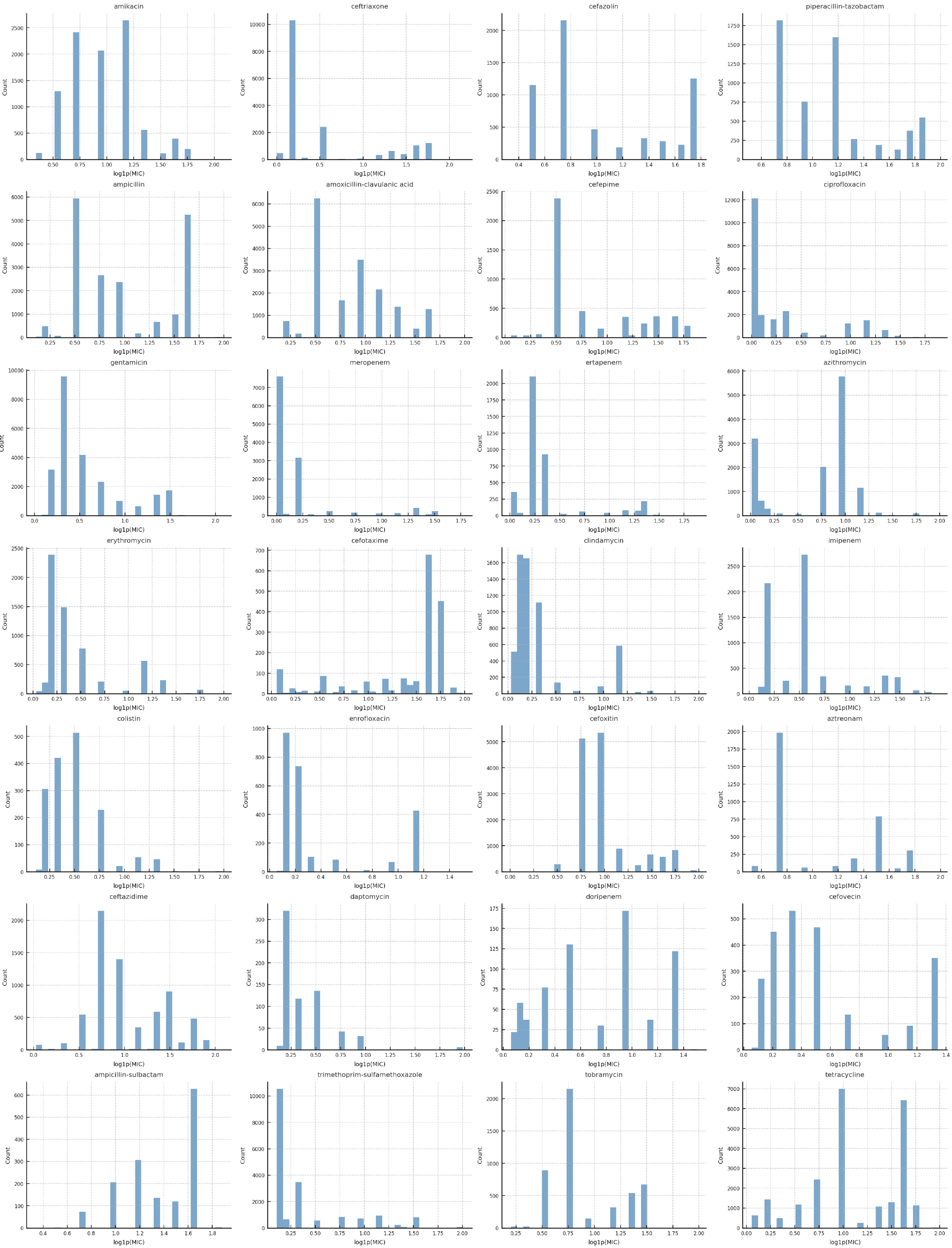}
  \captionsetup{font=small,skip=0pt,belowskip=0pt}
  \caption{The $log1p$(MIC) distribution per antibiotic (1/2).}
  \label{fig:mic_1}
\end{figure}

\begin{figure}[ht]
  \centering
  % adjust the width fraction as needed
  \includegraphics[width=1.\linewidth]{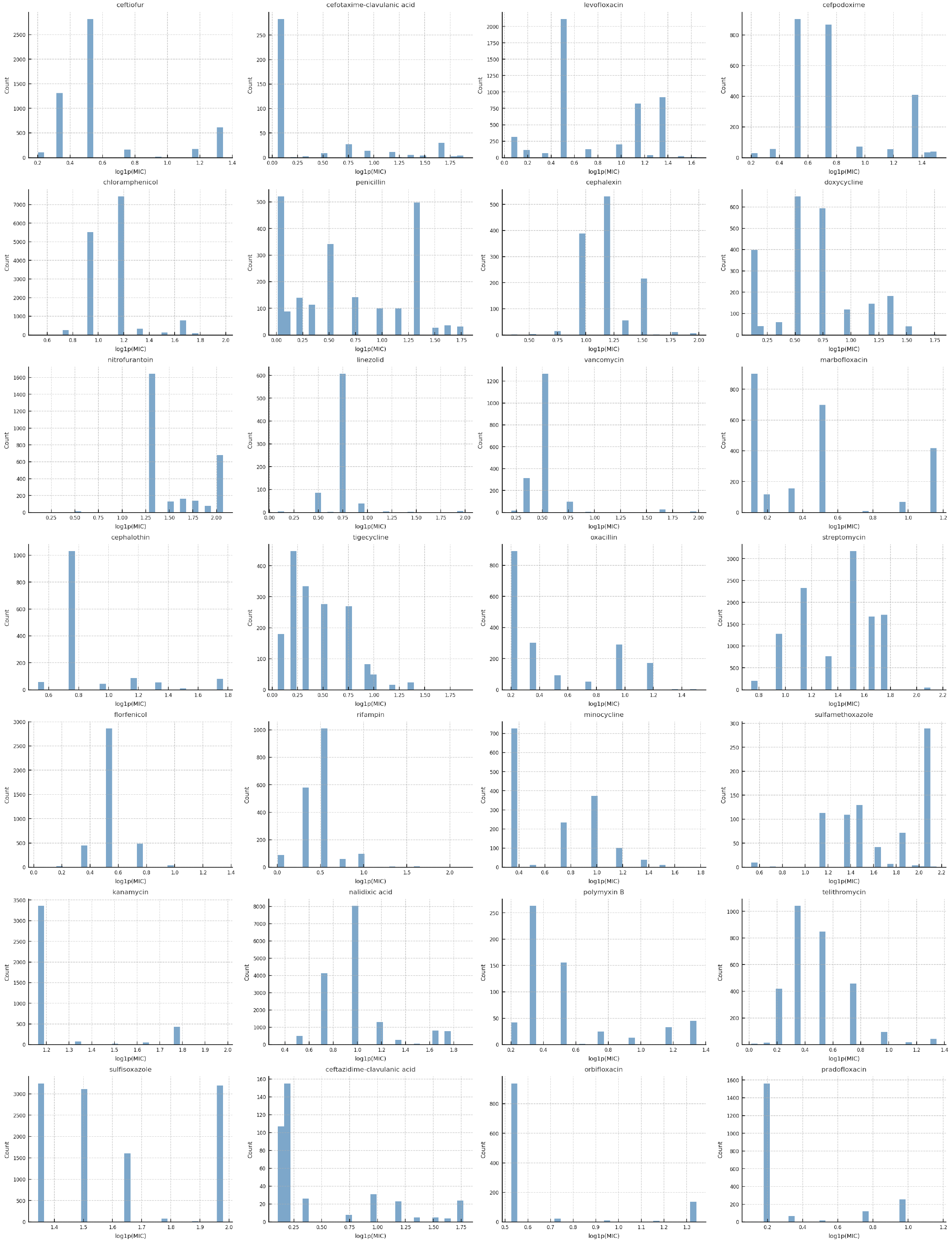}
  \captionsetup{font=small,skip=0pt,belowskip=0pt}
  \caption{The $log1p$(MIC) distribution per antibiotic (2/2).}
  \label{fig:mic_2}
\end{figure}

\textbf{Regression.} For regression MIC prediction, NCBI AST browser quotes minimum inhibitory concentrations (MICs) as $<x$, $\leq x$, $=x$, $\geq x$ and $>x$.  These strings were translated to an actual number $(y)$ by $y=x$ if NCBI quoted MIC=$x$, $\leq x$ or $\geq x$; $y = 2 \times x$ if MIC quoted as MIC $> x$, and $y = 0.5 \times x$ if MIC was $< x$. We filter out antibiotics with less than 500 available readings to ensure that the models are trained on a sufficiently large sample. This resulted in 56 antibiotics. To dampen the long tails, we normalized the MIC with a $log1p$ transformation. The final MIC distributions per antibiotic can be found in Supp. Fig \ref{fig:mic_1} \& \ref{fig:mic_2}. 

For the supplementary genus-held-out binary analysis, genomes from each genus were kept in the same partition. The held-out genus results are reported in Table~\ref{tab:amr_genus_heldout}.

\paragraph{Split.} Because many antibiotics have relatively few labelled strains and because resistance mechanisms are often species-specific, we do not use a genus-level phylogeny-aware split for this task. Instead, for each antibiotic and random seed, we perform a random train/validation/test split in a 70/10/20\% ratio, tune the model on the validation set, and report performance on the held-out test set. We repeat this procedure across three random splits to reduce sensitivity to a single partition of the data.

The datasets are available at \url{https://huggingface.co/datasets/macwiatrak/bacbench-antibiotic-resistance-protein-sequences} (protein sequences) and \url{https://huggingface.co/datasets/macwiatrak/bacbench-antibiotic-resistance-dna} (DNA).

\FloatBarrier

\subsubsection{Phenotypic traits prediction}

\begin{figure}[ht]
  \centering
  % adjust the width fraction as needed
  \includegraphics[width=0.9\linewidth]{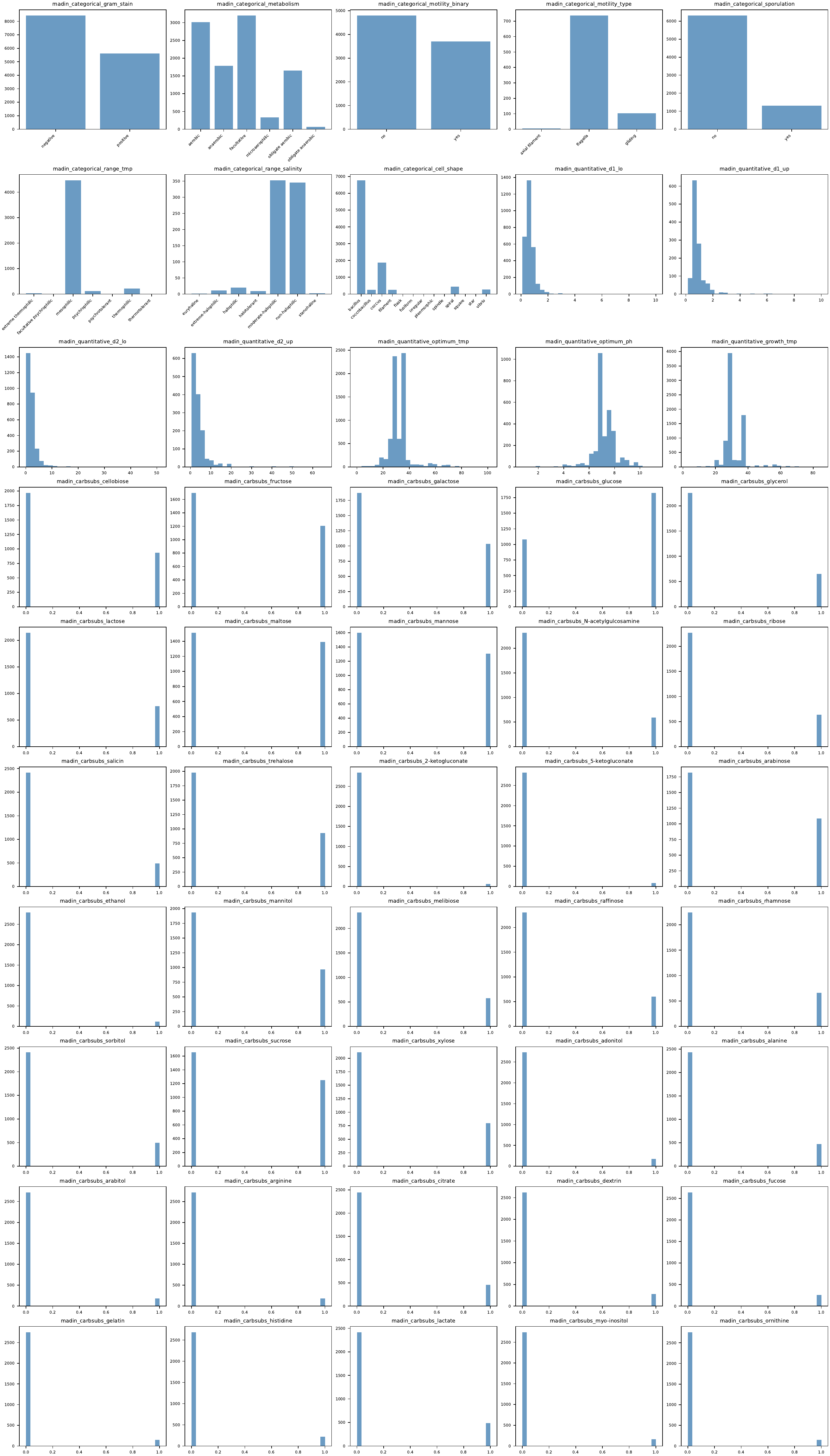}
  \captionsetup{font=small,skip=0pt,belowskip=0pt}
  \caption{The distribution of phenotypic traits labels (1/4).}
  \label{fig:pheno_traits1}
\end{figure}

\begin{figure}[ht]
  \centering
  % adjust the width fraction as needed
  \includegraphics[width=1.0\linewidth]{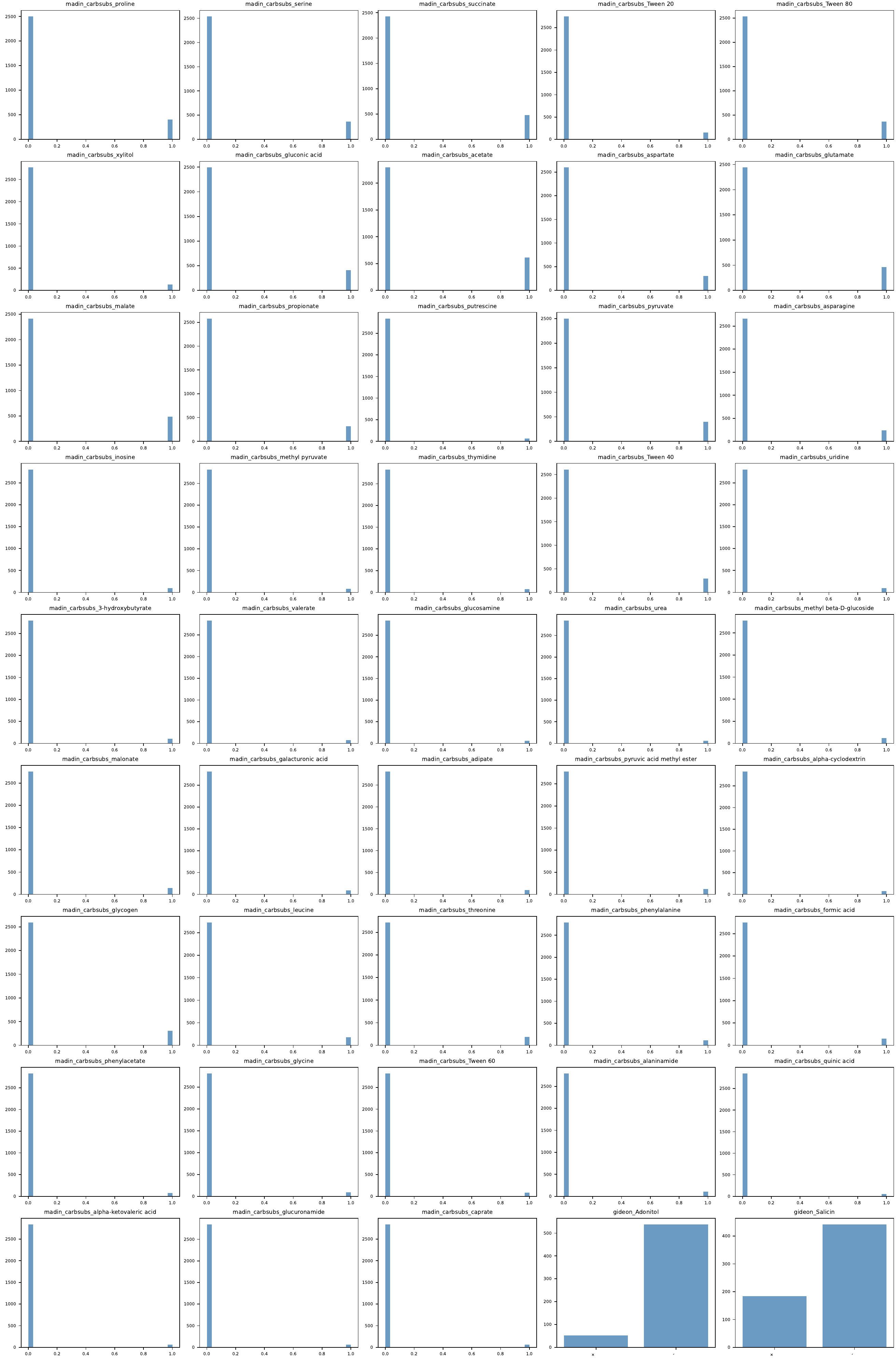}
  \captionsetup{font=small,skip=0pt,belowskip=0pt}
  \caption{The distribution of phenotypic traits labels (2/4).}
  \label{fig:pheno_traits2}
\end{figure}

\begin{figure}[ht]
  \centering
  % adjust the width fraction as needed
  \includegraphics[width=1.\linewidth]{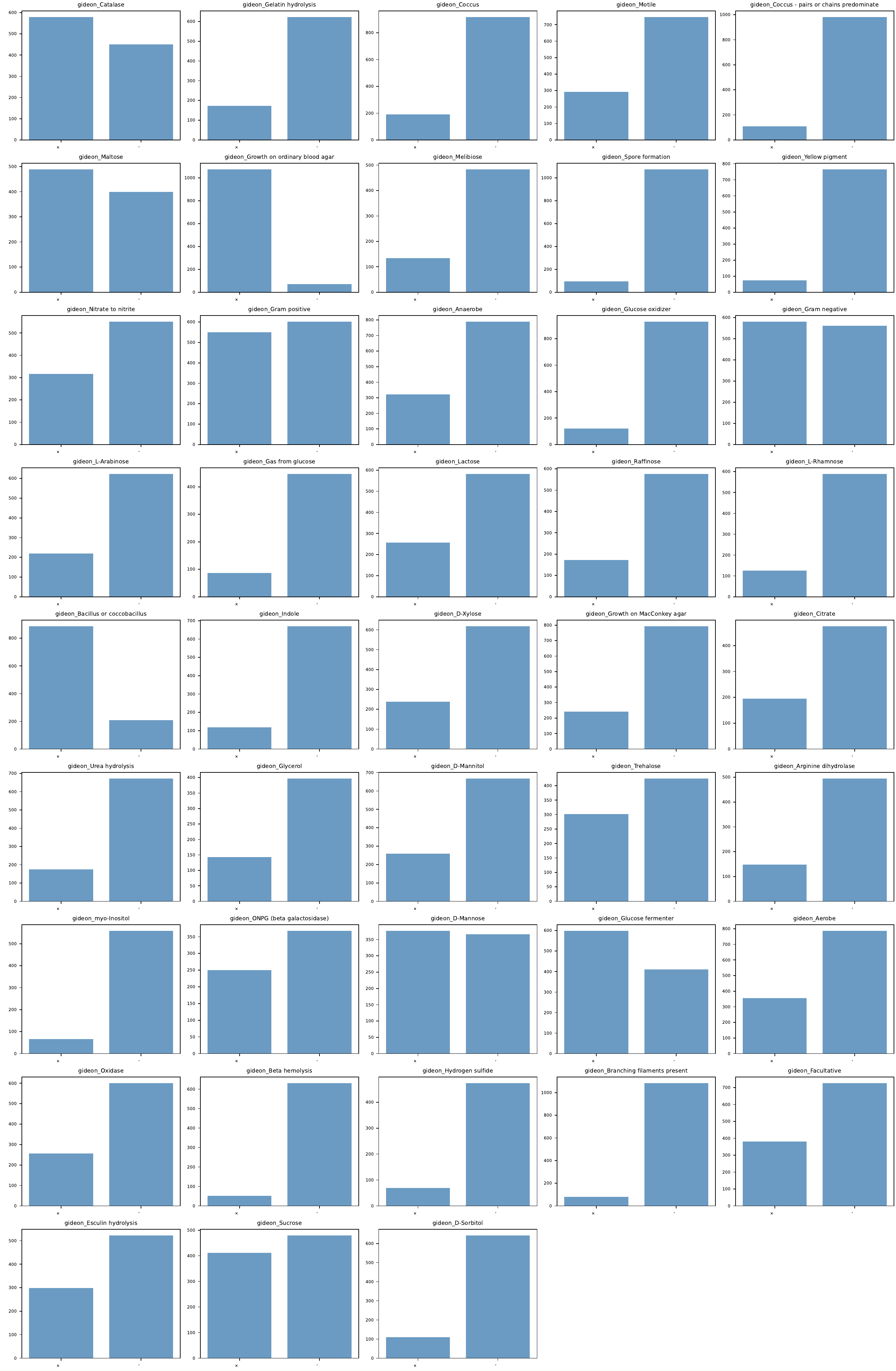}
  \captionsetup{font=small,skip=0pt,belowskip=0pt}
  \caption{The distribution of phenotypic traits labels (3/4).}
  \label{fig:pheno_traits3}
\end{figure}

We collected phenotypic trait annotations by collating two major sources \citep{madin2020synthesis, weimann2016genomes}. We prepend each label with its source name so that the provenance of every annotation is explicit and potential name collisions between the two catalogues are avoided. When the same trait was present in both sources, we quantified agreement using Cohen's $\kappa$ \cite{cohen1960coefficient} and removed traits with $\kappa$ below $0.5$, as these showed insufficient agreement between sources. Using the taxonomy IDs and assembly accessions provided in the phenotypic-trait datasets, we downloaded the associated genome DNA and protein sequences from NCBI GenBank (\url{https://www.ncbi.nlm.nih.gov/genbank/}). We restricted the benchmark to categorical phenotypes and filtered out traits with fewer than $500$ genomes to ensure that models were trained and evaluated on a sufficiently large sample. Additionally, we removed classes with fewer than $50$ samples. This resulted in $138$ unique phenotypes across $24{,}462$ genomes. We grouped the phenotypic traits into five distinct categories according to the type of biological information they capture (Supp. Table \ref{tab:phenotype_groups}). The label distributions for each trait are shown in Supp. Fig. \ref{fig:pheno_traits1}-\ref{fig:pheno_traits3}, highlighting substantial variation in the number of available labels across traits, which in turn affects final performance.

\paragraph{Split.} For each phenotype, we split the data into $60 / 20 / 20$ train, validation and test partitions respectively. As similar genomes often share the same phenotype, we split the data for each phenotype by genus—placing all genomes from a genus in one split—and evaluate on held-out genera, enforcing generalization to phylogenetically distant strains. Because many traits are rare, we repeat this procedure across 3 independent runs with different data splits to improve robustness and obtain more stable performance estimates.

The datasets are available at \url{https://huggingface.co/datasets/macwiatrak/bacbench-phenotypic-traits-protein-sequences} (protein sequences) and \url{https://huggingface.co/datasets/macwiatrak/bacbench-phenotypic-traits-dna} (DNA).

\begin{table}[ht]
\centering
\caption{Phenotype groups and their associated phenotypes. The name before the first "\_" symbolizes the dataset source. \emph{madin} phenotypes were extracted from \cite{madin2020synthesis} and \emph{gideon} from \cite{weimann2016genomes}.}
\scriptsize                                % smaller font
\begin{tabular}{p{2.5cm} p{10cm}}
\toprule
\textbf{Phenotype group} & \textbf{Phenotype} \\
\midrule
\textbf{Biochemical Activity} & gideon\_Gelatin hydrolysis, gideon\_Indole, gideon\_Urea hydrolysis, gideon\_Methyl red, gideon\_VP (Voges Proskauer), gideon\_beta-Gal (beta-galactosidase), gideon\_Beta hemolysis, gideon\_Hydrogen sulfide, gideon\_Esculin hydrolysis \\
\textbf{Carbon Utilization} & madin\_carbsubs\_cellobiose, madin\_carbsubs\_glucose, madin\_carbsubs\_glycerol, madin\_carbsubs\_lactose, madin\_carbsubs\_maltose, madin\_carbsubs\_mannitol, madin\_carbsubs\_sucrose, madin\_carbsubs\_xylose, gideon\_D-Arabitol, gideon\_D-Mannose, gideon\_Sucrose, gideon\_D-Sorbitol \\
\textbf{Growth Conditions} & madin\_categorical\_range\_tmp, madin\_categorical\_range\_pH, madin\_quantitative\_optimum\_tmp, madin\_quantitative\_optimum\_pH, madin\_quantitative\_optimum\_O2, madin\_quantitative\_growth\_rate, gideon\_Growth on ordinary blood agar, gideon\_Growth on MacConkey agar \\
\textbf{Morphology} & madin\_categorical\_gram\_stain, madin\_categorical\_sporulation, madin\_categorical\_cell\_shape, madin\_quantitative\_average\_cell\_size, gideon\_Motility, gideon\_Spores, gideon\_Shape: bacillus or coccobacillus, gideon\_Branching filaments present \\
\textbf{Respiration Metabolism} & madin\_categorical\_metabolism, gideon\_Nitrate reduction, gideon\_Alanine aminopeptidase, gideon\_O/F glucose oxidizer, gideon\_Gas from glucose, gideon\_Glucose fermenter, gideon\_Aerobe, gideon\_Oxidase, gideon\_Facultative \\
\bottomrule
\end{tabular}
\label{tab:phenotype_groups}
\end{table}

\begin{figure}[ht]
  \centering
  % adjust the width fraction as needed
  \includegraphics[width=1.\linewidth]{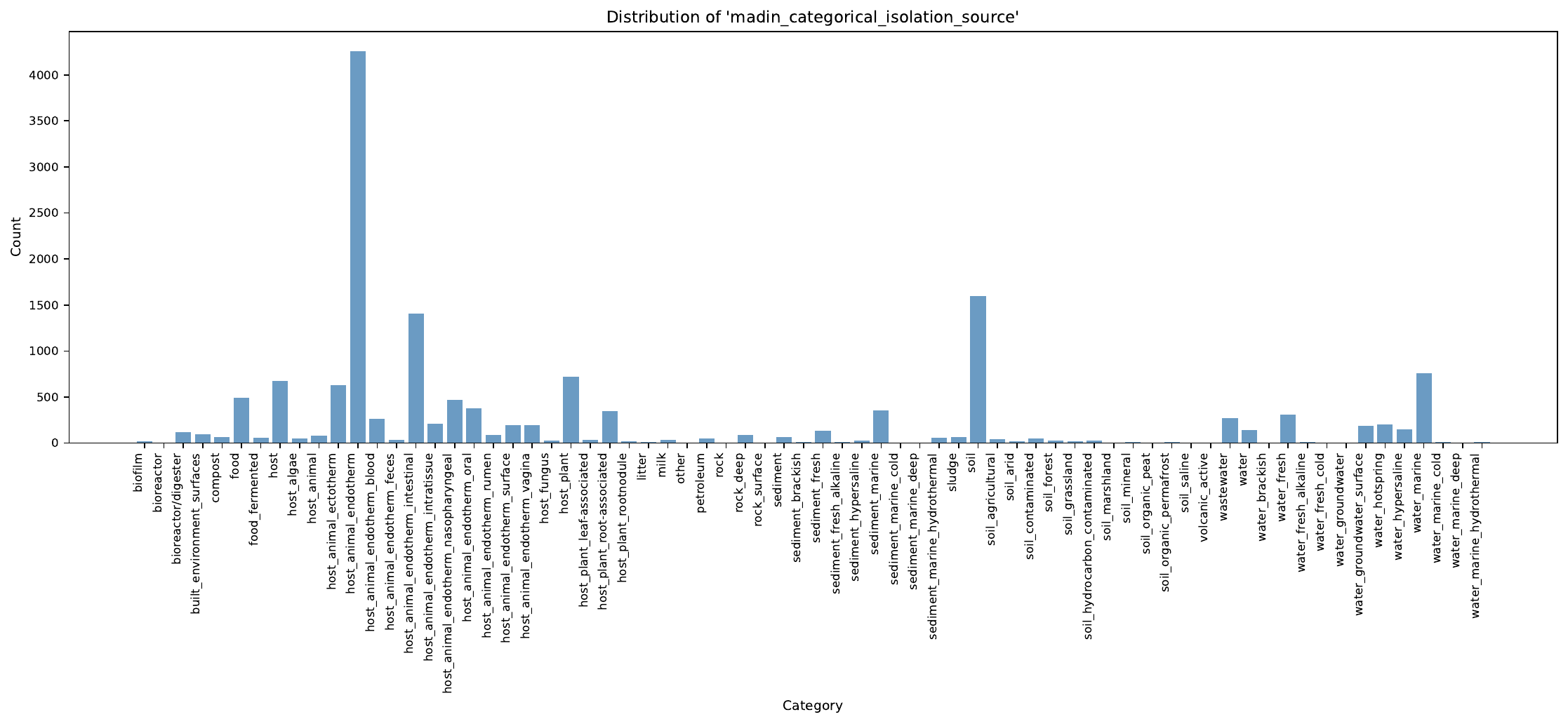}
  \captionsetup{font=small,skip=0pt,belowskip=0pt}
  \caption{The distribution of phenotypic traits labels (4/4).}
  \label{fig:pheno_traits4}
\end{figure}

\FloatBarrier

\subsection{Limitations and interpretation}

BacBench's scale does not eliminate biases inherited from its sources: public sequencing and phenotype collections are uneven across taxa, environments, and experimental conditions. Completeness filters reduce, but cannot eliminate, missing sequence in metagenome-assembled genomes (MAGs); fragmented contigs can also complicate gene calling and annotation transfer. Plasmids and other mobile elements may be inconsistently assembled or represented, despite their relevance to bacterial traits. Phenotype labels can vary with growth conditions and source-study protocols. Minimum inhibitory concentration (MIC) values reported as bounds are converted to point estimates in our preprocessing, so these labels retain uncertainty from both assay variation and censoring. STRING's combined protein-interaction scores pool heterogeneous evidence, and scores below the binarization threshold should not be interpreted as confirmed non-interactions.

As detailed in the task-specific methods, label curation included sequence- and identifier-based DEG checks, phenotypic-trait filters requiring cross-source Cohen's $\kappa \geq 0.5$ and minimum class sizes, long-read RNA-sequencing operon labels from five strains sampled in triplicate, and exclusion of ambiguous or undersampled AMR records. These checks improve label quality but do not eliminate condition dependence, database or annotation errors, or incomplete supervision.

BacBench complements rather than replaces ProteinGym, DGEB, and DART-Eval, which address protein-fitness prediction, cross-organism genomic representation, and regulatory-DNA evaluation, respectively \citep{notin2023proteingym, west2024diverse, patel2024dart}. Its bacterial focus captures tasks such as operon identification and genome-level antimicrobial-resistance and phenotype prediction, where gene content and organization are important signals; in bacteria, local gene order and proximity can also inform PPI prediction. These benchmarks therefore provide complementary views of model capability rather than interchangeable measures.

Evaluation splits also support different claims. Sample-level partitions can place related organisms in training and test sets, whereas genus-held-out partitions more directly assess transfer to unseen lineages; neither replaces external validation on independently collected data. Confidence in the provenance and curation of a label is therefore distinct from confidence that a model will generalize beyond the lineages represented during training. Finally, comparisons across model families are descriptive because corpus, scale, filtering, modality, architecture, and objective vary together. Our matched BacLM ablations isolate weight sharing and input modality only; the compute required for pretraining and genome-wide evaluation made a full factorial comparison impractical. BacCorpus and BacBench provide a common basis for expanding these controlled studies.

\subsection{Modeling \& Evaluation Details}

We outline the experimental details used for modeling \& evaluation for all model types; DNA Language Models (DNA LMs), protein Language Models (pLMs) mixed-modality and bacterial Language Models (bLMs) across biological scales. We describe the setup which yielded the best representations for the downstream tasks across gene-, system- and genome-scale and different model types. All of the modeling code has been implemented in \texttt{PyTorch} \citep{paszke2019pytorch}. The code for the benchmarking is available at \url{github.com/macwiatrak/BacBench}.

\subsubsection{DNA LMs}

For every model we load the public checkpoint (Supp.\ Table \ref{tab:model_summary})
and keep the hidden states of the \emph{last} encoder layer which has shown to perform the best across the benchmarked DNA LMs.
If a DNA string has length of $G$ tokens, the encoder produces
$\mathbf{X}\!\in\!\mathbb{R}^{G\times D}$; we collapse it with a
mean-pool to obtain a vector
\[
\mathbf{z}= \frac{1}{G}\sum_{g=1}^{G}\mathbf{X}_{g,\cdot}\in\mathbb{R}^{D}.
\]

We also experimented with using max-pooling which yielded worse results across tasks.

\textbf{Gene- \& system-level.}
When the input gene (plus upstream promoter) is longer than the model
context $C$, we slide a window of length $C$ with stride $s$ and embed
each window.  Averaging the $M$ window vectors
$\{\mathbf{z}^{(1)},\dots,\mathbf{z}^{(M)}\}$ gives the final gene
representation
$\bar{\mathbf{z}}_{\text{gene}}
      =\frac{1}{M}\sum_{m}\mathbf{z}^{(m)}$.

For Evo and Evo-2, the context length often exceeds the length of the target gene. In this setting, we center the input on the gene and add approximately equal left and right flanking context. We also define a binary mask $m \in \{0,1\}^{L}$, where $m_i=1$ if token $i$ belongs to the gene and $m_i=0$ otherwise. Given token embeddings $\mathbf{X} \in \mathbb{R}^{L \times D}$, we compute the final gene representation by mean-pooling only over masked gene tokens, i.e. $\mathbf{z}_{\text{gene}} = \frac{1}{\sum_i m_i} \sum_{i=1}^{L} m_i \, \mathbf{X}_{i,\cdot}$. This allows the model to use flanking genomic context while ensuring that the final representation remains specific to the gene itself. Empirically, this performed better than using the same context without the gene mask.

\textbf{Genome-level.}
We treat the whole genome in the same way:
split into $C$-bp windows, embed each, and average;
if several contigs are present we first average per-contig and then across
contigs.

\subsubsection{Protein LMs}

A protein of $K$ amino acids yields
$\mathbf{X}\!\in\!\mathbb{R}^{K\times D}$ and
$\mathbf{z}= \frac{1}{K}\sum_{k}\mathbf{X}_{k,\cdot}$.
For genome-level tasks we aggregate the $M$ protein vectors in that genome via
$\bar{\mathbf{z}}_{\text{prot}}
      =\frac{1}{M}\sum_{i=1}^{M}\mathbf{z}_{i}$.
Gene- and operon-level tasks use only the proteins involved. For all models we use the representations from the last hidden layer and mean pooling.

\subsubsection{Mixed-modality LMs}

\textbf{gLM2} ingests mixed‐modality genomic scaffolds in which protein‐coding regions are translated to amino‐acid tokens and intergenic regions remain as nucleotide tokens. We tokenize each scaffold into a single sequence up to the model context $C$ (4{,}096 tokens); longer scaffolds are processed with a sliding window of length $C$ and stride $s$, mirroring the DNA LM setup. For each window, we retain the last‐layer hidden states and mean‐pool to obtain a window vector $\mathbf{z}^{(m)}\!\in\!\mathbb{R}^{D}$; genome‐level embeddings average across all windows for a genome (and across contigs when present), where $M$ denotes the total number of such windows:
\[
\bar{\mathbf{z}}_{\text{genome}}=\frac{1}{M}\sum_{m=1}^{M}\mathbf{z}^{(m)}.
\]
For gene essentiality and operon tasks, inputs include contextual flanking sequence to supply regulatory and positional cues, but the final gene representation is computed using the same masking scheme as above. Specifically, for a window of length $L$ with hidden states $\mathbf{X} \in \mathbb{R}^{L \times D}$, we define a binary mask $m \in \{0,1\}^{L}$, where $m_i=1$ if token $i$ falls within the gene coordinates and $m_i=0$ otherwise, and compute $\mathbf{z}_{\text{gene}} = \frac{1}{\sum_i m_i} \sum_{i=1}^{L} m_i \, \mathbf{X}_{i,\cdot}$. Empirically, this performed better than averaging over the entire contextual slice.

\textbf{BacLM}
For gene- and system-level tasks, we extract a mean-pooled protein embedding $\mathbf{z}_{\text{prot}}\in\mathbb{R}^{D}$ and a mean-pooled promoter embedding $\mathbf{z}_{\text{prom}}\in\mathbb{R}^{D}$ for the gene of interest. To better reflect bacterial regulation, adjacent same-strand genes separated by $<20$ bp are treated as a putative operon and share one promoter source. We then extract a fixed-length promoter flank in transcriptional orientation, clip it to avoid overlap with neighbouring CDSs, and retain only sufficiently long promoters before embedding. For genome-level tasks, let $\mathbf{z}^{(1)},\dots,\mathbf{z}^{(M)}\in\mathbb{R}^{D}$ denote the mean-pooled embeddings of all protein and intergenic sequences in a genome, excluding intergenic regions shorter than $20$ bp. The genome representation is then
\[
\bar{\mathbf{z}}_{\text{genome}}=\frac{1}{M}\sum_{m=1}^{M}\mathbf{z}^{(m)}.
\]

\subsubsection{Bacterial LMs}

\textbf{Bacformer} models take as input \emph{local} protein vectors
$\mathbf{z}_{1},\dots,\mathbf{z}_{M}$ obtained exactly as in the pLM
setting. These protein vectors are computed using existing pLMs, specifically, ESM-2 for Bacformer and ESM-C for Bacformer Large.
Then protein vectors are then \textbf{ordered by their genomic coordinates}
(chromosome followed by plasmids) so that the model can incorporate genome
organisation.  
Rotary positional embeddings \citep{su2024roformer} are added to these
vectors and the ordered sequence is fed to a \emph{genome‐level}
Transformer encoder \citep{vaswani2017attention} with $L$ layers,
\[
\mathbf{H}^{(0)}=[\mathbf{z}_{1};\dots;\mathbf{z}_{M}],\qquad
\mathbf{H}^{(\ell+1)} = 
      \text{Transformer}^{(\ell)}\!\bigl(\mathbf{H}^{(\ell)}\bigr),
      \; \ell=0,\dots,L-1.
\]
The output
$\mathbf{H}^{(L)}=[\tilde{\mathbf{z}}_{1};\dots;\tilde{\mathbf{z}}_{M}]$
contains \textbf{contextualised protein embeddings}
$\tilde{\mathbf{z}}_{i}\!\in\!\mathbb{R}^{D}$ that encode both the
protein sequence and its genomic neighbourhood.
During pre-training Bacformer learns to predict which proteins co-evolved,
so these embeddings capture functional coupling across the genome.

Empirically, averaging token embeddings performed slightly better than using the special \texttt{[CLS]} token, so mean pooling was used for every model throughout the paper.

\subsubsection{Computational complexity analysis}
\label{comp_complexity_analysis}

A typical bacterial genome contains on the order of $3,000{-}5,000$ genes and \(\sim\!4{-}6\) Mbp of DNA, with average protein lengths of \(\sim\!300\) amino acids; embedding an entire genome therefore entails thousands of forward passes for protein LMs and millions of tokens for DNA LMs, making raw throughput a practical bottleneck for population-scale studies. We therefore quantified the total GPU-hours required to embed the genomic data needed for each BacBench task (Table~\ref{tab:total_gpu_hours}). These estimates reveal large differences across both model families and task scales. Gene- and system-level tasks are comparatively inexpensive for most models, typically requiring well below 1 GPU-hour per task, whereas the genome-level phenotypic-trait and antibiotic-resistance tasks dominate the total cost because they require embedding of whole genomes at scale. Even relatively efficient models such as ESM-2 and Bacformer require roughly \(40{-}45\) GPU-hours per genome-level task, while larger DNA models such as Evo-2 require \(365{-}393\) GPU-hours and Evo requires $1,426{-}1,534$ GPU-hours for the same settings. Summed across BacBench, the total embedding cost ranges from 71 GPU-hours for Mistral-DNA and 83--87 GPU-hours for ESM-2 and Bacformer to 786 GPU-hours for Evo-2 and more than 3,087 GPU-hours for Evo. These measurements show that runtime is a major practical constraint on benchmark design and model selection, especially for whole-genome evaluations at population scale.

We include the additional cost of running each experiment beyond embedding the genomes in the \emph{Task details} section below.

\begin{table}[t]
\small
\centering
\caption{Total GPU-hours required for embedding genomic data in BacBench using single NVIDIA H100 Tensor core GPU with 72 cores. Values are reported in GPU-hours per model and task; the final column sums across tasks.}
\resizebox{\linewidth}{!}{%
\begin{tabular}{lcccccc}
\toprule
\textbf{Model} & \textbf{Essential gene} & \textbf{Operon} & \textbf{PPI} & \textbf{Phenotypic traits} & \textbf{Antibiotic resistance} & \textbf{Total GPU hours} \\
\midrule
Mistral-DNA (138M)            & 0.11 & 0.03 & 0.55 & 33.96   & 36.53   & 71.18 \\
Evo (6.5B)                    & 20.92 & 4.77 & 100.82 & 1426.37 & 1534.44 & 3087.32 \\
Evo-2 (1B)                    & 4.58 & 1.04 & 22.07 & 365.37  & 393.05  & 786.12 \\
DNABERT-2 (117M)              & 0.20 & 0.05 & 0.99 & 61.35   & 66.00   & 128.58 \\
Nucleotide Transformer (235M) & 0.12 & 0.03 & 0.59 & 50.26   & 54.07   & 105.06 \\
ProkBERT (26M)                & 0.13 & 0.03 & 0.62 & 84.22   & 90.60   & 175.60 \\
ProtBERT (412M)               & 0.12 & 0.03 & 0.56 & 59.97   & 62.97   & 123.65 \\
ESM-2 (35M)                   & 0.08 & 0.02 & 0.38 & 40.40   & 42.42   & 83.30 \\
ESM-C (332M)                  & 0.17 & 0.04 & 0.80 & 86.49   & 90.81   & 178.31 \\
gLM2 (650M)                   & 0.22 & 0.05 & 1.07 & 142.12  & 0.00    & 143.46 \\
BacLM (350M)                  & 0.20 & 0.05 & 0.96 & 138.62  & 172.34  & 312.17 \\
Bacformer (26M)               & 0.08 & 0.02 & 0.39 & 42.30   & 44.41   & 87.20 \\
Bacformer Large (332M)        & 0.18 & 0.04 & 0.85 & 91.54   & 96.12   & 188.73 \\
\midrule
\textbf{Total}                & \textbf{27.11} & \textbf{6.18} & \textbf{130.65} & \textbf{2622.97} & \textbf{2683.77} & \textbf{5470.68} \\
\bottomrule
\end{tabular}%
}
\label{tab:total_gpu_hours}
\end{table}

\paragraph{GPU Memory Scaling for Full-Genome Finetuning.}

\begin{figure}[t]
  \centering
  \captionsetup{font=small,skip=2pt,belowskip=0pt}
  \includegraphics[width=0.95\linewidth,trim=0 0 150 0,clip]{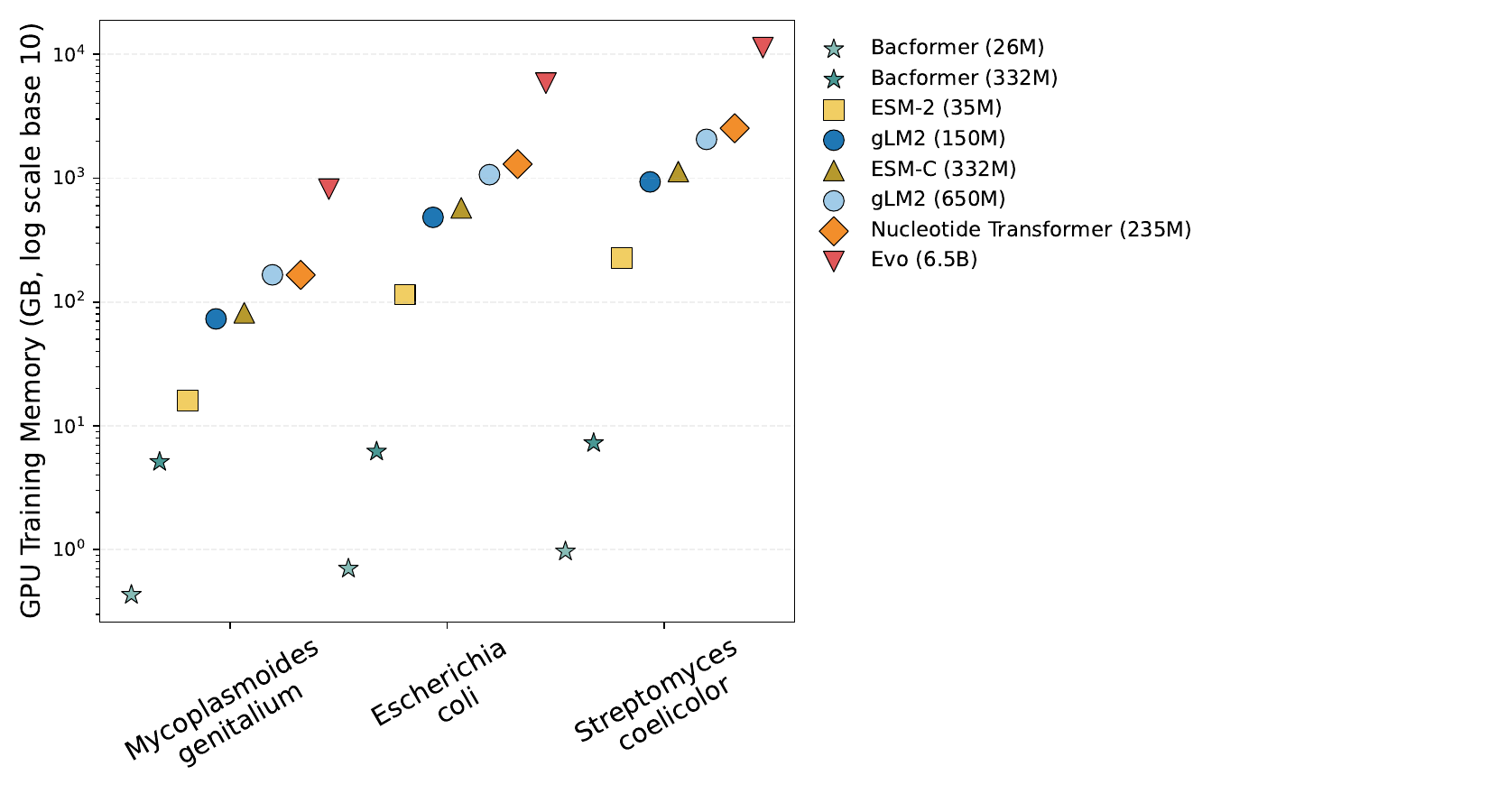}
  \caption{GPU training memory required to model 3 representative genomes using different genomic LMs. The required memory was calculated by generating the cost of forward \& backward pass with batch size of 1 on distinct genomes. For all models we used Flash attention \citep{dao2022flashattention} and \texttt{bfloat16} precision on NVIDIA A100 GPU}
  \label{fig:comp_complexity_analysis}
\end{figure}

Beyond embedding costs, whole-model finetuning on genome-level tasks requires backpropagating through \emph{all} proteins per genome (median \(\sim\)2{,}506 proteins across our datasets) or through multi-megabase DNA contexts, which dramatically amplifies memory and compute. Figure~\ref{fig:comp_complexity_analysis} makes this concrete by showing the peak training GPU memory for a single full-genome batch ($B=1$) across three representative bacterial strains: (1) \textit{Mycoplasmoides genitalium}, (2) \textit{Escherichia coli}, and (3) \textit{Streptomyces coelicolor}, chosen to span genomes of markedly different lengths across a representative set of genomic language models. For each model and strain, peak memory is computed as the sum of model-state memory and saved activation memory, with the number of trainable parameters obtained from the released model weights and model architecture.

To calulate the peak training GPU memory, we assume mixed precision with bfloat16 for weights and gradients and FP32 for master weights and Adam moments. Concretely, the code allocates 2 bytes/param for weights, 2 bytes/param for gradients, 4 bytes/param for FP32 master weights, and 8 bytes/param for Adam’s first/second moments, yielding 16 B/param in total. We assume FlashAttention \citep{dao2022flashattention} for all architectures, so the $T \times T$ attention matrices are never materialised. For a sequence length of $T$ and a Transformer with hidden size $D$, feed-forward $F$, and layers $L$, the saved activations per saved layer are linear in $T$: residual states $(T \cdot D)$, $Q/K/V$ projections $(3 \times T \cdot D)$, and MLP activations $(T \cdot F)$. Total activation memory is the sum of these terms multiplied by the number of saved layers and by the element byte-width; we store activations in bfloat16 (2 bytes/element). For Evo, which replaces attention with Hyena operators, there are no $Q/K/V$ projections and we only calculate the residual $(T \cdot D)$ and MLP $(T \cdot F)$ terms, preserving the same linear-in-$T$ scaling. Even under this assumption, the absolute memory requirements remain enormous for large long-context models: Evo already requires hundreds of GB for \textit{M. genitalium} and rises above $10^4$ GB for \textit{S. coelicolor} in Fig.~\ref{fig:comp_complexity_analysis}, far beyond the memory of a single H100. By contrast, Bacformer-style bacterial LMs remain in the single-digit-GB range across all three genomes, helping explain why full-genome finetuning is only practically accessible for this model family and why linear-probe evaluations are a necessary, controlled proxy for model selection at scale.

\FloatBarrier

\subsubsection{General modeling details} 

For all tasks and settings that required finetuning, including gene essentiality prediction and the finetuned PPI setup, we kept the backbone encoder frozen and trained only the task-specific neural network layer(s) stacked on top of the pretrained embeddings. No experiment in this paper updates the encoder weights end-to-end during downstream training. This was motivated by the computational cost required to embed all $51$k genomes present in BacBench with all models. Further details on runtime and computational cost can be found below. We used the Adam optimizer \citep{kingma2014adam} in all finetuning setups. All checkpoints used were downloaded directly from HuggingFace and are specified in Supp. Table \ref{tab:model_summary}. For each task and model combination, we tuned the learning rate while keeping other parameters unchanged. Further details on hyperparameters used for each task and setup can be found in the task-specific sections below.

\begin{table}[t]
\captionsetup{skip=2pt, font=small}
\centering
\caption{Summary of benchmarked models. “Max ctx.” = maximum context length supported at inference; for DNA, pLM and mixed-modality in tokens and for Bacformer in number of proteins present in the genome. “dim” = dimensionality of the output of the last hidden layer. The DNA LMs, pLMs, mixed-modality LMs and bacterial LMs are separated by a horizontal line.}
\resizebox{1.0\textwidth}{!}{%
\small
\setlength{\tabcolsep}{5pt}
\renewcommand{\arraystretch}{1.15}
\begin{tabular}{l l l l l c c l c}
\toprule
\textbf{Model} & \textbf{Input} & \textbf{Variant / Checkpoint} &
\textbf{Objective} & \textbf{Tokenisation} &
\textbf{Params} & \textbf{dim} & \textbf{Training corpus} & \textbf{Max ctx.} \\
\midrule
Mistral-DNA \citep{Mourad2025MistralDNA} & DNA &
\texttt{Mistral-DNA-v1-138M-bacteria} &
Autoregressive & Byte-pair & 138M & 768 & Bacteria & 512 \\

DNABERT-2 \citep{zhou2023dnabert} & DNA &
\texttt{DNABERT-2-117M} &
Masked & Byte-pair & 117M & 768 & Multi-kingdom & 512 \\

Nucleotide Transformer \citep{dalla2024nucleotide} & DNA &
\texttt{nucleotide-transformer-v2-250m-multi-species} &
Masked & \emph{k}-mer & 235M & 768 & Multi-kingdom & 2,048 \\

ProkBERT \citep{prokbert2024} & DNA &
\texttt{neuralbioinfo/prokbert-mini-long} &
Masked & \emph{k}-mer & 26M & 384 & Bacteria & 4,096 \\

Evo \citep{nguyen2024sequence} & DNA &
\texttt{evo-1-8k-base (1.1\_fix)} &
Autoregressive & Single nucleotide & 6.5B & 4,096 & Multi-kingdom & 8,192 \\

Evo-2 \citep{brixi2025genome} & DNA &
\texttt{evo2\_1b\_base} &
Autoregressive & Single nucleotide & 1B & 1,920 & Multi-kingdom & 8,192 \\

\midrule[0.3pt]

ESM-2 \citep{lin2022language} & Single protein seq. &
\texttt{esm2\_t12\_35M\_UR50D} &
Masked & Single amino acid & 35M & 480 & Multi-kingdom & 1,024 \\

ESM-C \citep{ESMTeam2024Cambrian} & Single protein seq. &
\texttt{esmc\_300m} &
Masked & Single amino acid & 332M & 960 & Multi-kingdom & 1,024 \\

ProtBERT \citep{elnaggar2021prottrans} & Single protein seq. &
\texttt{prot\_bert} &
Masked & Single amino acid & 412M & 1,024 & Multi-kingdom & 1,024 \\

\midrule[0.3pt]

gLM2 \citep{cornman2024omg} & Mixed modality (DNA \& protein seq.) &
\texttt{tattabio/gLM2\_650M} &
Masked & Single nucleotide/amino acid & 650M & 1,280 & Bacteria & 4,096 \\

BacLM & Protein or intergenic DNA &
\texttt{BacLM} &
Masked & Single nucleotide/amino acid & 350M & 960 & Bacteria & 2,048 \\

Bacformer \citep{Wiatrak2025} & Multiple protein seq. &
\texttt{macwiatrak/bacformer-masked-complete-genomes} &
Masked & Single protein & 27M & 480 & Bacteria & 6,000 \\
Bacformer Large \citep{Wiatrak2025} & Multiple protein seq. &
\texttt{macwiatrak/bacformer-large-masked-complete-genomes} &
Masked & Single protein & 332M & 960 & Bacteria & 6,000 \\
\bottomrule
\end{tabular}
}
\label{tab:model_summary}
\end{table}

\begin{table}[ht]
\small
\centering
\caption{Model-specific context parameters used in this study. “Max ctx.” is the maximum input length; “DNA-seq overlap” is the stride between consecutive windows when sliding across a genome; “Promoter length” is the upstream sequence length concatenated for promoter prediction.* For Bacformer the maximum input size of a protein is $1,024$ amino acids and maximum number of proteins in the genome is set to $6,000$.}
\begin{tabular}{lccc}
\toprule
\textbf{Model} & \textbf{Max ctx.} & \textbf{DNA-seq overlap} & \textbf{Promoter length} \\
\midrule
Mistral-DNA             & 512             & 16  & 128 \\
DNABERT-2               & 512             & 16  & 128 \\
Nucleotide Transformer  & 2,048          & 32  & 128 \\
ProkBERT  & 4,096          & 64  & 128 \\
Evo                     & 8,192          & 32  & 128 \\
Evo-2                     & 8,192          & 32  & 128 \\
ProtBERT                & 1,024          & N/A & N/A \\
ESM-2                   & 1,024          & N/A & N/A \\
ESM-C                   & 1,024          & N/A & N/A \\
gLM2  & 4,096          & 64  & 128 \\
BacLM                   & 2,048          & N/A & 128 \\
Bacformer               & 1,024 / 6,000* & N/A & N/A \\
Bacformer Large         & 1,024 / 6,000* & N/A & N/A \\

\bottomrule
\end{tabular}
\label{tab:model_contexts}
\end{table}

\subsubsection{Task details}

We outline the experimental details for each task, including the hyperparameters used and the evaluation setup.

\paragraph{Protein-order perturbation analysis.}\label{app:protein_order_perturbation}

To assess the contribution of native genomic order, we evaluated Bacformer Large on unmodified genomes and on inputs with protein order randomly permuted independently within each genome. This perturbation preserved each genome's protein composition; we kept the model weights, test labels, and data splits fixed, recomputed the contextualized representations, and reran the corresponding PPI and AMR evaluation pipelines.

\paragraph{Gene essentiality prediction.}

For gene essentiality prediction, we kept the pretrained encoder frozen and trained only a task-specific linear head on top of the gene embeddings. This head consists of a single linear layer preceded by dropout of $0.2$ and layer normalization \citep{ba2016layer}, and is trained with binary cross-entropy loss to predict gene essentiality ($1$=essential, $0$=non-essential). We trained the model for a maximum of $100$ epochs with early stopping patience of $10$, monitoring the macro AUROC across genomes on the validation set. For each model, we ran a learning-rate sweep to tune it on the validation set. All the reported results are on the test set and we include the best learning rate in the code (\url{github.com/macwiatrak/BacBench}). The weight decay for the Adam optimizer has been set to $0.02$ for all models. For Evo and Evo-2, we found the performance to be better without layer normalization, therefore, we report the performance without the layer normalization.

The experiment has been run on a single NVIDIA H100 Tensor Core GPU (96 GB GPU memory) with 72 CPU cores (Grace CPU) and took approximately 5 hours including learning rate sweep and testing. This time does not include embedding the genomes for each model, for this see section on \emph{Computational complexity analysis}.

\paragraph{Operon identification.}

The operon–identification task is evaluated \emph{zero-shot};  no finetuning is performed. We formulated operon prediction as a binary boundary classification problem, evaluating whether two contiguous genes form an operon. To address this, we developed a method that incorporates two features: \textit{(i)} gene embeddings and \textit{(ii)} the strand of each gene.

First, we compute cosine similarity between adjacent genes using embeddings from the last hidden layer of pretrained models. We also record each gene’s transcriptional strand from the genome assembly.

We then define a simple score that combines similarity and strand co-orientation:
\[
s_i \;=\; c_i \, I_{\text{strand}},
\qquad
c_i \;=\; \tfrac{1}{2}\bigl(1 + \cos(\hat{h}_i,\hat{h}_{i+1})\bigr),
\]
where $I_{\text{strand}}=1$ if both genes are on the same strand and $0$ otherwise, and $\hat{h}_i,\hat{h}_{i+1}$ are the $\ell_2$-normalised embeddings of genes $i$ and $i{+}1$. The score $s_i\in[0,1]$ serves as the operon-membership score; a pair is classified as belonging to the same operon when $s_i$ exceeds a threshold. Mapping cosine similarity to $[0,1]$ stabilizes the scale across models, while the strand indicator provides a hard veto since genes on opposite strands do not belong to the same operon. Performance is computed per strain.

The experiment has been run on a single NVIDIA H100 Tensor Core GPU (96 GB GPU memory) with 72 CPU cores (Grace CPU) and took <5 minutes for all models. This time does not include embedding the genomes for each model, for this see section on \emph{Computational complexity analysis}.

% Let an operon contain $N$ genes with embedding vectors
% \[
% \mathcal{Z}=\{\mathbf{z}_1,\dots,\mathbf{z}_N\}, \qquad
% \mathbf{z}_i\in\mathbb{R}^{D}.
% \]
% For every unordered pair $(i,j)$, $i<j$, we compute the cosine similarity
% \[
% s_{ij}= \frac{\mathbf{z}_i\!\cdot\!\mathbf{z}_j}
%               {\lVert\mathbf{z}_i\rVert\,\lVert\mathbf{z}_j\rVert},
% \]
% collecting them in
% $\mathcal{S}=\{s_{ij}\}_{1\le i<j\le N}$.
% The operon’s final score is the mean of these values:
% \[
% \hat{s}_{\text{operon}}
%       =\frac{2}{N(N-1)}\sum_{i<j}s_{ij}.
% \]

% Cosine similarity is chosen because genes in the same operon are typically co‐transcribed and encode functionally related proteins, therefore, tend to lie close to one another in the embedding space.

% For a positive operon of size $N$ we sample, \emph{without replacement}, ten \textbf{negative} candidates by selecting contiguous blocks of $N$ genes from the \emph{same contig}.   Keeping the block length fixed is essential: the distribution of pairwise cosine scores depends strongly on $N$; comparing an 8-gene negative to a 2-gene positive would make the task trivial, whereas the opposite would make it hard.

\paragraph{Protein-protein interaction prediction (STRING-derived).}

In the zero-shot setup, we score each labeled protein pair using the cosine similarity between the corresponding protein embeddings. We use cosine similarity as a simple, scale-invariant measure of proximity in embedding space: if a model captures interaction-relevant functional or structural compatibility, pairs with positive STRING labels may have more aligned representations than below-threshold pairs. We evaluate these scores on the test set and report results aggregated across strains.

In the finetuning setup, we keep the backbone encoder frozen and train only a shallow pairwise classification head to predict the binary STRING-derived PPI label ($1$=score $\geq 0.6$, $0$=score below threshold). Let $\mathbf{z}_i, \mathbf{z}_j \in \mathbb{R}^{D}$ denote the two protein embeddings. We first apply a shared linear projection after layer normalization and dropout,
\[
\mathbf{u}_i = W_{\mathrm{proj}}\,\mathrm{Drop}(\mathrm{LN}(\mathbf{z}_i)) + \mathbf{b}_{\mathrm{proj}},
\qquad
\mathbf{u}_j = W_{\mathrm{proj}}\,\mathrm{Drop}(\mathrm{LN}(\mathbf{z}_j)) + \mathbf{b}_{\mathrm{proj}},
\]
where the dropout rate is $0.2$ and the projection parameters are shared across the two proteins. We then average the projected embeddings,
\[
\mathbf{h} = \tfrac{1}{2}(\mathbf{u}_i + \mathbf{u}_j),
\]
apply dropout again, and compute the predicted interaction probability with a final binary classification layer,
\[
\hat{y} = \sigma\!\left(\mathbf{w}_{\mathrm{cls}}^{\top}\,\mathrm{Drop}(\mathbf{h}) + b_{\mathrm{cls}}\right).
\]
The model is trained to minimize the binary cross-entropy loss. For each model, we ran a learning-rate sweep to tune it on the validation set. We trained the model for a maximum of 10 epochs with an early stopping patience of 3. We set the maximum gradient norm to $2.0$ and monitor the validation AUROC. We then used the model with best performance on the validation set to compute the metrics on the test set. The weight decay for the Adam optimizer is set to $0.02$.

For zero-shot, the experiment took approximately 90 minutes on a single NVIDIA H100 Tensor Core GPU (96 GB GPU memory) with 72 CPU cores (Grace CPU) for all models. For finetuning, it took 91 hours on the same hardware, including learning rate sweep. This time does not include embedding the genomes for each model, for this see section on \emph{Computational complexity analysis}.

% \paragraph{Strain clustering.}

% To compute the strain-clustering metrics we run Leiden clustering \citep{traag2019louvain} over a grid of parameters.
% We vary the \emph{resolution} in \texttt{[0.1, 0.25, 0.5, 1.0]} and the \emph{number of neighbours} in \texttt{[5, 10, 15]}, evaluating every pairwise combination. Lower resolutions are omitted to avoid collapsing many genomes into a single (or just a few) giant clusters. After computing the clustering metrics for every parameter pair, we keep for each method the combination that maximises the mean performance
% across species-, genus- and family-level labels. The Leiden clustering is performed using the \texttt{scanpy} package \citep{wolf2018scanpy}.

\paragraph{Antibiotic resistance prediction.}

To predict the antibiotic resistance, we train a linear model for each drug and method combination. The linear model is a single-layer neural network preceded by a dropout of $0.1$ and layer normalization \citep{ba2016layer}. We train the models separately for the \textit{(i)} binary and \textit{(ii)} regression MIC prediction case. We optimize the former for the binary cross-entropy loss and the latter for the mean squared error loss. We train all models for a maximum of 100 epochs with early stopping patience of 10, monitoring the validation AUROC in the binary setup and validation $R^{2}$ in the regression setup. We ran a learning rate sweep for each model across seeds and drugs and used the best performing model for testing. We set the weight decay in the Adam optimizer to $0.01$.

We have also experimented with training a multi-task linear model, which simultaneously predicts antibiotic resistance of a genome to multiple drugs, however, it performed worse than a separate linear model for each drug.

The experiment took approximately 50 hours on a single NVIDIA H100 Tensor Core GPU (96 GB GPU memory) with 72 CPU cores (Grace CPU). This included tuning, training and testing for all models across seeds. This time does not include embedding the genomes for each model, for this see section on \emph{Computational complexity analysis}.

\paragraph{Phenotypic traits prediction.}

To predict a phenotypic trait from a genome-level embedding, we train a linear model for each phenotype and method combination. The linear model is a single-layer neural network preceded by a dropout of $0.1$ and layer normalization \citep{ba2016layer}. As all labels are categorical, we optimize it to minimize the cross-entropy loss. We set the maximum number of epochs to $100$ and early stopping patience to $10$, monitoring the validation AUROC. We ran a learning rate sweep for each model across seeds and drugs and used the best performing model for testing. We use the cross-entropy loss. We tried balancing class weights for each phenotype due to the imbalance in the label counts, however, it yielded worse validation results across models compared to training and evaluating the models without class weights.

The experiment took approximately 19 hours on a single NVIDIA H100 Tensor Core GPU (96 GB GPU memory) with 72 CPU cores (Grace CPU). This included tuning, training and testing for all models across seeds. This time does not include embedding the genomes for each model, for this see section on \emph{Computational complexity analysis}.

\subsubsection{Datasets \& models licenses}

To ensure that our datasets and benchmarks are reusable in the academic setting, we checked the license for each resource used in the manuscript. The Supp. Table \ref{tab:resources_licences} details a license for all models and datasets used in the manuscript.

\begin{table}[ht]
\small
\centering
\caption{External resources used in this study and their licences.}
\begin{tabular}{lcc}
\toprule
\textbf{Resource} & \textbf{Type} & \textbf{Licence} \\
\midrule
ESM-2                         & Model & MIT \\
ESM-C                         & Model & Cambrian Open License Agreement \\
ProtBERT                      & Model & Academic Free License v. 3.0 \\
gLM2                     & Model & Apache 2.0 \\
Bacformer                     & Model & Apache 2.0 \\
Bacformer Large                    & Model & Apache 2.0 \\
BacLM                     & Model & Apache 2.0 \\
DNABERT-2                     & Model & Apache 2.0 \\
ProkBERT                     & Model & MIT \\
Evo                           & Model & Apache 2.0 \\
Evo-2                           & Model & Apache 2.0 \\
Nucleotide Transformer        & Model & CC BY-NC-SA 4.0 \\
Mistral-DNA                   & Model & Apache 2.0 \\
MGnify                        & Data  & CC0 1.0 Universal \\
NCBI AST Browser              & Data  & Public domain (U.S.\ Gov data) \\
NCBI GenBank/RefSeq           & Data  & Public domain (U.S.\ Gov data) \\
Database of Essential Genes   & Data  & CC BY 4.0 \\
Operon DB                     & Data  & CC BY 4.0 \\
STRING DB                     & Data  & CC BY 4.0 \\
\bottomrule
\end{tabular}
\label{tab:resources_licences}
\end{table}

\subsection{Additional Results}
To allow for comparability in future work, we include figures and tables with all numerical results as well as per antibiotic and phenotypic traits scores.

\subsubsection{BacLM modality ablations}

We report matched, within-model comparisons of BacLM using coding plus intergenic sequences and the coding-only variant BacLM-Prot*. These ablations hold the pretrained model family fixed and assess the effect of the input representation for selected downstream tasks. They are distinct from broad comparisons across model families, which bundle differences in corpus, scale, filtering, architecture, and objective. Values are mean $\pm$ standard deviation; operon scores are averaged across strains and antibiotic-resistance scores across antibiotics.

\begin{table}[ht]
\centering
\small
\caption{Matched BacLM input-modality ablations. All scores are percentages; values are mean $\pm$ standard deviation.}
\begin{tabular}{llcc}
\toprule
\textbf{Task} & \textbf{Metric} & \textbf{BacLM} & \textbf{BacLM-Prot*} \\
\midrule
Operon identification & AUROC & 76.52 $\pm$ 8.86 & 74.09 $\pm$ 9.69 \\
Operon identification & AUPRC & 49.40 $\pm$ 29.29 & 46.79 $\pm$ 29.62 \\
Antibiotic resistance & AUROC & 84.17 $\pm$ 6.77 & 84.43 $\pm$ 6.52 \\
Antibiotic resistance & AUPRC & 60.75 $\pm$ 22.47 & 61.50 $\pm$ 22.03 \\
MIC regression & $R^2$ & 28.25 $\pm$ 16.67 & 29.02 $\pm$ 16.12 \\
MIC regression & Pearson & 53.28 $\pm$ 16.94 & 54.01 $\pm$ 16.08 \\
\bottomrule
\end{tabular}
\label{tab:baclm_modality_ablation}
\end{table}

\subsubsection{Gene essentiality prediction}

\begin{table}[ht]
\small
\setlength{\tabcolsep}{7pt}
\centering
\caption{Performance on gene--essentiality prediction.  
Values are \emph{median $\pm$ standard deviation} over test genomes; the best score for each metric is highlighted in bold.}
\begin{tabular}{lcc}
\toprule
\textbf{Method} & \textbf{AUROC} & \textbf{AUPRC} \\
\midrule
Homology baseline       & 72.67 $\pm$ 14.57 & 60.44 $\pm$ 20.04 \\
Mistral-DNA              & 58.84 $\pm$ 3.82  & 14.93 $\pm$ 23.20 \\
Evo                      & 51.78 $\pm$ 4.16  & 13.67 $\pm$ 22.40 \\
Evo-2                    & 56.05 $\pm$ 9.46  & 15.37 $\pm$ 23.71 \\
DNABERT-2                & 64.97 $\pm$ 8.29  & 30.21 $\pm$ 19.81 \\
Nucleotide Transformer   & 65.68 $\pm$ 8.02  & 25.96 $\pm$ 21.26 \\
ProkBERT                 & 74.57 $\pm$ 7.25  & 41.06 $\pm$ 20.91 \\
\midrule
ProtBERT                 & 82.45 $\pm$ 10.58 & 50.82 $\pm$ 22.42 \\
ESM-2                    & 80.40 $\pm$ 10.15 & 43.98 $\pm$ 23.17 \\
ESM-C                    & 81.18 $\pm$ 10.88 & 58.20 $\pm$ 21.86 \\
\midrule
gLM2                     & 80.57 $\pm$ 12.19 & \textbf{64.14 $\pm$ 20.69} \\
BacLM      & \textbf{82.74 $\pm$ 10.72} & 54.02 $\pm$ 22.22 \\
\midrule
\midrule
Bacformer                & 79.49 $\pm$ 10.48 & 50.09 $\pm$ 22.00 \\
Bacformer Large     & 77.97 $\pm$ 11.16 & 55.87 $\pm$ 21.38 \\
\bottomrule
\end{tabular}
\label{tab:essential_gene_summary_median}
\end{table}

% \begin{table}[ht]
% \small
% \centering
% \caption{Overall finetuning performance on gene–essentiality prediction.  
% Values are \emph{median $\pm$ standard deviation} over 3 random seeds; the best score for each metric is highlighted in bold.}
% \begin{tabular}{lcc}
% \toprule
% \textbf{Method} & \textbf{AUROC} & \textbf{AUPRC} \\
% \midrule
% \textbf{Mistral-DNA}            & 62.18 $\pm$ 7.87  & 28.81 $\pm$ 13.51 \\
% \textbf{DNABERT-2}              & 74.88 $\pm$ 16.75 & 56.12 $\pm$ 29.71 \\
% \textbf{Nucleotide Transformer} & 73.06 $\pm$ 14.99 & 48.56 $\pm$ 28.65 \\
% \textbf{ProkBERT}               & 69.88 $\pm$ 8.60  & 44.98 $\pm$ 14.36 \\
% \textbf{ESM-2}                  & 85.36 $\pm$ 9.12  & 64.42 $\pm$ 17.79 \\
% \textbf{ESM-C}                  & 89.96 $\pm$ 7.53  & 71.85 $\pm$ 14.49 \\
% \textbf{ProtBERT}               & \textbf{91.31 $\pm$ 73.02} & 73.02 $\pm$ 16.56 \\
% \textbf{gLM2}                   & 90.12 $\pm$ 7.87  & \textbf{74.03 $\pm$ 21.70} \\
% \textbf{Bacformer}              & 90.31 $\pm$ 7.40  & 72.13 $\pm$ 15.16 \\
% \bottomrule
% \end{tabular}
% \label{tab:eg_ft_results}
% \end{table}

\FloatBarrier

\subsubsection{Antibiotic resistance prediction}

\begin{table}[ht]
\small
\centering
\setlength{\tabcolsep}{7pt}
\caption{Binary antibiotic-resistance prediction under a genus-held-out split. Values are mean $\pm$ standard deviation across antibiotics (\%).}
\begin{tabular}{lcc}
\toprule
\textbf{Method} & \textbf{AUROC} & \textbf{AUPRC} \\
\midrule
Mistral-DNA & 48.41 $\pm$ 21.67 & 42.53 $\pm$ 28.35 \\
DNABERT-2 & 52.47 $\pm$ 22.77 & 46.79 $\pm$ 28.24 \\
Nucleotide Transformer & 53.04 $\pm$ 20.14 & 46.86 $\pm$ 27.35 \\
ProkBERT & 53.72 $\pm$ 23.16 & 47.32 $\pm$ 29.07 \\
Evo & 47.03 $\pm$ 22.28 & 43.38 $\pm$ 28.10 \\
Evo-2 & 53.95 $\pm$ 21.68 & 45.05 $\pm$ 28.77 \\
\midrule
ESM-2 & 55.87 $\pm$ 22.58 & 48.36 $\pm$ 31.19 \\
ESM-C & 57.62 $\pm$ 22.83 & 49.53 $\pm$ 30.74 \\
ProtBERT & 55.98 $\pm$ 23.90 & 48.43 $\pm$ 27.57 \\
gLM2 & 51.52 $\pm$ 21.81 & 46.18 $\pm$ 29.95 \\
BacLM & 59.55 $\pm$ 22.38 & 51.23 $\pm$ 27.81 \\
Bacformer & 52.19 $\pm$ 22.69 & 47.31 $\pm$ 29.80 \\
Bacformer Large & \textbf{63.75 $\pm$ 21.05} & \textbf{54.70 $\pm$ 29.13} \\
\bottomrule
\end{tabular}
\label{tab:amr_genus_heldout}
\end{table}

% On the following pages we present the results per antibiotic across metrics. This includes binary prediction results (susceptible/resistant, Supp. Table \ref{tab:amr_binary}) and MIC regression prediction results (Supp. Table \ref{tab:amr_regression}). Each antibiotic was run across $5$-folds with 3 random seeds to avoid variance stemming from random initialization and data-split bias. In the binary prediction setting the bLM-Bacformer outperforms other methods, achieving the best AUROC on 26 drugs, AUPRC on 27 drugs and F1 on 24 drugs out of 37 in total. Thus, showcasing the benefits of considering the interactions between proteins present in the genome. In the regression setting, Bacformer attains the best result on 44 drugs on $R^{2}$ and 45 on \textit{Pearson} correlation coefficient out of total of 56 antibiotics. Finally, we see large variance across as well as within drugs. The former can be partly explained by the variable number of labels available per antibiotic, while the latter shows that, even within a single antibiotic, model performance can fluctuate markedly across folds and random seeds—highlighting sensitivity to sample composition and pointing to the need for larger, more balanced datasets or stronger regularisation to obtain stabler estimates.

\begin{table}[ht]
\captionsetup{skip=1pt, belowskip=0pt, font=small}
\centering
\scriptsize
\setlength{\tabcolsep}{1.2pt}
\caption{Complementary performance (\%) on the antibiotic-resistance prediction tasks across drugs. Values are mean $\pm$ standard deviation across antibiotics; best for each metric is bolded. DNA LMs, pLMs, mixed-modality LMs and bLMs are separated by a horizontal line. BacLM-Prot* represents BacLM embeddings computed from coding sequences only.}
\renewcommand{\arraystretch}{0.72}
\resizebox{0.42\linewidth}{!}{%
\begin{tabular}{@{}lc@{}}
    \toprule
    \textbf{Method} &
    \textbf{Pearson} \\
    \cmidrule(lr){2-2}
    \midrule
    Mistral-DNA            & 40.95 $\pm$ 21.51 \\
    DNABERT-2              & 45.89 $\pm$ 19.27 \\
    Nucleotide Transformer & 51.19 $\pm$ 16.76 \\
    ProkBERT               & 51.24 $\pm$ 16.91 \\
    Evo                    & 29.18 $\pm$ 17.26 \\
    Evo-2                  & 00.53 $\pm$ 00.72 \\
    \midrule
    ESM-2                  & 54.60 $\pm$ 16.15 \\
    ESM-C                  & 56.79 $\pm$ 15.46 \\
    ProtBERT               & 51.56 $\pm$ 17.61 \\
    \midrule
    gLM2                   & 49.41 $\pm$ 17.14 \\
    BacLM                  & 53.28 $\pm$ 16.94 \\
    BacLM-Prot*            & 54.01 $\pm$ 16.08 \\
    \midrule
    \midrule
    Bacformer              & 57.53 $\pm$ 15.43 \\
    Bacformer Large        & \textbf{65.73 $\pm$ 12.88} \\
    \bottomrule
  \end{tabular}%
}
\label{tab:amr_summary_appendix}
\end{table}

\begin{sidewaystable}[p]
\small\centering
\caption{Per-antibiotic binary antibiotic resistance prediction.  Values are mean $\pm$ standard deviation across 3 seeds. Bold indicates the highest mean for each metric.}
\resizebox{\linewidth}{!}{%
\begin{tabular}{l|cc|cc|cc|cc|cc|cc|cc|cc|cc}
\toprule
\textbf{Antibiotic} & \multicolumn{2}{c|}{\textbf{Mistral-DNA}} & \multicolumn{2}{c|}{\textbf{DNABERT-2}} & \multicolumn{2}{c|}{\textbf{Nucleotide Transformer}} & \multicolumn{2}{c|}{\textbf{ProkBERT}} & \multicolumn{2}{c|}{\textbf{ESM-2}} & \multicolumn{2}{c|}{\textbf{ESM-C}} & \multicolumn{2}{c|}{\textbf{ProtBERT}} & \multicolumn{2}{c|}{\textbf{gLM2}} & \multicolumn{2}{c}{\textbf{Bacformer}} \\
 & AUROC & AUPRC & AUROC & AUPRC & AUROC & AUPRC & AUROC & AUPRC & AUROC & AUPRC & AUROC & AUPRC & AUROC & AUPRC & AUROC & AUPRC & AUROC & AUPRC \\ \midrule
amikacin & 90.24 $\pm$ 1.09 & 33.09 $\pm$ 1.79 & 88.46 $\pm$ 6.35 & 33.23 $\pm$ 9.22 & 90.77 $\pm$ 1.07 & 34.84 $\pm$ 3.83 & 90.47 $\pm$ 0.46 & 30.44 $\pm$ 0.30 & 91.62 $\pm$ 0.47 & 41.33 $\pm$ 0.75 & 91.94 $\pm$ 0.94 & 48.04 $\pm$ 3.46 & 91.70 $\pm$ 2.55 & 49.59 $\pm$ 6.31 & 88.94 $\pm$ 1.87 & 40.32 $\pm$ 2.48 & \textbf{94.43 $\pm$ 1.12} & \textbf{59.00 $\pm$ 4.79} \\
amoxicillin-clavulanic acid & 69.69 $\pm$ 1.80 & 28.06 $\pm$ 1.91 & 76.07 $\pm$ 1.53 & 37.21 $\pm$ 3.28 & 76.99 $\pm$ 2.30 & 41.06 $\pm$ 6.41 & 78.61 $\pm$ 0.50 & 42.47 $\pm$ 1.64 & 82.51 $\pm$ 1.63 & 48.70 $\pm$ 3.51 & 85.17 $\pm$ 1.03 & 54.77 $\pm$ 2.83 & 80.40 $\pm$ 1.07 & 48.71 $\pm$ 4.38 & 78.33 $\pm$ 1.48 & 42.78 $\pm$ 3.39 & \textbf{85.86 $\pm$ 0.73} & \textbf{59.63 $\pm$ 1.54} \\
ampicillin & 74.49 $\pm$ 1.42 & 68.27 $\pm$ 1.68 & 76.99 $\pm$ 1.32 & 69.81 $\pm$ 2.23 & 78.74 $\pm$ 0.94 & 72.00 $\pm$ 1.70 & 78.11 $\pm$ 0.47 & 71.77 $\pm$ 1.00 & 79.42 $\pm$ 0.24 & 73.05 $\pm$ 0.70 & 82.67 $\pm$ 0.59 & 77.14 $\pm$ 0.88 & 80.23 $\pm$ 0.47 & 74.55 $\pm$ 0.35 & 78.97 $\pm$ 0.67 & 71.77 $\pm$ 1.40 & \textbf{82.72 $\pm$ 0.84} & \textbf{77.85 $\pm$ 0.98} \\
\bottomrule
\end{tabular}%
}
\label{tab:amr_binary}
\end{sidewaystable}

\begin{sidewaystable}[p]
\small\centering
\caption{Per-antibiotic MIC regression prediction results across 3 seeds.  Values are mean $\pm$ std. Bold indicates the best mean for each metric.}
\resizebox{\linewidth}{!}{%
\begin{tabular}{l|cc|cc|cc|cc|cc|cc|cc|cc|cc}
\toprule
\textbf{Antibiotic} & \multicolumn{2}{c|}{\textbf{Mistral-DNA}} & \multicolumn{2}{c|}{\textbf{DNABERT-2}} & \multicolumn{2}{c|}{\textbf{Nucleotide Transformer}} & \multicolumn{2}{c|}{\textbf{ProkBERT}} & \multicolumn{2}{c|}{\textbf{ESM-2}} & \multicolumn{2}{c|}{\textbf{ESM-C}} & \multicolumn{2}{c|}{\textbf{ProtBERT}} & \multicolumn{2}{c|}{\textbf{gLM2}} & \multicolumn{2}{c}{\textbf{Bacformer}} \\
 & Pearson & $R^2$ & Pearson & $R^2$ & Pearson & $R^2$ & Pearson & $R^2$ & Pearson & $R^2$ & Pearson & $R^2$ & Pearson & $R^2$ & Pearson & $R^2$ & Pearson & $R^2$ \\ \midrule
amikacin & 67.35 $\pm$ 0.91 & 45.08 $\pm$ 1.48 & 68.37 $\pm$ 1.03 & 46.63 $\pm$ 1.44 & 70.01 $\pm$ 1.02 & 48.82 $\pm$ 1.47 & 69.78 $\pm$ 0.74 & 48.66 $\pm$ 1.04 & 69.95 $\pm$ 1.08 & 48.63 $\pm$ 1.71 & 71.13 $\pm$ 0.99 & \textbf{50.50 $\pm$ 1.47} & 69.36 $\pm$ 0.85 & 48.01 $\pm$ 1.21 & 69.42 $\pm$ 1.67 & 48.00 $\pm$ 2.42 & \textbf{71.32 $\pm$ 1.59} & 50.46 $\pm$ 2.08 \\
amoxicillin-clavulanic acid & 46.27 $\pm$ 1.45 & 21.06 $\pm$ 1.03 & 48.59 $\pm$ 2.53 & 23.24 $\pm$ 2.06 & 51.50 $\pm$ 4.26 & 26.41 $\pm$ 4.21 & 52.04 $\pm$ 1.26 & 26.89 $\pm$ 1.14 & 53.13 $\pm$ 0.81 & 27.55 $\pm$ 0.93 & 56.14 $\pm$ 0.48 & 30.95 $\pm$ 0.30 & 54.47 $\pm$ 0.93 & 29.13 $\pm$ 1.12 & 51.14 $\pm$ 1.11 & 25.24 $\pm$ 1.01 & \textbf{57.28 $\pm$ 0.47} & \textbf{32.09 $\pm$ 0.70} \\
ampicillin & 46.43 $\pm$ 0.78 & 20.94 $\pm$ 0.81 & 51.01 $\pm$ 0.80 & 25.35 $\pm$ 1.03 & 52.72 $\pm$ 0.51 & 27.40 $\pm$ 0.87 & 51.78 $\pm$ 0.63 & 26.68 $\pm$ 0.69 & 54.19 $\pm$ 0.75 & 28.81 $\pm$ 0.92 & 57.00 $\pm$ 0.24 & \textbf{31.94 $\pm$ 0.41} & 52.20 $\pm$ 1.74 & 26.87 $\pm$ 1.74 & 51.62 $\pm$ 0.07 & 25.74 $\pm$ 0.48 & \textbf{57.06 $\pm$ 1.09} & 31.79 $\pm$ 1.36 \\
\bottomrule
\end{tabular}%
}
\label{tab:amr_regression}
\end{sidewaystable}

\FloatBarrier

\subsubsection{Phenotypic traits prediction}

\begin{figure}[h]               % use [t] or [h] as you prefer
  \centering
  \includegraphics[width=\textwidth]{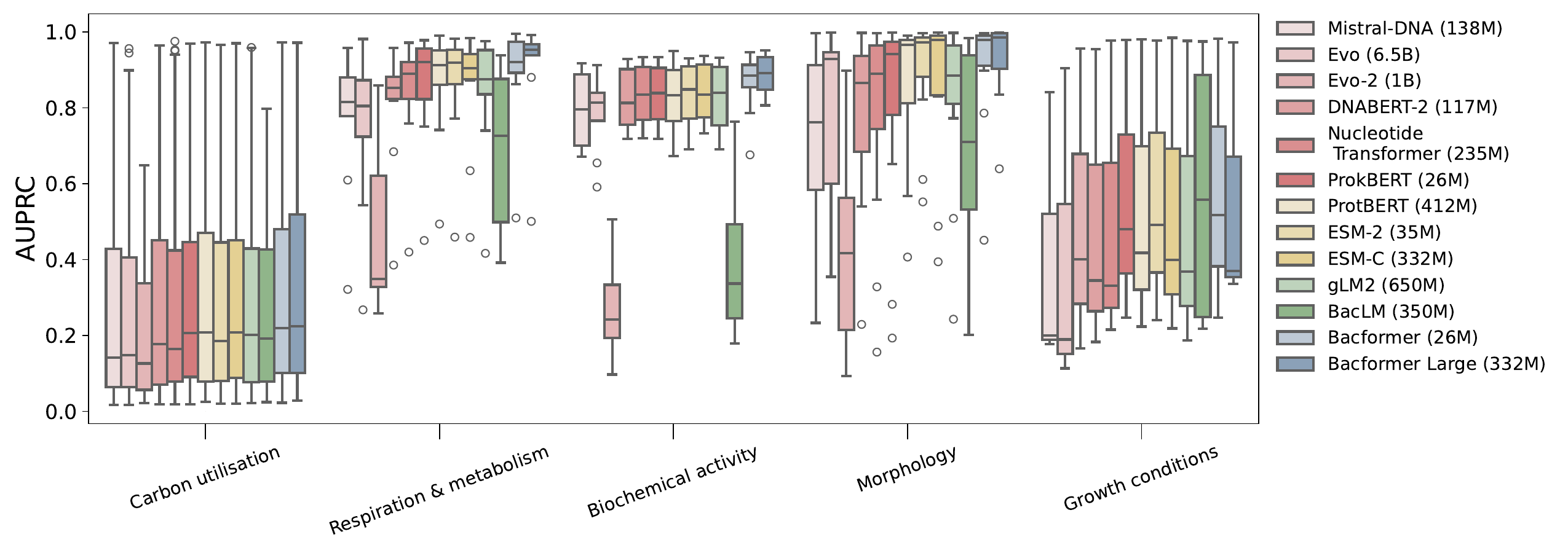}%
  \captionsetup{font=small,skip=1pt,belowskip=0pt}
  \caption{AUPRC across diverse phenotypic traits groups and methods. The box spans the inter-quartile range with a line marking the median value. The results were macro-averaged across classes for each phenotype.}
  \label{fig:pheno-traits-auprc}
\end{figure}

\begin{table}[ht]
\centering
\caption{Overall phenotypic traits prediction performance across all phenotypes. Values are mean $\pm$ standard deviation across 5 seeds. The results were macro-averaged across classes for each phenotype.}
\begin{tabular}{lcc}
\toprule
\textbf{Method} & \textbf{AUROC} & \textbf{AUPRC} \\
\midrule
Mistral-DNA            & 60.33 $\pm$ 9.88  & 39.56 $\pm$ 33.16 \\
DNABERT-2              & 63.81 $\pm$ 11.15 & 41.93 $\pm$ 34.31 \\
Nucleotide Transformer & 65.98 $\pm$ 11.54 & 43.05 $\pm$ 34.91 \\
ProkBERT               & 67.58 $\pm$ 11.94 & 44.58 $\pm$ 34.78 \\
Evo                    & 60.19 $\pm$ 11.04 & 39.55 $\pm$ 33.36 \\
Evo-2                  & 55.41 $\pm$ 8.85  & 24.96 $\pm$ 20.52 \\
\midrule
ESM-2                  & 68.68 $\pm$ 12.46 & 45.42 $\pm$ 35.54 \\
ESM-C                  & 69.06 $\pm$ 12.07 & 45.36 $\pm$ 35.47 \\
ProtBERT               & 68.40 $\pm$ 12.05 & 45.24 $\pm$ 34.98 \\
\midrule
gLM2                   & 65.74 $\pm$ 11.47 & 43.77 $\pm$ 34.45 \\
BacLM                  & 68.28 $\pm$ 12.41 & 35.58 $\pm$ 27.69 \\
\midrule
\midrule
Bacformer              & 71.35 $\pm$ 13.01 & 47.60 $\pm$ 36.13 \\
Bacformer Large        & \textbf{73.33 $\pm$ 12.13} & \textbf{48.34 $\pm$ 36.39} \\
\bottomrule
\end{tabular}
\label{tab:pheno-traits-overall}
\end{table}

\begin{table}[ht]
\small
\centering
\caption{Phenotype group prediction results; \emph{mean $\pm$ standard deviation} over five random seeds. The highest score in each column is shown in bold. Results are macro-averaged across classes for each phenotype.}
\resizebox{\linewidth}{!}{%
\begin{tabular}{lcccccccccc}
\toprule
\textbf{Method} &
\multicolumn{2}{c}{\textbf{Biochemical activity}} &
\multicolumn{2}{c}{\textbf{Carbon utilisation}} &
\multicolumn{2}{c}{\textbf{Growth conditions}} &
\multicolumn{2}{c}{\textbf{Morphology}} &
\multicolumn{2}{c}{\textbf{Respiration \& metabolism}} \\[0.3ex]
 & \textbf{AUROC} & \textbf{AUPRC}
 & \textbf{AUROC} & \textbf{AUPRC}
 & \textbf{AUROC} & \textbf{AUPRC}
 & \textbf{AUROC} & \textbf{AUPRC}
 & \textbf{AUROC} & \textbf{AUPRC} \\
\midrule
\textbf{Mistral-DNA}            & 54.67 $\pm$ 12.73 & 79.60 $\pm$ 10.06 & 58.11 $\pm$ 7.31 & 27.49 $\pm$ 27.75 & 63.73 $\pm$ 4.34 & 40.58 $\pm$ 37.70 & 70.07 $\pm$ 11.96 & 72.05 $\pm$ 23.63 & 71.79 $\pm$ 11.54 & 77.30 $\pm$ 18.47 \\[0.3ex]
\textbf{DNABERT-2}              & 59.88 $\pm$ 9.16 & 82.39 $\pm$ 8.55 & 60.36 $\pm$ 7.64 & 28.73 $\pm$ 28.08 & 71.22 $\pm$ 17.07 & 49.41 $\pm$ 40.69 & 79.15 $\pm$ 12.39 & 79.75 $\pm$ 22.57 & 76.88 $\pm$ 11.06 & 80.97 $\pm$ 16.72 \\[0.3ex]
\textbf{Nucleotide Transformer} & 63.74 $\pm$ 8.59 & 83.40 $\pm$ 8.47 & 62.00 $\pm$ 7.64 & 29.54 $\pm$ 28.49 & 79.33 $\pm$ 13.37 & 50.82 $\pm$ 41.12 & 79.63 $\pm$ 14.10 & 78.94 $\pm$ 26.27 & 81.74 $\pm$ 10.26 & 83.90 $\pm$ 16.08 \\[0.3ex]
\textbf{ProkBERT}               & 61.84 $\pm$ 8.89 & 83.41 $\pm$ 8.29 & 63.33 $\pm$ 7.69 & 30.91 $\pm$ 28.25 & 86.10 $\pm$ 8.33 & 56.82 $\pm$ 37.42 & 82.76 $\pm$ 12.95 & 81.29 $\pm$ 26.40 & 84.91 $\pm$ 8.15 & 85.55 $\pm$ 16.14 \\[0.3ex]
\textbf{ESM-2}                  & 62.86 $\pm$ 12.75 & 83.30 $\pm$ 9.29 & 64.48 $\pm$ 8.22 & 31.22 $\pm$ 29.15 & 81.70 $\pm$ 11.20 & 56.97 $\pm$ 37.48 & 87.97 $\pm$ 10.47 & 89.36 $\pm$ 14.86 & 83.46 $\pm$ 11.48 & 86.63 $\pm$ 15.62 \\[0.3ex]
\textbf{ESM-C}                  & 62.71 $\pm$ 11.90 & 83.90 $\pm$ 8.16 & 65.27 $\pm$ 8.22 & 31.66 $\pm$ 29.35 & 78.71 $\pm$ 15.27 & 53.44 $\pm$ 40.05 & 88.05 $\pm$ 9.67 & 87.26 $\pm$ 20.11 & 81.79 $\pm$ 12.13 & 85.05 $\pm$ 16.95 \\
\bottomrule
\end{tabular}%
}
\label{tab:phenotype_group_performance}
\end{table}

\begin{sidewaystable}[p]
\small
\centering
\caption{Per-phenotype performance (1/3). Values are mean $\pm$ standard deviation across 3 random seeds. Bold highlights the best mean per metric. The results were macro-averaged across classes for each phenotype.}
\resizebox{\linewidth}{!}{%
\begin{tabular}{l|cc|cc|cc|cc|cc|cc|cc|cc|cc|cc|cc|cc|cc}
\toprule
\textbf{Phenotype} & \multicolumn{2}{c|}{\textbf{Mistral-DNA}} & \multicolumn{2}{c|}{\textbf{DNABERT-2}} & \multicolumn{2}{c|}{\textbf{Nucleotide Transformer}} & \multicolumn{2}{c|}{\textbf{ProkBERT}} & \multicolumn{2}{c|}{\textbf{Evo}} & \multicolumn{2}{c|}{\textbf{Evo-2}} & \multicolumn{2}{c|}{\textbf{ESM-2}} & \multicolumn{2}{c|}{\textbf{ESM-C}} & \multicolumn{2}{c|}{\textbf{ProtBERT}} & \multicolumn{2}{c|}{\textbf{gLM2}} & \multicolumn{2}{c|}{\textbf{BacLM}} & \multicolumn{2}{c|}{\textbf{Bacformer}} & \multicolumn{2}{c}{\textbf{Bacformer Large}} \\\\
 & AUROC & AUPRC & AUROC & AUPRC & AUROC & AUPRC & AUROC & AUPRC & AUROC & AUPRC & AUROC & AUPRC & AUROC & AUPRC & AUROC & AUPRC & AUROC & AUPRC & AUROC & AUPRC & AUROC & AUPRC & AUROC & AUPRC & AUROC & AUPRC \\ \midrule
gideon\_Adonitol & 78.65 $\pm$ 8.07 & 97.09 $\pm$ 3.12 & 79.77 $\pm$ 9.66 & 96.42 $\pm$ 4.56 & \textbf{83.76 $\pm$ 9.10} & \textbf{97.56 $\pm$ 2.88} & 81.54 $\pm$ 8.40 & 96.96 $\pm$ 3.64 & 57.30 $\pm$ 33.02 & 95.65 $\pm$ 2.33 & 77.76 $\pm$ 2.63 & 25.20 $\pm$ 21.97 & 77.70 $\pm$ 8.09 & 96.64 $\pm$ 3.56 & 78.03 $\pm$ 9.47 & 97.03 $\pm$ 3.26 & 79.61 $\pm$ 6.84 & 97.24 $\pm$ 3.01 & 77.22 $\pm$ 5.27 & 95.94 $\pm$ 4.87 & 71.18 $\pm$ 6.99 & 23.87 $\pm$ 18.30 & 80.67 $\pm$ 9.67 & 97.22 $\pm$ 3.10 & 80.65 $\pm$ 10.93 & 97.19 $\pm$ 2.52 \\
gideon\_Aerobe & 76.51 $\pm$ 6.25 & 78.58 $\pm$ 8.18 & 85.67 $\pm$ 3.39 & 88.52 $\pm$ 4.93 & 88.49 $\pm$ 1.52 & 90.68 $\pm$ 3.07 & 92.43 $\pm$ 2.46 & 94.96 $\pm$ 1.72 & 84.95 $\pm$ 6.43 & 88.52 $\pm$ 5.48 & 80.80 $\pm$ 3.78 & 72.27 $\pm$ 6.71 & 93.05 $\pm$ 1.45 & 95.67 $\pm$ 0.59 & 90.71 $\pm$ 2.42 & 94.24 $\pm$ 1.75 & 93.49 $\pm$ 2.35 & 96.07 $\pm$ 1.14 & 91.92 $\pm$ 2.58 & 94.70 $\pm$ 1.97 & 93.92 $\pm$ 0.62 & 88.17 $\pm$ 1.49 & \textbf{96.51 $\pm$ 0.82} & \textbf{98.23 $\pm$ 0.31} & 94.58 $\pm$ 1.63 & 96.89 $\pm$ 0.90 \\
\bottomrule
\end{tabular}%
}
\caption{Per-phenotype performance (chunk 1 of 3). Bold highlights the best mean per metric.}
\label{tab:phenotype_chunk_1}
\end{sidewaystable}

\begin{sidewaystable}[p]
\small
\centering
\caption{Per-phenotype performance (2/3). Values are mean $\pm$ standard deviation across 3 random seeds. Bold highlights the best mean per metric. The results were macro-averaged across classes for each phenotype.}
\resizebox{\linewidth}{!}{%
\begin{tabular}{l|cc|cc|cc|cc|cc|cc|cc|cc|cc|cc|cc|cc|cc}
\toprule
\textbf{Phenotype} & \multicolumn{2}{c|}{\textbf{Mistral-DNA}} & \multicolumn{2}{c|}{\textbf{DNABERT-2}} & \multicolumn{2}{c|}{\textbf{Nucleotide Transformer}} & \multicolumn{2}{c|}{\textbf{ProkBERT}} & \multicolumn{2}{c|}{\textbf{Evo}} & \multicolumn{2}{c|}{\textbf{Evo-2}} & \multicolumn{2}{c|}{\textbf{ESM-2}} & \multicolumn{2}{c|}{\textbf{ESM-C}} & \multicolumn{2}{c|}{\textbf{ProtBERT}} & \multicolumn{2}{c|}{\textbf{gLM2}} & \multicolumn{2}{c|}{\textbf{BacLM}} & \multicolumn{2}{c|}{\textbf{Bacformer}} & \multicolumn{2}{c}{\textbf{Bacformer Large}} \\\\
 & AUROC & AUPRC & AUROC & AUPRC & AUROC & AUPRC & AUROC & AUPRC & AUROC & AUPRC & AUROC & AUPRC & AUROC & AUPRC & AUROC & AUPRC & AUROC & AUPRC & AUROC & AUPRC & AUROC & AUPRC & AUROC & AUPRC & AUROC & AUPRC \\ \midrule
gideon\_Yellow pigment & 61.93 $\pm$ 23.77 & 93.80 $\pm$ 5.14 & 58.44 $\pm$ 23.82 & 92.37 $\pm$ 5.88 & 56.24 $\pm$ 22.96 & 92.39 $\pm$ 6.71 & 63.14 $\pm$ 19.58 & 94.14 $\pm$ 5.34 & 69.73 $\pm$ 7.59 & 93.77 $\pm$ 2.68 & 62.29 $\pm$ 21.90 & 22.03 $\pm$ 18.02 & 69.04 $\pm$ 25.74 & 95.54 $\pm$ 4.67 & 83.95 $\pm$ 6.66 & 98.18 $\pm$ 1.06 & 57.86 $\pm$ 22.22 & 93.89 $\pm$ 4.31 & 61.95 $\pm$ 16.66 & 94.32 $\pm$ 3.53 & 66.52 $\pm$ 18.77 & 20.10 $\pm$ 12.57 & 72.38 $\pm$ 24.46 & 95.55 $\pm$ 4.75 & \textbf{87.62 $\pm$ 7.57} & \textbf{98.56 $\pm$ 0.99} \\
gideon\_myo-Inositol & 74.39 $\pm$ 6.10 & 95.02 $\pm$ 2.06 & 66.91 $\pm$ 8.64 & 93.24 $\pm$ 4.83 & \textbf{76.08 $\pm$ 1.22} & 95.30 $\pm$ 2.49 & 75.71 $\pm$ 2.18 & \textbf{95.94 $\pm$ 2.22} & 72.10 $\pm$ 7.81 & 94.47 $\pm$ 3.59 & 61.19 $\pm$ 4.37 & 16.51 $\pm$ 7.88 & 69.13 $\pm$ 8.02 & 92.67 $\pm$ 5.39 & 72.10 $\pm$ 8.69 & 93.41 $\pm$ 3.65 & 69.17 $\pm$ 8.41 & 93.68 $\pm$ 3.98 & 75.62 $\pm$ 2.83 & 95.79 $\pm$ 2.26 & 69.90 $\pm$ 5.49 & 25.97 $\pm$ 10.85 & 69.43 $\pm$ 6.30 & 94.34 $\pm$ 2.53 & 75.76 $\pm$ 1.01 & 95.71 $\pm$ 2.25 \\
\bottomrule
\end{tabular}%
}
\label{tab:phenotype_chunk_2}
\end{sidewaystable}

\begin{sidewaystable}[p]
\small
\centering
\caption{Per-phenotype performance (3/3). Values are mean $\pm$ standard deviation across 3 random seeds. Bold highlights the best mean per metric. The results were macro-averaged across classes for each phenotype.}
\resizebox{\linewidth}{!}{%
\begin{tabular}{l|cc|cc|cc|cc|cc|cc|cc|cc|cc|cc|cc|cc|cc}
\toprule
\textbf{Phenotype} & \multicolumn{2}{c|}{\textbf{Mistral-DNA}} & \multicolumn{2}{c|}{\textbf{DNABERT-2}} & \multicolumn{2}{c|}{\textbf{Nucleotide Transformer}} & \multicolumn{2}{c|}{\textbf{ProkBERT}} & \multicolumn{2}{c|}{\textbf{Evo}} & \multicolumn{2}{c|}{\textbf{Evo-2}} & \multicolumn{2}{c|}{\textbf{ESM-2}} & \multicolumn{2}{c|}{\textbf{ESM-C}} & \multicolumn{2}{c|}{\textbf{ProtBERT}} & \multicolumn{2}{c|}{\textbf{gLM2}} & \multicolumn{2}{c|}{\textbf{BacLM}} & \multicolumn{2}{c|}{\textbf{Bacformer}} & \multicolumn{2}{c}{\textbf{Bacformer Large}} \\\\
 & AUROC & AUPRC & AUROC & AUPRC & AUROC & AUPRC & AUROC & AUPRC & AUROC & AUPRC & AUROC & AUPRC & AUROC & AUPRC & AUROC & AUPRC & AUROC & AUPRC & AUROC & AUPRC & AUROC & AUPRC & AUROC & AUPRC & AUROC & AUPRC \\ \midrule
madin\_carbsubs\_lactate & 67.30 $\pm$ 3.44 & 29.54 $\pm$ 3.48 & 67.55 $\pm$ 4.35 & 29.39 $\pm$ 1.87 & 67.88 $\pm$ 4.79 & 29.07 $\pm$ 2.83 & \textbf{68.68 $\pm$ 4.59} & \textbf{32.63 $\pm$ 4.21} & 63.18 $\pm$ 5.35 & 22.99 $\pm$ 1.61 & 46.35 $\pm$ 4.37 & 15.24 $\pm$ 1.63 & 67.53 $\pm$ 5.23 & 28.30 $\pm$ 4.15 & 67.89 $\pm$ 6.34 & 29.96 $\pm$ 5.05 & 66.86 $\pm$ 1.94 & 25.18 $\pm$ 3.56 & 64.94 $\pm$ 2.26 & 29.40 $\pm$ 1.21 & 67.55 $\pm$ 5.85 & 28.68 $\pm$ 4.03 & 68.41 $\pm$ 6.79 & 31.47 $\pm$ 6.77 & 67.61 $\pm$ 1.98 & 31.54 $\pm$ 4.76 \\
madin\_carbsubs\_lactose & 61.68 $\pm$ 4.23 & 33.46 $\pm$ 8.41 & 64.84 $\pm$ 2.44 & 38.00 $\pm$ 5.41 & 64.72 $\pm$ 3.63 & 37.65 $\pm$ 9.32 & 66.33 $\pm$ 2.61 & 42.95 $\pm$ 4.25 & 63.23 $\pm$ 3.33 & 34.64 $\pm$ 7.83 & 59.00 $\pm$ 2.61 & 31.85 $\pm$ 5.86 & 68.90 $\pm$ 2.70 & 43.82 $\pm$ 6.61 & 68.01 $\pm$ 3.56 & 44.30 $\pm$ 5.74 & 68.30 $\pm$ 2.01 & 44.74 $\pm$ 6.73 & 64.78 $\pm$ 3.09 & 42.28 $\pm$ 4.59 & 67.62 $\pm$ 3.23 & 43.99 $\pm$ 5.53 & 71.37 $\pm$ 2.07 & 47.52 $\pm$ 5.56 & \textbf{71.96 $\pm$ 3.08} & \textbf{48.06 $\pm$ 5.24} \\
\bottomrule
\end{tabular}%
}
\label{tab:phenotype_chunk_3}
\end{sidewaystable}

\FloatBarrier

\section{Broader impacts}

Our work could have positive societal impact by lowering barriers to bacterial genomic modeling through openly described, large-scale resources for pretraining and evaluation, which may accelerate research in antimicrobial resistance surveillance, clinical microbiology, outbreak monitoring, environmental microbiome analysis, and biotechnology applications such as enzyme discovery and metabolic engineering. At the same time, these capabilities carry non-trivial risks: more accurate genome-scale models could be misused to support harmful applications, including the design or optimisation of pathogenic organisms or antimicrobial resistance mechanisms, and biases in taxonomic coverage, environmental sampling, or annotation quality could produce uneven performance and overconfident conclusions when models are deployed outside the benchmark setting. In addition, training and using large genomic models requires substantial computational resources, which may increase environmental costs and concentrate access in well-resourced institutions. We therefore view BacCorpus and BacBench as research tools rather than autonomous decision-making systems, and believe that any high-stakes clinical, public-health, or bioengineering use should include careful external validation, human oversight, and appropriate biosecurity review.

\newpage
\section*{NeurIPS Paper Checklist}

\begin{enumerate}

\item {\bf Claims}
    \item[] Question: Do the main claims made in the abstract and introduction accurately reflect the paper's contributions and scope?
    \item[] Answer: \answerYes{}
    \item[] Justification: The abstract and introduction state the main contributions: BacCorpus, BacBench, and BacLM and the central claim that performance on bacterial genomic tasks depends on the combination of model and biological scale of the task.
    \item[] Guidelines:
    \begin{itemize}
        \item The answer \answerNA{} means that the abstract and introduction do not include the claims made in the paper.
        \item The abstract and/or introduction should clearly state the claims made, including the contributions made in the paper and important assumptions and limitations. A \answerNo{} or \answerNA{} answer to this question will not be perceived well by the reviewers. 
        \item The claims made should match theoretical and experimental results, and reflect how much the results can be expected to generalize to other settings. 
        \item It is fine to include aspirational goals as motivation as long as it is clear that these goals are not attained by the paper. 
    \end{itemize}

\item {\bf Limitations}
    \item[] Question: Does the paper discuss the limitations of the work performed by the authors?
    \item[] Answer: \answerYes{}
    \item[] Justification: Limitations are discussed explicitly in ``Limitations \& Future Work'', with additional discussion of model representations, runtime and scaling constraints in the benchmark details and appendix (Discussion; Appendix C).
    \item[] Guidelines:
    \begin{itemize}
        \item The answer \answerNA{} means that the paper has no limitation while the answer \answerNo{} means that the paper has limitations, but those are not discussed in the paper. 
        \item The authors are encouraged to create a separate ``Limitations'' section in their paper.
        \item The paper should point out any strong assumptions and how robust the results are to violations of these assumptions (e.g., independence assumptions, noiseless settings, model well-specification, asymptotic approximations only holding locally). The authors should reflect on how these assumptions might be violated in practice and what the implications would be.
        \item The authors should reflect on the scope of the claims made, e.g., if the approach was only tested on a few datasets or with a few runs. In general, empirical results often depend on implicit assumptions, which should be articulated.
        \item The authors should reflect on the factors that influence the performance of the approach. For example, a facial recognition algorithm may perform poorly when image resolution is low or images are taken in low lighting. Or a speech-to-text system might not be used reliably to provide closed captions for online lectures because it fails to handle technical jargon.
        \item The authors should discuss the computational efficiency of the proposed algorithms and how they scale with dataset size.
        \item If applicable, the authors should discuss possible limitations of their approach to address problems of privacy and fairness.
        \item While the authors might fear that complete honesty about limitations might be used by reviewers as grounds for rejection, a worse outcome might be that reviewers discover limitations that aren't acknowledged in the paper. The authors should use their best judgment and recognize that individual actions in favor of transparency play an important role in developing norms that preserve the integrity of the community. Reviewers will be specifically instructed to not penalize honesty concerning limitations.
    \end{itemize}

\item {\bf Theory assumptions and proofs}
    \item[] Question: For each theoretical result, does the paper provide the full set of assumptions and a complete (and correct) proof?
    \item[] Answer: \answerNA{}
    \item[] Justification: The paper is empirical and data-centric and does not present new theoretical results requiring formal proofs.
    \item[] Guidelines:
    \begin{itemize}
        \item The answer \answerNA{} means that the paper does not include theoretical results. 
        \item All the theorems, formulas, and proofs in the paper should be numbered and cross-referenced.
        \item All assumptions should be clearly stated or referenced in the statement of any theorems.
        \item The proofs can either appear in the main paper or the supplemental material, but if they appear in the supplemental material, the authors are encouraged to provide a short proof sketch to provide intuition. 
        \item Inversely, any informal proof provided in the core of the paper should be complemented by formal proofs provided in appendix or supplemental material.
        \item Theorems and Lemmas that the proof relies upon should be properly referenced. 
    \end{itemize}

    \item {\bf Experimental result reproducibility}
    \item[] Question: Does the paper fully disclose all the information needed to reproduce the main experimental results of the paper to the extent that it affects the main claims and/or conclusions of the paper (regardless of whether the code and data are provided or not)?
    \item[] Answer: \answerYes{}
    \item[] Justification: The paper and appendix describe dataset construction, splits, evaluation protocols, and task-specific training details needed to reproduce the reported results (Sections 2--4; Appendices A--C). We also provide dataset documentation and benchmarking code with the manuscript and resource releases.
    \item[] Guidelines:
    \begin{itemize}
        \item The answer \answerNA{} means that the paper does not include experiments.
        \item If the paper includes experiments, a \answerNo{} answer to this question will not be perceived well by the reviewers: Making the paper reproducible is important, regardless of whether the code and data are provided or not.
        \item If the contribution is a dataset and\slash or model, the authors should describe the steps taken to make their results reproducible or verifiable. 
        \item Depending on the contribution, reproducibility can be accomplished in various ways. For example, if the contribution is a novel architecture, describing the architecture fully might suffice, or if the contribution is a specific model and empirical evaluation, it may be necessary to either make it possible for others to replicate the model with the same dataset, or provide access to the model. In general, releasing code and data is often one good way to accomplish this, but reproducibility can also be provided via detailed instructions for how to replicate the results, access to a hosted model (e.g., in the case of a large language model), releasing of a model checkpoint, or other means that are appropriate to the research performed.
        \item While NeurIPS does not require releasing code, the conference does require all submissions to provide some reasonable avenue for reproducibility, which may depend on the nature of the contribution. For example
        \begin{enumerate}
            \item If the contribution is primarily a new algorithm, the paper should make it clear how to reproduce that algorithm.
            \item If the contribution is primarily a new model architecture, the paper should describe the architecture clearly and fully.
            \item If the contribution is a new model (e.g., a large language model), then there should either be a way to access this model for reproducing the results or a way to reproduce the model (e.g., with an open-source dataset or instructions for how to construct the dataset).
            \item We recognize that reproducibility may be tricky in some cases, in which case authors are welcome to describe the particular way they provide for reproducibility. In the case of closed-source models, it may be that access to the model is limited in some way (e.g., to registered users), but it should be possible for other researchers to have some path to reproducing or verifying the results.
        \end{enumerate}
    \end{itemize}

\item {\bf Open access to data and code}
    \item[] Question: Does the paper provide open access to the data and code, with sufficient instructions to faithfully reproduce the main experimental results, as described in supplemental material?
    \item[] Answer: \answerYes{}
    \item[] Justification: Public URLs are provided for datasets, model weights, and benchmark code. We also include detailed documentation on how to reproduce the experimental results in the provided code. Additionally we make all of the datasets used for experimentation open and well documented.
    \item[] Guidelines:
    \begin{itemize}
        \item The answer \answerNA{} means that paper does not include experiments requiring code.
        \item Please see the NeurIPS code and data submission guidelines (\url{https://neurips.cc/public/guides/CodeSubmissionPolicy}) for more details.
        \item While we encourage the release of code and data, we understand that this might not be possible, so \answerNo{} is an acceptable answer. Papers cannot be rejected simply for not including code, unless this is central to the contribution (e.g., for a new open-source benchmark).
        \item The instructions should contain the exact command and environment needed to run to reproduce the results. See the NeurIPS code and data submission guidelines (\url{https://neurips.cc/public/guides/CodeSubmissionPolicy}) for more details.
        \item The authors should provide instructions on data access and preparation, including how to access the raw data, preprocessed data, intermediate data, and generated data, etc.
        \item The authors should provide scripts to reproduce all experimental results for the new proposed method and baselines. If only a subset of experiments are reproducible, they should state which ones are omitted from the script and why.
        \item At submission time, to preserve anonymity, the authors should release anonymized versions (if applicable).
        \item Providing as much information as possible in supplemental material (appended to the paper) is recommended, but including URLs to data and code is permitted.
    \end{itemize}

\item {\bf Experimental setting/details}
    \item[] Question: Does the paper specify all the training and test details (e.g., data splits, hyperparameters, how they were chosen, type of optimizer) necessary to understand the results?
    \item[] Answer: \answerYes{}
    \item[] Justification: Data splits, model weights, pooling choices, optimizers, learning rates, and all other task-specific settings are described in the main paper, Appendix C as well as the code.
    \item[] Guidelines:
    \begin{itemize}
        \item The answer \answerNA{} means that the paper does not include experiments.
        \item The experimental setting should be presented in the core of the paper to a level of detail that is necessary to appreciate the results and make sense of them.
        \item The full details can be provided either with the code, in appendix, or as supplemental material.
    \end{itemize}

\item {\bf Experiment statistical significance}
    \item[] Question: Does the paper report error bars suitably and correctly defined or other appropriate information about the statistical significance of the experiments?
    \item[] Answer: \answerYes{}
    \item[] Justification: Results are reported with variability summaries such as mean$\pm$std or median$\pm$std across multiple seeds/folds, and captions/text state what the variability reflects (main text; Appendix C).
    \item[] Guidelines:
    \begin{itemize}
        \item The answer \answerNA{} means that the paper does not include experiments.
        \item The authors should answer \answerYes{} if the results are accompanied by error bars, confidence intervals, or statistical significance tests, at least for the experiments that support the main claims of the paper.
        \item The factors of variability that the error bars are capturing should be clearly stated (for example, train/test split, initialization, random drawing of some parameter, or overall run with given experimental conditions).
        \item The method for calculating the error bars should be explained (closed form formula, call to a library function, bootstrap, etc.)
        \item The assumptions made should be given (e.g., Normally distributed errors).
        \item It should be clear whether the error bar is the standard deviation or the standard error of the mean.
        \item It is OK to report 1-sigma error bars, but one should state it. The authors should preferably report a 2-sigma error bar than state that they have a 96\% CI, if the hypothesis of Normality of errors is not verified.
        \item For asymmetric distributions, the authors should be careful not to show in tables or figures symmetric error bars that would yield results that are out of range (e.g., negative error rates).
        \item If error bars are reported in tables or plots, the authors should explain in the text how they were calculated and reference the corresponding figures or tables in the text.
    \end{itemize}

\item {\bf Experiments compute resources}
    \item[] Question: For each experiment, does the paper provide sufficient information on the computer resources (type of compute workers, memory, time of execution) needed to reproduce the experiments?
    \item[] Answer: \answerYes{}
    \item[] Justification: The paper reports the compute resources used to run the experiments including node type and approximate time of execution. We also include computational complexity analysis in the Appendix C for each model.
    \item[] Guidelines:
    \begin{itemize}
        \item The answer \answerNA{} means that the paper does not include experiments.
        \item The paper should indicate the type of compute workers CPU or GPU, internal cluster, or cloud provider, including relevant memory and storage.
        \item The paper should provide the amount of compute required for each of the individual experimental runs as well as estimate the total compute. 
        \item The paper should disclose whether the full research project required more compute than the experiments reported in the paper (e.g., preliminary or failed experiments that didn't make it into the paper). 
    \end{itemize}
    
\item {\bf Code of ethics}
    \item[] Question: Does the research conducted in the paper conform, in every respect, with the NeurIPS Code of Ethics \url{https://neurips.cc/public/EthicsGuidelines}?
    \item[] Answer: \answerYes{}
    \item[] Justification: To the best of our knowledge, the work uses public scientific resources, does not involve human subjects, and documents provenance and licenses for external assets.
    \item[] Guidelines:
    \begin{itemize}
        \item The answer \answerNA{} means that the authors have not reviewed the NeurIPS Code of Ethics.
        \item If the authors answer \answerNo, they should explain the special circumstances that require a deviation from the Code of Ethics.
        \item The authors should make sure to preserve anonymity (e.g., if there is a special consideration due to laws or regulations in their jurisdiction).
    \end{itemize}

\item {\bf Broader impacts}
    \item[] Question: Does the paper discuss both potential positive societal impacts and negative societal impacts of the work performed?
    \item[] Answer: \answerYes{}
    \item[] Justification: The dedicated broader-impacts discussion covers potential benefits, misuse risks, unequal performance, environmental costs, and mitigation through external validation, human oversight, and biosecurity review.
    \item[] Guidelines:
    \begin{itemize}
        \item The answer \answerNA{} means that there is no societal impact of the work performed.
        \item If the authors answer \answerNA{} or \answerNo, they should explain why their work has no societal impact or why the paper does not address societal impact.
        \item Examples of negative societal impacts include potential malicious or unintended uses (e.g., disinformation, generating fake profiles, surveillance), fairness considerations (e.g., deployment of technologies that could make decisions that unfairly impact specific groups), privacy considerations, and security considerations.
        \item The conference expects that many papers will be foundational research and not tied to particular applications, let alone deployments. However, if there is a direct path to any negative applications, the authors should point it out. For example, it is legitimate to point out that an improvement in the quality of generative models could be used to generate Deepfakes for disinformation. On the other hand, it is not needed to point out that a generic algorithm for optimizing neural networks could enable people to train models that generate Deepfakes faster.
        \item The authors should consider possible harms that could arise when the technology is being used as intended and functioning correctly, harms that could arise when the technology is being used as intended but gives incorrect results, and harms following from (intentional or unintentional) misuse of the technology.
        \item If there are negative societal impacts, the authors could also discuss possible mitigation strategies (e.g., gated release of models, providing defenses in addition to attacks, mechanisms for monitoring misuse, mechanisms to monitor how a system learns from feedback over time, improving the efficiency and accessibility of ML).
    \end{itemize}
    
\item {\bf Safeguards}
    \item[] Question: Does the paper describe safeguards that have been put in place for responsible release of data or models that have a high risk for misuse (e.g., pre-trained language models, image generators, or scraped datasets)?
    \item[] Answer: \answerNo{}
    \item[] Justification: The paper acknowledges potential dual-use risks and recommends downstream biosecurity review, but does not describe access controls or other safeguards for release of the assets.
    \item[] Guidelines:
    \begin{itemize}
        \item The answer \answerNA{} means that the paper poses no such risks.
        \item Released models that have a high risk for misuse or dual-use should be released with necessary safeguards to allow for controlled use of the model, for example by requiring that users adhere to usage guidelines or restrictions to access the model or implementing safety filters. 
        \item Datasets that have been scraped from the Internet could pose safety risks. The authors should describe how they avoided releasing unsafe images.
        \item We recognize that providing effective safeguards is challenging, and many papers do not require this, but we encourage authors to take this into account and make a best faith effort.
    \end{itemize}

\item {\bf Licenses for existing assets}
    \item[] Question: Are the creators or original owners of assets (e.g., code, data, models), used in the paper, properly credited and are the license and terms of use explicitly mentioned and properly respected?
    \item[] Answer: \answerYes{}
    \item[] Justification: External datasets and models are cited and summarized with explicit licenses in the licenses table, with versions/releases given where relevant (Appendix A; Appendix C).
    \item[] Guidelines:
    \begin{itemize}
        \item The answer \answerNA{} means that the paper does not use existing assets.
        \item The authors should cite the original paper that produced the code package or dataset.
        \item The authors should state which version of the asset is used and, if possible, include a URL.
        \item The name of the license (e.g., CC-BY 4.0) should be included for each asset.
        \item For scraped data from a particular source (e.g., website), the copyright and terms of service of that source should be provided.
        \item If assets are released, the license, copyright information, and terms of use in the package should be provided. For popular datasets, \url{paperswithcode.com/datasets} has curated licenses for some datasets. Their licensing guide can help determine the license of a dataset.
        \item For existing datasets that are re-packaged, both the original license and the license of the derived asset (if it has changed) should be provided.
        \item If this information is not available online, the authors are encouraged to reach out to the asset's creators.
    \end{itemize}

\item {\bf New assets}
    \item[] Question: Are new assets introduced in the paper well documented and is the documentation provided alongside the assets?
    \item[] Answer: \answerYes{}
    \item[] Justification: BacCorpus, BacBench, and BacLM are documented in the paper and appendix, and links are provided for access to the released datasets, benchmark, and model weights (Secs. 2--4; App. A--C).
    \item[] Guidelines:
    \begin{itemize}
        \item The answer \answerNA{} means that the paper does not release new assets.
        \item Researchers should communicate the details of the dataset\slash code\slash model as part of their submissions via structured templates. This includes details about training, license, limitations, etc. 
        \item The paper should discuss whether and how consent was obtained from people whose asset is used.
        \item At submission time, remember to anonymize your assets (if applicable). You can either create an anonymized URL or include an anonymized zip file.
    \end{itemize}

\item {\bf Crowdsourcing and research with human subjects}
    \item[] Question: For crowdsourcing experiments and research with human subjects, does the paper include the full text of instructions given to participants and screenshots, if applicable, as well as details about compensation (if any)? 
    \item[] Answer: \answerNA{}
    \item[] Justification: The paper does not involve crowdsourcing or research with human subjects.
    \item[] Guidelines:
    \begin{itemize}
        \item The answer \answerNA{} means that the paper does not involve crowdsourcing nor research with human subjects.
        \item Including this information in the supplemental material is fine, but if the main contribution of the paper involves human subjects, then as much detail as possible should be included in the main paper. 
        \item According to the NeurIPS Code of Ethics, workers involved in data collection, curation, or other labor should be paid at least the minimum wage in the country of the data collector. 
    \end{itemize}

\item {\bf Institutional review board (IRB) approvals or equivalent for research with human subjects}
    \item[] Question: Does the paper describe potential risks incurred by study participants, whether such risks were disclosed to the subjects, and whether Institutional Review Board (IRB) approvals (or an equivalent approval/review based on the requirements of your country or institution) were obtained?
    \item[] Answer: \answerNA{}
    \item[] Justification: The paper does not involve crowdsourcing or research with human subjects.
    \item[] Guidelines:
    \begin{itemize}
        \item The answer \answerNA{} means that the paper does not involve crowdsourcing nor research with human subjects.
        \item Depending on the country in which research is conducted, IRB approval (or equivalent) may be required for any human subjects research. If you obtained IRB approval, you should clearly state this in the paper. 
        \item We recognize that the procedures for this may vary significantly between institutions and locations, and we expect authors to adhere to the NeurIPS Code of Ethics and the guidelines for their institution. 
        \item For initial submissions, do not include any information that would break anonymity (if applicable), such as the institution conducting the review.
    \end{itemize}

\item {\bf Declaration of LLM usage}
    \item[] Question: Does the paper describe the usage of LLMs if it is an important, original, or non-standard component of the core methods in this research? Note that if the LLM is used only for writing, editing, or formatting purposes and does \emph{not} impact the core methodology, scientific rigor, or originality of the research, declaration is not required.
    %this research? 
    \item[] Answer: \answerNA{}
    \item[] Justification: General-purpose LLMs are not an important or non-standard component of the core methodology in this work.
    \item[] Guidelines:
    \begin{itemize}
        \item The answer \answerNA{} means that the core method development in this research does not involve LLMs as any important, original, or non-standard components.
        \item Please refer to our LLM policy in the NeurIPS handbook for what should or should not be described.
    \end{itemize}

\end{enumerate}

\end{document}